\documentclass[10pt, onecolumn,romanappendices]{IEEEtran}
\usepackage{graphicx}
\usepackage{amsthm}
\usepackage{times}
\usepackage{soul}
\usepackage[mathscr]{eucal}
\usepackage[cmex10]{amsmath}
\usepackage{epsfig,epsf,psfrag}
\usepackage{amssymb,amsmath,amsthm,amsfonts,latexsym}
\usepackage{amsmath,graphicx,bm,xcolor,url,overpic}
\usepackage{array}
\usepackage{verbatim}
\usepackage{bm}
\usepackage{algorithmic}
\usepackage{algorithm}
\usepackage{verbatim}
\usepackage{textcomp}
\usepackage{mathrsfs}
\usepackage[scr=boondox]{mathalpha}

\newcommand{\openone}{\leavevmode\hbox{\small1\normalsize\kern-.33em1}}

\catcode`~=11 \def\UrlSpecials{\do\~{\kern -.15em\lower .7ex\hbox{~}\kern .04em}} \catcode`~=13

\allowdisplaybreaks[4]

\newcommand{\nn}{\nonumber}

\newcommand{\equ}{\mathrm{equ}}
\newcommand{\avg}{\mathrm{avg}}
\newcommand{\rmtG}{\mathrm{tG}}

\newcommand{\bbo}{\mathbbm{1}}

\newcommand{\calCN}{\mathcal{CN}}
\newcommand{\calA}{\mathcal{A}}
\newcommand{\calB}{\mathcal{B}}
\newcommand{\calC}{\mathcal{C}}

\newcommand{\calE}{\mathcal{E}}
\newcommand{\calF}{\mathcal{F}}

\newcommand{\calN}{\mathcal{N}}

\newcommand{\calP}{\mathcal{P}}

\newcommand{\calX}{\mathcal{X}}
\newcommand{\calY}{\mathcal{Y}}
\newcommand{\calZ}{\mathcal{Z}}

\newcommand{\bH}{\mathbf{H}}

\newcommand{\bI}{\mathbf{I}}

\newcommand{\bL}{\mathbf{L}}

\newcommand{\bU}{\mathbf{U}}

\newcommand{\bV}{\mathbf{V}}

\newcommand{\bx}{\mathbf{x}}
\newcommand{\bX}{\mathbf{X}}
\newcommand{\by}{\mathbf{y}}
\newcommand{\bY}{\mathbf{Y}}

\newcommand{\bZ}{\mathbf{Z}}

\newcommand{\rma}{\mathrm{a}}

\newcommand{\rmb}{\mathrm{b}}

\newcommand{\rmc}{\mathrm{c}}

\newcommand{\rmd}{\mathrm{d}}

\newcommand{\rme}{\mathrm{e}}

\newcommand{\rmG}{\mathrm{G}}

\newcommand{\rmH}{\mathrm{H}}

\newcommand{\rmP}{\mathrm{P}}

\newcommand{\rmS}{\mathrm{S}}

\newcommand{\rmT}{\mathrm{T}}

\newcommand{\rmw}{\mathrm{w}}

\newcommand{\bbC}{\mathbb{C}}
\newcommand{\bbD}{\mathbb{D}}
\newcommand{\bbE}{\mathbb{E}}

\newcommand{\bbN}{\mathbb{N}}

\newcommand{\bbR}{\mathbb{R}}

\newcommand{\bbV}{\mathbb{V}}

\newcommand{\scC}{{\text{\usefont{U}{rsfs}{m}{n}C}}}

\DeclareMathAlphabet{\mathbsf}{OT1}{cmss}{bx}{n}
\DeclareMathAlphabet{\mathssf}{OT1}{cmss}{m}{sl}

\DeclareSymbolFont{bsfletters}{OT1}{cmss}{bx}{n}
\DeclareSymbolFont{ssfletters}{OT1}{cmss}{m}{n}
\DeclareMathSymbol{\bsfGamma}{0}{bsfletters}{'000}
\DeclareMathSymbol{\ssfGamma}{0}{ssfletters}{'000}
\DeclareMathSymbol{\bsfDelta}{0}{bsfletters}{'001}
\DeclareMathSymbol{\ssfDelta}{0}{ssfletters}{'001}
\DeclareMathSymbol{\bsfTheta}{0}{bsfletters}{'002}
\DeclareMathSymbol{\ssfTheta}{0}{ssfletters}{'002}
\DeclareMathSymbol{\bsfLambda}{0}{bsfletters}{'003}
\DeclareMathSymbol{\ssfLambda}{0}{ssfletters}{'003}
\DeclareMathSymbol{\bsfXi}{0}{bsfletters}{'004}
\DeclareMathSymbol{\ssfXi}{0}{ssfletters}{'004}
\DeclareMathSymbol{\bsfPi}{0}{bsfletters}{'005}
\DeclareMathSymbol{\ssfPi}{0}{ssfletters}{'005}
\DeclareMathSymbol{\bsfSigma}{0}{bsfletters}{'006}
\DeclareMathSymbol{\ssfSigma}{0}{ssfletters}{'006}
\DeclareMathSymbol{\bsfUpsilon}{0}{bsfletters}{'007}
\DeclareMathSymbol{\ssfUpsilon}{0}{ssfletters}{'007}
\DeclareMathSymbol{\bsfPhi}{0}{bsfletters}{'010}
\DeclareMathSymbol{\ssfPhi}{0}{ssfletters}{'010}
\DeclareMathSymbol{\bsfPsi}{0}{bsfletters}{'011}
\DeclareMathSymbol{\ssfPsi}{0}{ssfletters}{'011}
\DeclareMathSymbol{\bsfOmega}{0}{bsfletters}{'012}
\DeclareMathSymbol{\ssfOmega}{0}{ssfletters}{'012}

\newcommand{\hatC}{\hat{C}}

\newcommand{\tilf}{\tilde{f}}

\newcommand{\tilP}{\tilde{P}}

\newcommand{\hatS}{\hat{S}}

\newcommand{\hatV}{\hat{V}}

\newcommand{\barw}{\bar{w}}

\newcommand{\barQ}{\bar{Q}}

\newcommand{\barW}{\bar{W}}
\newcommand{\barX}{\bar{X}}

\newcommand{\veps}{\varepsilon}

\newcommand{\bLambda}{\bm{\Lambda}}

\newcommand{\bPsi}{\bm{\Psi}}

\newcommand{\bOmega}{\bm{\Omega}}
\newcommand{\bPhi}{\bm{\Phi}}

\newcommand{\ceil}[1]{\lceil{#1}\rceil}

\DeclareMathOperator{\diag}{diag}

\DeclareMathOperator{\tr}{tr}

\DeclareMathOperator{\var}{\mathsf{Var}}

\DeclareMathOperator{\rank}{rank}

\newcommand{\bzero}{\mathbf{0}}

\newtheorem{theorem}{Theorem}
\newtheorem{lemma}[theorem]{Lemma}

\newtheorem{definition}{Definition}
\newtheorem{example}{Example}

\renewcommand{\P}[1]{{\Pr}{\left\{#1\right\}}}

\newcommand{\Exp}[1]{\ensuremath{\exp\left(#1\right)}}

\usepackage{stfloats}
\usepackage{url}
\usepackage{bbm}
\usepackage{cite}
\usepackage{enumerate}
\usepackage{soul}
\usepackage[ colorlinks = true,
linkcolor = blue,
urlcolor  = blue,
citecolor = red,
anchorcolor = green,]{hyperref}

\title{Second-Order Asymptotics for Covert Communication over MIMO AWGN Channels}
\author{Changhong Liu, Jingjing Wang and Lin Zhou

\thanks{C. Liu and J. Wang are with the School of Cyber Science and Technology, Beihang University (Emails: \{liuchanghong, drwangjj\}@buaa.edu.cn).}
\thanks{L. Zhou is with the School of Automation and Intelligent Manufacturing, Southern University of Science and Technology (Email: zhoul9@sustech.edu.cn).}
}

\begin{document}
\maketitle

\begin{abstract}
As claimed in International Telecommunications Union (ITU) Recommendation ITU-R M.2160, 6G communication systems require extremely high-security and low-latency communication, necessitating the study of covert communication operating at finite blocklengths. In the point-to-point (P2P) setting, covert communication enables a transmitter to send messages reliably over a noisy channel to a legitimate receiver without being detected by any third party. Under the covertness metric of Kullback–Leibler divergence (KLD), we derive exact second-order asymptotics for P2P covert communication over a multiple-input multiple-output (MIMO) additive white Gaussian noise (AWGN) channel. In particular, our theoretical benchmarks refine the first-order asymptotics of Wang and Bloch (TIFS 2021), which is known as the square root law by showing that the non-asymptotic maximal number of transmitted messages has a backoff that scales in the order $\Theta(n^{\frac{1}{4}})$ beyond the first-order term scaling in the order $\Theta(n^{\frac{1}{2}})$ when the blocklength is $n$. Thus, our second-order asymptotic bound provides a better approximation to the finite blocklength performance of optimal codes. Furthermore, compared with the single antenna result of Yu \emph{et al.} (arXiv 2023), we demonstrate the impact of the number of antennas $m$ and reveal spatial diversity gains of MIMO, advocating the use of MIMO for covert communication to achieve a high transmission rate. In contrast to the indirect covertness analysis in Yu \emph{et al.} (arXiv 2023), we explicitly bound the KLD between the noise distribution and Willie's actual output distribution induced by truncated complex Gaussian codebooks, accounting for codebook selection, key averaging and codeword expurgation. Our analysis shows that the transmission power for covert communication vanishes as the blocklength $n$ increases. Thus, to apply the Berry–Esseen Theorem, we judiciously analyze the finite blocklength performance of MIMO communication by modifying critical steps to deal with vanishing second and third absolute moments of information densities that rely on blocklength, which is in stark contrast with the non-covert case.
\end{abstract}


\section{Introduction}
In 2023, the International Telecommunications Union (ITU) highlights the growing demand for both low latency and high security in 6G communication systems \cite{vizzarri20246g}.
In 5G, a typical scenario is ultra-reliable low-latency communication (URLLC), which finds diverse applications including industrial automation, vehicular networks, and telemedicine~\cite{popovski2019wireless, mahmood2023ultra, liu2016physical}.
In upcoming 6G, the tolerable latency is set to be as low as 0.1 millisecond, which is one-hundredth of the tolerable latency in 5G \cite{letaief2019roadmap}. Theoretical analyses for short blocklength transmission schemes are indispensable \cite{cocskun2019efficient}, which are known as finite blocklength (FBL) analysis and second-order asymptotics \cite{tan2014asymptotic, zhou2023finite,zhou2026lowlatency}. For the non-covert single antenna channels, the second-order asymptotics is tight in the sense of approximating the performance of optimal codes for blocklengths of hundreds \cite{polyanskiy_channel_2010}.
Yushkevich \cite{yushkevich1953limit} pioneered the theoretical study of second-order asymptotics in point-to-point (P2P) source coding, while Strassen \cite{strassen1962asymptotische} generalized it to P2P channel coding. The above results were rediscovered by Hayashi \cite{hayashi2009information} and by Polyanskiy, Poor, and Verd\'u \cite{polyanskiy_channel_2010}, which have now been used as building blocks to study low-latency wireless communication systems. Recent advances of finite blocklength analyses are summarized in \cite{tan2014asymptotic, zhou2023finite,zhou2026lowlatency}.

To meet the high-security requirements of 6G communications, physical layer techniques are increasingly needed to protect wireless transmissions against hostile adversaries. To combat the warden with unlimited computation power, Shannon \cite{shannon1949communication} pioneered the study of physical layer security to safeguard the content of legitimate communication. Follow up studies include key generation \cite{ahlswede1993kg, Maurer1993KG, Zhou2020, Huishuai2014Three} and wiretap channels \cite{wyner1975wire, Bloch2011PhysicalLayer}.
However, these studies are inadequate for sensitive scenarios, where the behavior of communication matters. To address this problem, covert communication \cite{bash_limits_2013}, a.k.a., the low probability of detection (LPD) communication, was proposed. The goal is to protect the behavior of legitimate transmission so that any warden cannot detect reliably whether the legitimate users are communicating or not.
Bash, Goeckel, and Towsley \cite{bash_limits_2013} initiated the study of covert communication over additive white Gaussian noise (AWGN) channels and revealed the square root law. Specifically, it was shown that the number of bits, which can be covertly and reliably transmitted, scales with the square root of the number of channel uses. As a result, the usual capacity of covert communication equals zero while the number of transmitted bits still grows with blocklength. To characterize the theoretical benchmark, the exact coefficient of the square root law can be named the first-order covert rate. In this direction, Wang, Wornell, and Zheng \cite{wang_fundamental_2016} characterized the first-order covert rate for any discrete memoryless channel (DMC) and AWGN channel. Bloch \cite{bloch_covert_2016} proposed a coding scheme based on channel resolvability, achieving covert and reliable communications over any DMC. Subsequently, the above theoretical limits for covert communication have been generalized to various scenarios under different channel conditions~\cite{ta2019covert, tahmasbi2019covert,gagatsos2020covert, wang2021covert, bouette2024covert} and to multi-user communication~\cite{soltani2018covert, arumugam2019covert, tan2018time}.

All above studies of covert communication focused on first-order asymptotics that characterize the dominant term of the maximal message size as the blocklength increases. Such result is accurate only when the tolerable latency is extremely large. To account for low-latency covert communication, a more refined analysis concerning FBL performance is required. In contrast to the non-covert case, the FBL analysis for covert communication is largely unexplored with few exceptions concerning second-order asymptotics that approximate the FBL performance. Specifically, Tahmasbi and Bloch \cite{tahmasbi_first-_2019} studied the first- and second-order asymptotics of single-antenna covert communication for any binary DMC. For AWGN channels, Yu, Wei, and Luo \cite{yu_finite_2021} derived achievability and converse bounds on the covert transmission rate when random coding is used under reliability performance criteria of both maximal error probability and average error probability. Building on~\cite{yu_finite_2021}, Yu \emph{et al.} \cite{yu_second_2023} characterized the second-order asymptotics of covert communication over any AWGN channel.

To improve transmission rate, multiple antennas can be used to form multiple-input multiple-output (MIMO) communication systems. MIMO is critical to achieve high-rate covert communication. Recent advances of covert MIMO wireless communication lie mainly in optimization analyses, e.g.,~\cite{shmuel2021multi, chen2021multi, xu2025collaborative}, where the gains of MIMO over single-antenna communication channel are revealed preliminarily. In contrast, rigorous information-theoretic studies for MIMO covert communication are limited.
Specifically, Abdelaziz and Koksal \cite{abdelaziz2017fundamental} proved that the square root law holds for MIMO covert communication over AWGN channels, including the setting where only the main-channel CSI is available at the transmitter, and highlighted that the first-order covert rate increases with the number of antennas. Bendary, Abdelaziz, and Koksal \cite{bendary2021achieving} showed that a positive covert capacity can be achieved by exploiting the null space of the warden's channel. Subsequently, Wang and Bloch \cite{wang_covert_2021} characterized the first-order covert rate under a variational distance covertness constraint and considered a class of uncertain warden channels subject to rank and spectral norm constraints.
However, the second-order asymptotics for MIMO covert communication is not available. In this paper, we address this research gap by deriving the exact second-order asymptotics for covert communication over a MIMO AWGN channel, revealing the impact of the blocklength on the performance of optimal covert codes and demonstrating the spatial gain of low-latency MIMO covert communication. Our contributions are summarized as follows.

\subsection{Main Contributions}
Under the Kullback--Leibler divergence (KLD) covertness metric, we characterize the exact second-order asymptotics for covert communication over MIMO AWGN channels. Specifically, we bound the first and second dominant terms for the maximal number of transmitted messages with respect to the blocklength $n$: the first-order result follows the square root law and scales in the order of $\Theta(n^{\frac{1}{2}})$ while the second-order result scales in the order of $\Theta(n^{\frac{1}{4}})$. The exact coefficients of the first two terms are characterized, both of which are functions of the traces for the channel matrices involving legitimate users and the warden. Our results bring insights beyond first-order asymptotics in \cite[Theorem 1]{wang_covert_2021}, which are illustrated via numerical examples. Specifically, Fig. \ref{fig:second_order} advocates the study of second-order asymptotics for covert communication by demonstrating the large gap between first- and second-order asymptotics, especially when the blocklength is small, corresponding to low-latency communication.
Fig. \ref{fig:antenna_m} further demonstrates that for a fixed blocklength, the second-order asymptotics increases as the number of antennas increases, while the gap between the first- and second-order asymptotics also becomes more pronounced, advocating both the use of MIMO to improve the covert transmission rate and the necessity of second-order analysis.

Our proof steps are significantly different from existing first-order analyses of covert communication over MIMO AWGN channels \cite{wang_covert_2021}, the second-order analyses of covert communication over single-antenna AWGN channels \cite{yu_second_2023} and the second-order analyses of MIMO AWGN channels without the covertness constraint \cite{poly_Channel_2010}.
Firstly, the proof steps for the first-order asymptotics in \cite{wang_covert_2021} only considered the dominant first-order term that scales in the order of $\Theta(\sqrt{n})$ relative to the blocklength $n$, where higher-order terms were ignored.
To capture the ignored second-order asymptotics, one would need to do further refined analyses for both the reliability and the covertness constraints. To do so, we derive new non-asymptotic bounds, adapt the Berry--Esseen theorem \cite[Theorem~44]{polyanskiy_channel_2010} under a vanishing power regime, and derive a  covert power bound so that the higher-order approximation error does not alter the second-order term.
Secondly, \cite{yu_second_2023} considers single-antenna real-valued AWGN channels, while we consider complex-valued MIMO AWGN channels. After applying generalized singular value decomposition (GSVD)~\cite{khisti2010secure,paige1981towards}, we analyze a decoder that uses information density involving all sub-channels and optimize the power allocation vector across the GSVD sub-channels by jointly considering the gains of the legitimate receiver's and the warden's channels, as well as the reliability and covertness constraints. Furthermore, instead of following the covertness analysis based on the quasi-$\eta$-neighborhood in~\cite{yu_second_2023}, we analyze the covertness constraint by explicitly bounding the KLD between Willie's actual output distribution and the noise distribution. To satisfy the maximal error probability constraint over messages and keys, we select codebooks whose error bound due to competing codewords is sufficiently small when averaged over messages, and then remove from each chosen codebook the codewords whose individual error bound exceeds a prescribed threshold.
The main difficulty is to quantify how codebook selection and codeword expurgation change the output distribution when averaging over a finite key set. Specifically, we analyze the entropy of the codebook acceptance indicator to control the change caused by selection, show that there exists a sufficiently large key set for which the output averaged over keys approximates the output averaged over chosen codebooks, and analyze the effect of codeword expurgation. These steps yield an upper bound on the expected KLD between Willie's actual output distribution and the noise distribution.
Thirdly, existing finite blocklength analyses for non-covert MIMO channels \cite[Theorem~78]{poly_Channel_2010} cannot be applied directly to yield our results. On the one hand, the standard Berry--Esseen theorem \cite[Theorem~44]{polyanskiy_channel_2010} cannot be applied directly, since the vanishing power changes the orders of the variance and the third absolute moment of the information density. On the other hand, the classical water-filling strategy used in \cite[Theorem~78]{poly_Channel_2010} is no longer optimal under the covertness constraint \cite[Section~III]{wang_covert_2021}. To address these issues, we prove that the third absolute moment of the information density is bounded by $O(n^{-\frac{3}{4}})$, and perform a careful power allocation analysis under the covertness constraint.

We next clarify our contributions beyond existing studies \cite{tahmasbi_first-_2019, yu_second_2023, abdelaziz2017fundamental,bendary2021achieving, wang_covert_2021}. Firstly, most previous studies \cite{abdelaziz2017fundamental, bendary2021achieving, wang_covert_2021} focused on the first-order asymptotics, which is inaccurate for low-latency communication. We complement these studies by deriving the second-order asymptotics that approximates the performance of low-latency covert communication over MIMO AWGN channels. Secondly, although \cite{tahmasbi_first-_2019, yu_second_2023} studied the second-order asymptotics, both papers were restricted to the single-antenna case and \cite{tahmasbi_first-_2019} concerned any DMC.
In this paper, we generalize \cite{tahmasbi_first-_2019, yu_second_2023} to MIMO with complex-valued AWGN channels by addressing several technical challenges as outlined in the above paragraph.

\subsection{Organization of the Paper}
The rest of the paper is organized as follows. In Section \ref{2section_model_mainresults}, we formulate the problem by specifying the system model, the code definition and theoretical benchmarks for covert communication over MIMO AWGN channels. Subsequently, in Section \ref{section_main_results}, we present our main results with discussions. Sections \ref{3section_achieve_epsilon} and \ref{section:converse proof} prove the achievability and the converse parts, respectively. Finally, in Section \ref{section:conclusion}, we conclude our paper and discuss future research directions. For smooth presentation, the proofs of supporting lemmas are deferred to the appendices.

\subsection{Notation}
The sets of real numbers, positive real numbers, complex numbers and integers are denoted by $\bbR$, $\bbR_+$, $\bbC$, $\bbN$, respectively. For any two integers $(a,b)\in\bbN^2$, we use $[a:b]$ to denote the set of integers between $a$ and $b$, and $[a]$ to denote $[1:a]$. We use calligraphic font (e.g., $\calX$) to denote all sets. Random variables are in capital (e.g., $X$) and their realizations are in lower case (e.g. $x$). Random vectors of length $n\in\bbN$ and their particular realizations are denoted as $X^n:=(X_1,\ldots,X_n)$ and $x^n:=(x_1,\ldots,x_n)$, respectively. We use $\|\cdot\|$ to denote the $\ell_2$ norm of a vector and the Frobenius norm of a matrix. Given a matrix, we use $\tr(\cdot)$ and $\det(\cdot)$ to denote its trace and determinant, respectively. We use $\bbo(\cdot)$ to denote the indicator function, use logarithms with base $e$ and adopt the standard asymptotic notations such as $\Theta(\cdot)$, $O(\cdot)$ and $o(\cdot)$ (cf. \cite{cormen2022introduction}). Given any integer $a\in\bbN$, we use $\bI_a$ to denote the identity matrix of size $a\times a$. The probability density function (pdf) of a circularly-symmetric complex Gaussian random vector with a covariance matrix is denoted by $\calC\calN(\mathbf{0},\cdot)$.
The complementary Gaussian cumulative distribution function is denoted by $Q(x):=\int_x^\infty \frac{1}{\sqrt{2\pi}}e^\frac{-t^2}{2}\rmd t$ and its inverse function is denoted by $Q^{-1}(\cdot)$. The set of all probability distributions on an alphabet $\calX$ is denoted by $\calP(\calX)$ and the set of all conditional probability distributions from $\calX$ to $\calY$ is denoted by $\calP(\calY|\calX)$. For any $(x,y)\in\calX\times\calY$, the information density is defined as $i(x;y):=\log\frac{\rmd P_{Y|X=x}}{\rmd P_Y}(y)$. Given a continuous alphabet $\calX$ and any two distributions $P$ and $Q$ with pdf $f_P$, $f_Q$,\footnote{We use $P$ to denote a probability measure on a continuous alphabet $\calX$, and $f_P$ to denote its pdf.} the total variation distance (TVD) between $P$ and $Q$ is defined as $\bbV(P,Q):=\frac{1}{2}\int_\calX |f_P(x)-f_Q(x)|\rmd x$, and the KLD is defined as $\bbD(P\|Q):=\int_\calX f_P(x)\log\frac{f_P(x)}{f_Q(x)}\rmd x$.

\section{Problem Formulation} \label{2section_model_mainresults}
\subsection{System Model}
\label{sec:2.1 channel model}
\begin{figure}[tb]
\centering
\includegraphics[width=0.75\columnwidth]{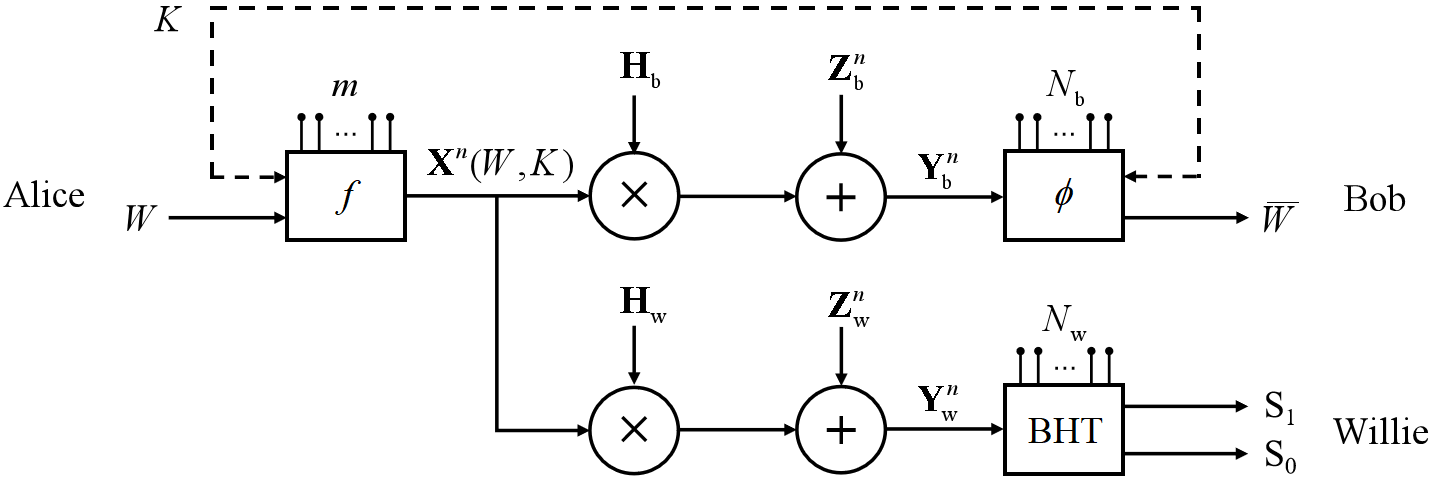}
\caption{System model for covert communication over MIMO AWGN channels.}
\label{fig: covert system model}
\end{figure}
Fix six integers $(m,n,M,L,N_\rmb,N_\rmw)\in\bbN^6$ and five alphabets $(\calX,\calY_\rmb,\calY_\rmw,\calZ_\rmb,\calZ_\rmw)\subseteq \bbC^5$. As shown in Fig.~\ref{fig: covert system model}, we study covert communication over MIMO AWGN channels with three parties: the transmitter Alice with $m$ antennas, the receiver Bob with $N_\rmb$ antennas and the warden Willie with $N_\rmw$ antennas.
We use channel matrices $\bH_\rmb \in \bbC^{N_\rmb \times m}$ and $\bH_\rmw \in \bbC^{N_\rmw \times m}$ to represent the deterministic channel gains from Alice to Bob and Willie, respectively. When $m=N_\rmb=N_\rmw=1$, the matrices $\bH_\rmb$ and $\bH_\rmw$ reduce to complex scalars. This corresponds to the single-antenna scenario studied in \cite{yu_second_2023}, when the complex scalars are further reduced to real values.

There are two states $\rmS_0$ and $\rmS_1$. Under $\rmS_0$, Alice is not transmitting anything so that Bob and Willie receive i.i.d. additive noise $\bZ_\rmb^n=(\bZ_{\rmb,1},\ldots,\bZ_{\rmb,n})$ and $\bZ_\rmw^n=(\bZ_{\rmw,1},\ldots,\bZ_{\rmw,n})$, respectively. Note that $\bZ_\rmb^n$ is generated i.i.d. from $\calC\calN(\mathbf{0},\bI_{N_\rmb})$ and $\bZ_\rmw^n$ is generated i.i.d. from $\calC\calN(\mathbf{0},\bI_{N_\rmw})$. Under state $\rmS_1$, the transmission process is as follows. Alice aims to transmit a uniformly distributed message $W\in[M]$ reliably to Bob and covertly over the warden Willie, with $n$ channel uses.
Consistent with \cite[Section I]{wang_fundamental_2016}, we do not assume that the warden Willie suffers a noisier channel than Bob. In this setting, LPD communication is impossible without a secret key~\cite{bash_limits_2013,wang_fundamental_2016,bloch_covert_2016,tahmasbi_first-_2019,abdelaziz2017fundamental,wang_covert_2021}.
Instead, consistent with~\cite{bash_limits_2013,wang_fundamental_2016,abdelaziz2017fundamental}, we assume that Alice and Bob share a sufficiently long and uniformly distributed secret key $K\in[L]$, but we are not concerned with the key length in this paper.
The key is used to randomize the encoder by selecting a realization of the random codebook generated according to the prescribed input distribution. Bob knows the key and therefore knows the corresponding codebook, whereas Willie does not. Fix any $i\in[n]$. In the $i$-th channel use, the legitimate transmitter Alice generates a channel input $\bX_i(W,K) \in \calX^{m}$ with encoder $f$, which is passed over two AWGN channels: for legitimate receiver Bob, the additive noise $\bZ_{\rmb,i} \in \calZ_\rmb^{N_\rmb}$ corrupts the channel input and yields the noisy channel output $\bY_{\rmb,i} \in \calY_\rmb^{N_\rmb}$; for the warden Willie, the additive noise $\bZ_{\rmw,i} \in \calZ_\rmw^{N_\rmw}$ corrupts the channel input and yields the noisy channel output $\bY_{\rmw,i} \in \calY_\rmw^{N_\rmw}$. Specifically, Bob and Willie's received signals at the $i$-th channel use are
\begin{align}
\bY_{\rmb,i}&=\bH_\rmb\bX_i(W,K)+\bZ_{\rmb,i},\label{equ_model_awgn_yb}\\*
\bY_{\rmw,i}&=\bH_\rmw\bX_i(W,K)+\bZ_{\rmw,i},\label{equ_model_awgn_yw}
\end{align}
respectively. After $n$ channel uses, with channel outputs $\bY^n_\rmb=(\bY_{\rmb,1},\ldots,\bY_{\rmb,n})$ and the key $K$, Bob uses a decoder $\phi$ to generate an estimate $\barW$ of the transmitted message $W$. Simultaneously, the warden Willie uses $\bY^n_\rmw=(\bY_{\rmw,1},\ldots,\bY_{\rmw,n})$ to discriminate between states $\rmS_0$ and $\rmS_1$ via binary hypothesis testing (BHT).

The channel matrices $\bH_\rmb$ and $\bH_\rmw$ are assumed to be known by all three parties. Furthermore, we assume that both matrices have full rank and $\rank(\bH_\rmb)=\rank(\bH_\rmw)=m$, which implies that the number of Alice's antennas $m$ is no greater than those of Bob $N_\rmb$ and Willie $N_\rmw$. The above assumption is consistent with \cite{wang_covert_2021} and is introduced to avoid the following degenerate cases: (i) if the channel matrix $\bH_\rmb$ does not have full rank, the null space of $\bH_\rmb$ exists, i.e., there exists a vector $\bx\neq\bf0$ such that $\bH_\rmb\bx=\bf0$. In this case, Bob cannot observe signals transmitted in the null space of $\bH_\rmb$. Without loss of performance, Alice could de-activate the corresponding transmit antennas to ensure reliability; (ii) if the channel matrix $\bH_\rmw$ does not have full rank, Alice can transmit a message covertly in the non-trivial null space of $\bH_\rmw$, and therefore overcome the square root law; (iii) when either $N_\rmb<m$ or $N_\rmw<m$, even if both $\bH_\rmb$ and $\bH_\rmw$ have full rank, it follows that either $\rank(\bH_\rmb)<m$ or $\rank(\bH_\rmw)<m$, leading to non-trivial column null spaces. Analogously, in this case, Alice can use less than $m$ antennas to ensure reliability when $\rank(\bH_\rmb)<m$ and can transmit covertly using transmit antennas' spatial domain when $\rank(\bH_\rmw)<m$.

We can decompose the channel matrices $(\bH_\rmb,\bH_\rmw)$ using GSVD~\cite{khisti2010secure,paige1981towards} as follows:
\begin{align}
\bH_\rmb&=\bU^\prime_\rmb\bL_\rmb\bOmega^{-1}\bPhi^\rmH=\bU_\rmb\bLambda_\rmb\bV^\rmH,\label{eq2:gsvd Hb}\\*
\bH_\rmw&=\bU^\prime_\rmw\bL_\rmw\bOmega^{-1}\bPhi^\rmH=\bU_\rmw\bLambda_\rmw\bV^\rmH,\label{eq2:gsvd Hw}
\end{align}
where the matrices $\bPhi\in\bbC^{m\times m}$, $\bU^\prime_\rmb\in\bbC^{N_\rmb\times N_\rmb}$ and $\bU^\prime_\rmw\in\bbC^{N_\rmw\times N_\rmw}$ are unitary, the matrix $\bOmega\in\bbC^{m\times m}$ is lower triangular and non-singular while the matrix $\bV^\rmH:=\bOmega^{-1}\bPhi^\rmH$. The matrix $\bL_\rmb\in\bbC^{N_\rmb\times m}$ is diagonal, where the diagonal values are positive singular values $(\lambda_{\rmb,1},\ldots,\lambda_{\rmb,m})$ of the matrix $\bH_\rmb$. Similarly, the matrix $\bL_\rmw\in\bbC^{N_\rmw\times m}$ is diagonal, where the diagonal values are positive singular values $(\lambda_{\rmw,1},\ldots,\lambda_{\rmw,m})$ of the matrix $\bH_\rmw$. The matrices $\bU_\rmb\in\bbC^{N_\rmb\times m}$ and $\bU_\rmw\in\bbC^{N_\rmw\times m}$ are obtained by taking the first $m$ columns of $\bU^\prime_\rmb$ and $\bU^\prime_\rmw$, respectively, and the diagonal matrices $(\bLambda_\rmb,\bLambda_\rmw)$ are defined as $
\bLambda_\rmb=\diag\big(\lambda_{\rmb,1},\ldots,\lambda_{\rmb,m}\big)$ and $\bLambda_\rmw=\diag\big(\lambda_{\rmw,1},\ldots,\lambda_{\rmw,m}\big)$. To illustrate GSVD, we present two examples below.

\begin{example}
\label{example:1}
Set $m = 2$, $N_\rmb=N_\rmw=3$. Let the channel matrices be
\begin{align}
\bH_\rmb =
\begin{bmatrix}
1 & 2 \\* 0 & 1 \\* 1 & 0
\end{bmatrix}, \quad
\bH_\rmw =
\begin{bmatrix}
1 & 0 \\* 0 & 1 \\* 1 & 1
\end{bmatrix}.\notag
\end{align}
Both matrices have full rank with $\rank(\bH_\rmb)=\rank(\bH_\rmw)=2$. The GSVD decomposes the two channels as
\begin{align}
\bH_\rmb = \bU_\rmb \bLambda_\rmb \bV^\rmH, \quad
\bH_\rmw = \bU_\rmw \bLambda_\rmw \bV^\rmH, \notag
\end{align}
where
\begin{align}
\bU_\rmb =
\begin{bmatrix}
0.26 & -0.87 \\* -0.32 & -0.48 \\* 0.91 & 0.08
\end{bmatrix}, \quad
\bLambda_\rmb =
\begin{bmatrix}
0.66 & 0 \\* 0 & 0.85
\end{bmatrix}, \notag
\end{align}
\begin{align}
\bU_\rmw =
\begin{bmatrix}
0.81 & 0.14 \\* -0.29 & -0.77 \\* 0.52 & -0.63
\end{bmatrix}, \quad
\bLambda_\rmw =
\begin{bmatrix}
0.75 & 0 \\* 0 & 0.53
\end{bmatrix}, \notag
\end{align}
\begin{align}
\bV^\rmH =
\begin{bmatrix}
1.77 & 0.31 \\* -0.93 & -2.63
\end{bmatrix}. \notag
\end{align}
This way, both MIMO AWGN channels $(\bH_\rmb,\bH_\rmw)$ are converted into two parallel sub-channels. Along each generalized singular direction, Bob and Willie observe effective channel gains $\{\lambda_{\rmb,j}\}_{j\in[2]}$ and $\{\lambda_{\rmw,j}\}_{j\in[2]}$, respectively. Such a decomposition allows the transmitter Alice to perform precoding to fully use the transmit antennas (cf. Section~\ref{subsec:4.1}).
\end{example}

\begin{example}
\label{example:2}
Set $m=N_\rmb=N_\rmw=2$. Let the channel matrices be
\begin{align}
\bH_\rmb =
\begin{bmatrix}
3 + 2i & 2 - i \\*
2 + i & 2 + 3i
\end{bmatrix}, \quad
\bH_\rmw =
\begin{bmatrix}
2 - 2i & 1 + i \\*
1 + 2i & 2 - i
\end{bmatrix}. \notag
\end{align}
Both matrices have full rank and $\rank(\bH_\rmb) = \rank(\bH_\rmw) = 2$. The GSVD decomposition of these two channels satisfies
\begin{align}
\bH_\rmb = \bU_\rmb \bLambda_\rmb \bV^\rmH, \quad
\bH_\rmw = \bU_\rmw \bLambda_\rmw \bV^\rmH, \notag
\end{align}
where
\begin{align}
\bU_\rmb =
\begin{bmatrix}
0.39 + 0.70i & -0.59 - 0.07i \\*
0.22 - 0.55i & -0.42 - 0.69i
\end{bmatrix}, \quad
\bLambda_\rmb =
\begin{bmatrix}
0.63 & 0 \\*
0 & 0.88
\end{bmatrix}, \notag
\end{align}
\begin{align}
\bU_\rmw =
\begin{bmatrix}
0.28 - 0.73i & -0.61 - 0.13i \\*
-0.16 + 0.60i & -0.78 - 0.08i
\end{bmatrix}, \quad
\bLambda_\rmw =
\begin{bmatrix}
0.78 & 0 \\*
0 & 0.48
\end{bmatrix}, \notag
\end{align}
\begin{align}
\bV^\rmH =
\begin{bmatrix}
3.95 & -1.77 - 0.04i \\*
-3.93 & -4.57 + 0.97i
\end{bmatrix}. \notag
\end{align}
Thus, each of the two complex field MIMO AWGN channels $(\bH_\rmb,\bH_\rmw)$ is converted into two parallel sub-channels with real value effective channel gains.
\end{example}

Furthermore, we assume that the legitimate receiver Bob does know when Alice is sending a message. Specifically, the legitimate users Alice and Bob can use part of their secret key to perform synchronization prior to transmission. They could choose a sufficient number of sequences such that each sequence induces an output distribution that is different from the noise distribution, but the average output distribution of these sequences induces an output distribution that is sufficiently close to the noise distribution. When data transmission is needed, Alice picks one of these sequences and sends to Bob as a synchronization signal, indicating the exact time for data transmission. Since the secret key is shared only by legitimate parties, the warden Willie cannot know the exact transmission time.

\subsection{Performance Metric}
\label{sec:II-B}
Fix three integers $(n,M,L)\in\bbN^3$.
\begin{definition}
An $(n,M,L)$-code for a MIMO AWGN channel consists of an encoder $f:[M]\times[L]\to\calX^{m\times n}$ and a decoder $\phi:\calY_\rmb^{N_\rmb\times n}\times[L]\to [M]$.
\end{definition}
To evaluate the performance of an $(n,M,L)$-code, the maximal error probability and the covertness level are adopted as the reliability and security measures, respectively. Specifically, the maximal error probability is defined as follows.
\begin{align}
\label{eq:reliability maximal error}
\rmP_\rme^{(n)}:=\max_{w\in[M]}\max_{k\in[L]}\Pr\big\{\barW\neq W|W=w,K=k\big\}.
\end{align}
The covertness analysis is related with error probabilities of BHT done by Willie. In BHT, there are two types of error events: Type–I error (or false alarm) occurs when Willie incorrectly rejects $\rmS_0$ and Type–II error (or missed detection) occurs when Willie incorrectly accepts $\rmS_0$. Let Type–I and Type–II error probabilities be denoted by $\alpha$ and $\beta$, respectively. To ensure covertness, one needs to maximize $\alpha+\beta$. Ideally, one would like $\alpha+\beta=1$, which corresponds to the case where Willie randomly guesses whether Alice is transmitting a message to Bob or not.

Note that under state $\rmS_0$ when Alice is not transmitting a message, the channel output at Willie $\bY_\rmw^n$ is the additive noise $\bZ_\rmw^n$ that is generated i.i.d. from $\calC\calN(\mathbf{0},\bI_{N_\rmw})$. Under state $\rmS_1$, when Alice is transmitting the message $W$, the channel output at Willie $\bY_\rmw^n=(\bY_{\rmw,1},\ldots,\bY_{\rmw,n})$ satisfies that for each $i\in[n]$, $\bY_{\rmw,i}=\bH_\rmw \bX_i(W,K)+\bZ_{\rmw,i}$. For ease of notation, let the distribution of Willie's output $\bY_\rmw^n$ under states $(\rmS_1,\rmS_0)$ be denoted by $(Q_1^{(n)},Q_0^{(n)})$, respectively.
Consistent with \cite[Eq. (19)]{tahmasbi_first-_2019} and \cite[Eq. (4)]{wang_covert_2021}, $Q_1^{(n)}$ denotes the distribution of $\bY_\rmw^n$ induced by the randomized encoder and averaged over the transmitted message and the shared key.
It follows from \cite[Theorem 13.1.1]{lehmann1986testing} that for optimal tests of BHT, the sum of Type–I and Type–II error probabilities is related with TVD via $\alpha+\beta=1-\bbV(Q_1^{(n)}, Q_0^{(n)})$. As a result, TVD has been adopted as a metric for covertness \cite{che2013reliable, wang_covert_2021} due to its relevance to the performance of Willie~\cite[Section II-B]{tahmasbi_first-_2019}. Specifically, when TVD $\bbV(Q_1^{(n)}, Q_0^{(n)})$ approaches zero, Willie cannot find any test to discriminate between states $\rmS_0$ and $\rmS_1$. However, TVD is generally difficult to compute, especially for product distributions. Instead, KLD is easy to compute and related with TVD via Pinsker's inequality~\cite[Lemma 11.6.1]{cover1999elements}: $\bbV(Q_1^{(n)}, Q_0^{(n)})\leq \sqrt{\frac{1}{2}\bbD(Q_1^{(n)} \| Q_0^{(n)})}$. Furthermore, KLD is related with the performance of Willie's BHT for covert communication in \cite[Appendix A]{bloch_covert_2016}. Therefore, consistent with \cite{wang_fundamental_2016, bloch_covert_2016, yu_second_2023}, we adopt KLD as the covertness level:
\begin{align}
\rmP_\rmc^{(n)}:=\bbD(Q_1^{(n)}\|Q_0^{(n)}).
\end{align}

The theoretical benchmark of covert communication characterizes the tradeoff among the maximal number of transmitted messages, the error probability, and the covertness level as a function of the blocklength. Specifically, given a blocklength $n\in\bbN$,  an error probability constraint $\varepsilon\in(0,1)$ and a covertness constraint $\delta\in\bbR_+$, the fundamental limit is defined as
\begin{align}
\label{eq2:both constraints}
M^*(n,\varepsilon,\delta):=\sup\big\{M\in\bbN:\exists~L\in\bbN~\mathrm{and}~\mathrm{an}~(n,M,L)\mathrm{-code}~\mathrm{s.t.}~\rmP_\rme^{(n)}\leq\varepsilon~\text{and}~\rmP_\rmc^{(n)}\leq\delta\big\}.
\end{align}
Note that $M^*(n,\varepsilon,\delta)$ denotes the maximal number of messages that can be transmitted reliably and covertly, with maximal error probability no greater than $\varepsilon$ and covertness level no greater than $\delta$. For almost any single-antenna DMC and AWGN channel, it follows from \cite{wang_fundamental_2016,bash_limits_2013,bloch_covert_2016} that
\begin{align}
\log M^*(n,\varepsilon,\delta)=a\cdot \sqrt{n}-b\cdot n^{\frac{1}{4}}+O(\log n),
\end{align}
where $(a,b)\in\bbR_+^2$ are the coefficients of the first- and second-order terms. In this paper, we generalize the above results to MIMO AWGN channels, characterize the first- and second-order coefficients $(a,b)$ explicitly and illustrate the spatial gain of MIMO.

\section{Main Results and Discussions}
\label{section_main_results}
This section presents our second-order asymptotics for covert communication over MIMO AWGN channels. Recall from Section \ref{sec:2.1 channel model} that $m$ is the number of Alice's antennas and $\rank(\bH_\rmb)=\rank(\bH_\rmw)=m$ due to the full rank assumption, and $\bLambda_\rmb=\diag\big(\{\lambda_{\rmb,j}\}_{j\in[m]}\big)$, $\bLambda_\rmw=\diag\big(\{\lambda_{\rmw,j}\}_{j\in[m]}\big)$ are singular values of the deterministic channel matrices $\bH_\rmb$ and $\bH_\rmw$, which characterize the multi-antenna channels from Alice to Bob and from Alice to Willie, respectively. Recall that we use $\tr(\cdot)$ to denote the trace of a matrix. Define the following constant:
\begin{align}
\label{eq:c1}
k:=\sqrt{2\tr(\bLambda_\rmb^4\bLambda_\rmw^{-4})}=\sqrt{2\sum_{j\in[m]}\lambda^4_{\rmb,j}\lambda^{-4}_{\rmw,j}}.
\end{align}

\begin{theorem}
\label{theorem_awgn_second}
Given any $\varepsilon\in(0,1)$, $\delta\in\bbR_+$ and $n\in\bbN$, it follows that
\begin{align}
\log M^*(n,\varepsilon,\delta)
= k(n\delta)^\frac{1}{2} - \sqrt{2k} (n\delta)^\frac{1}{4} Q^{-1}(\varepsilon)+O(\log n).
\end{align}
\end{theorem}

\begin{figure}[tb]
\centering
\includegraphics[width=.6\columnwidth]{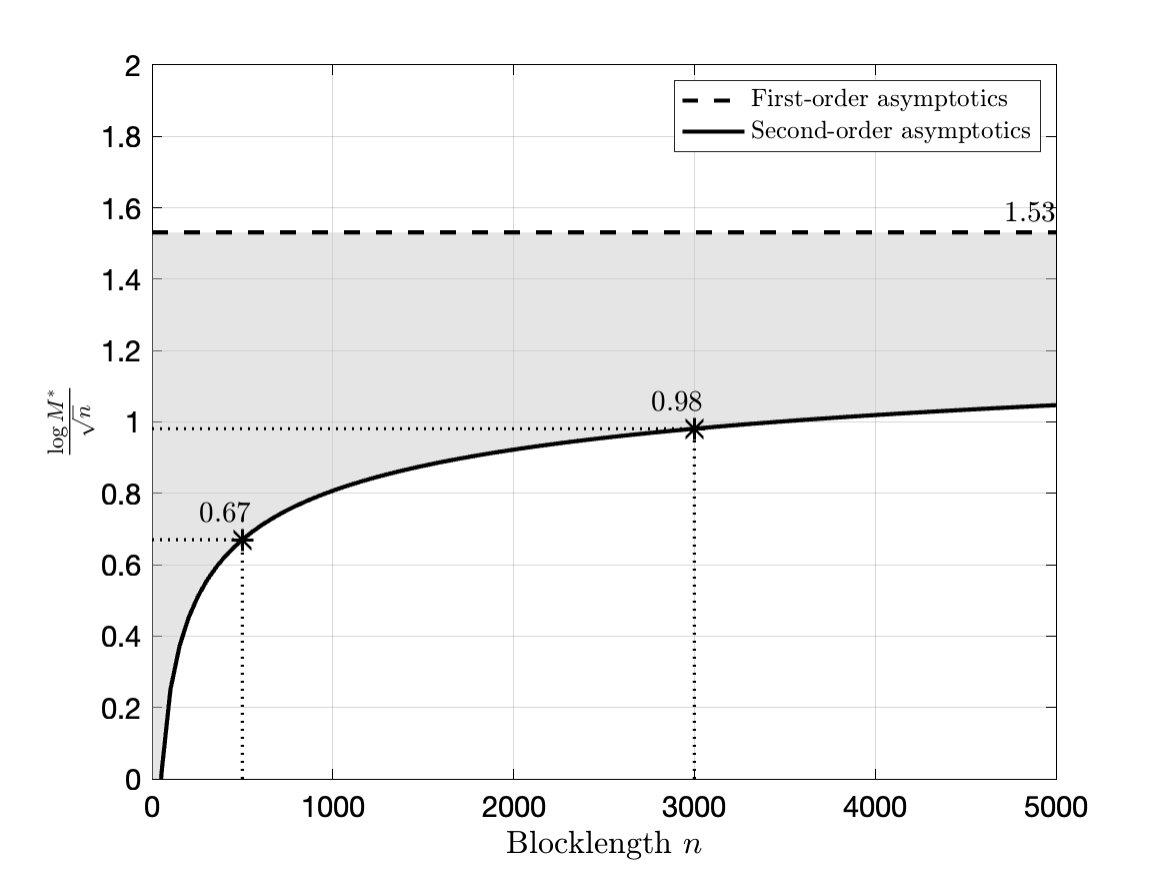}
\caption{Plot of first- and second-order asymptotics for $\frac{\log M^*}{\sqrt{n}}$ as a function of blocklength $n$ when $m=2$, $\varepsilon=0.01$, $\delta=0.1$ for the MIMO AWGN channel in Example \ref{example:2}.
}
\label{fig:second_order}
\end{figure}

\begin{figure}[tb]
\centering
\includegraphics[width=.6\columnwidth]{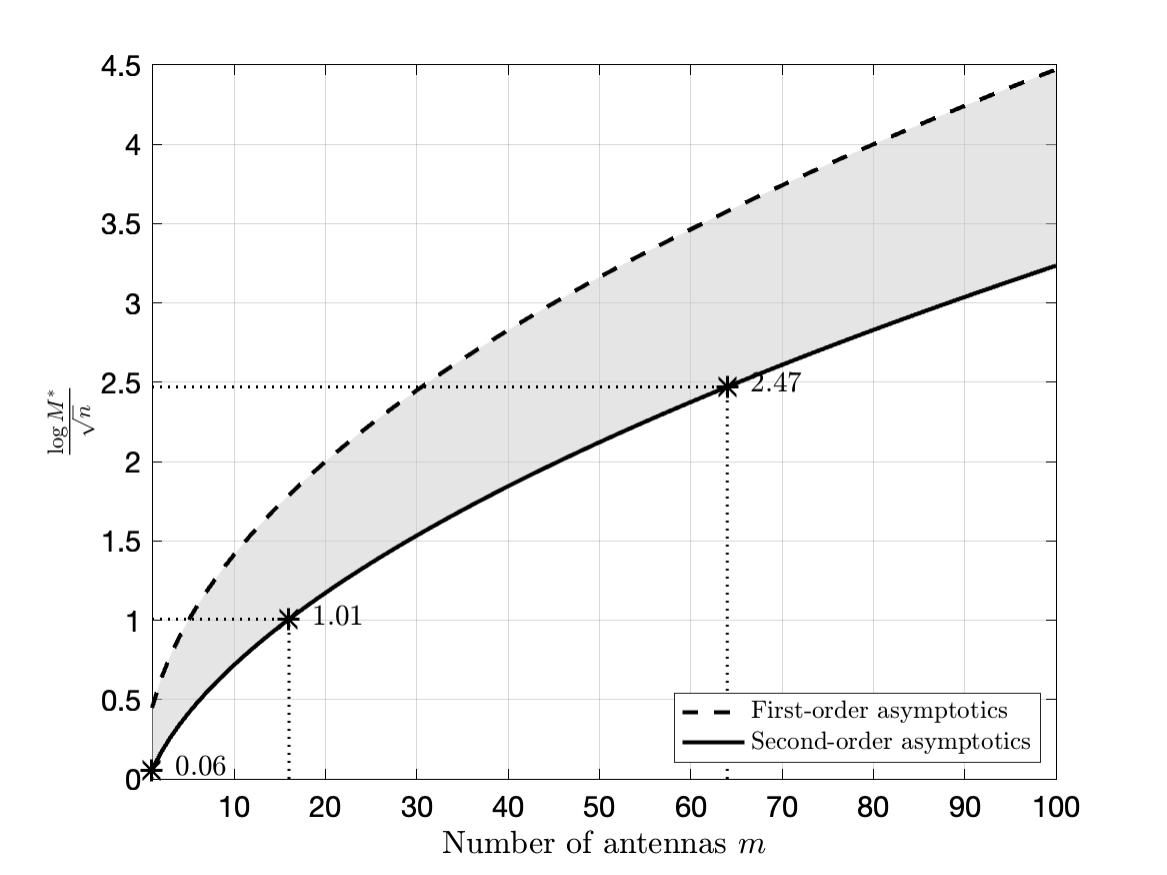}
\caption{Plot of first- and second-order asymptotics for $\frac{\log M^*}{\sqrt{n}}$ as a function of number of antennas $m$ when $n=1000$, $\varepsilon=0.01$, $\delta=0.1$ for MIMO AWGN channels with identical full-rank channel matrices, where $\bH_\rmb = \bH_\rmw$ and the GSVD yields singular values $\lambda_{\rmb,j} = \lambda_{\rmw,j} = \frac{1}{\sqrt{2}}$ for $j\in[m]$.
}
\label{fig:antenna_m}
\end{figure}
The achievability and converse proofs of Theorem \ref{theorem_awgn_second} are provided in Sections \ref{3section_achieve_epsilon} and \ref{section:converse proof}, respectively.

Theorem \ref{theorem_awgn_second} characterizes the maximal number of transmitted messages for covert communication over MIMO AWGN channels, up to second-order asymptotics with a maximal error probability constraint $\varepsilon$ and a covertness constraint $\delta$ under the KLD covertness metric. Our results extend the first-order analysis of Wang and Bloch \cite[Theorem 1]{wang_covert_2021} by providing a second-order characterization. The parameter $k$, which is a function of the traces for channel matrices involving legitimate users and the warden, appears in both first- and second-order terms.
Under the full-rank assumption in Section~\ref{sec:2.1 channel model}, the extra receive dimensions beyond $m$ contain only noise after the GSVD-based unitary transformations. Hence, $N_\rmb$ and $N_\rmw$ do not appear explicitly in Theorem~\ref{theorem_awgn_second}, and their effects are captured through the non-zero generalized singular values in $\bLambda_\rmb$ and $\bLambda_\rmw$.
The first-order term $k(n\delta)^\frac{1}{2}$ is consistent with the well-known square root law \cite[Page 1922]{bash_limits_2013}, \cite[Theorem 1]{wang_covert_2021}, which implies that the first-order covert transmission rate $\lim_{n\to\infty}\frac{\log M^*(n,\varepsilon,\delta)}{\sqrt{n}}$ equals $k\sqrt{\delta}$ and reveals the dependence of the theoretical benchmark on the covertness level.
The first-order term in Theorem~\ref{theorem_awgn_second} contains the same channel gain factor $k$ as the TVD result in \cite[Eq.~(7)]{wang_covert_2021} and is consistent with the KLD result in \cite[Eq.~(67)]{wang_covert_2021}, after expressing both results for $n$ complex channel uses.
The second-order term $-\sqrt{2k}(n\delta)^\frac{1}{4} Q^{-1}(\varepsilon)$ refines the first-order asymptotics by further quantifying the penalty at finite blocklength and by reflecting the dependence on the reliability constraint $\varepsilon$. Specifically, the term $Q^{-1}(\varepsilon)$ reflects the impact of the error probability constraint, while the factor $(n\delta)^\frac{1}{4}$ reveals how the second-order terms scales with the blocklength $n$ and covertness level $\delta$.
We consider complex-valued AWGN channels, whereas \cite{wang_fundamental_2016,yu_second_2023} consider real-valued AWGN channels, thus our first- and second-order coefficients have additional factors $\sqrt{2}$ and $2^{\frac{1}{4}}$, respectively.

Without the covertness constraint, the first-order term scales in the order of $\Theta(n)$ and the second-order term scales in the order of $\Theta(\sqrt{n})$. These first two terms form the second-order asymptotics and approximates the finite blocklength performance of channel coding~\cite{polyanskiy_channel_2010, tan2014asymptotic, zhou2023finite}. Under the covertness constraint, one might believe that the first-order asymptotics suffices to characterize the low-latency performance of optimal codes since the first-order term scales in the order of $\Theta(\sqrt{n})$. However, Theorem \ref{theorem_awgn_second} suggests otherwise. In particular, our second-order term scaling in the order of $\Theta(n^\frac{1}{4})$ refines the first-order term by quantifying the precise cost of maintaining reliability and covertness at finite blocklength, which is much higher than the non-covert case third-order rate that scales in the order of $O(\log n)$ \cite{poly_Channel_2010}. This additional term is crucial, especially when the blocklength $n$ is small to moderate. Ignoring the second-order term would overestimate the covert transmission rate, especially in practical communication scenarios where blocklength is finite as illustrated in Fig. \ref{fig:second_order}.
We plot the first- and second-order asymptotics for the covert transmission rate $\frac{\log M^*}{\sqrt{n}}$ as a function of the blocklength $n$ when $m=2$, $\varepsilon=0.01$, $\delta=0.1$ for the MIMO AWGN channel in Example \ref{example:2}. The dashed line represents the first-order asymptotics while the solid line represents the second-order asymptotics. The gray shaded area characterizes the gap between the first- and second-order asymptotics. When $n = 3000$, the second-order term $-\sqrt{2k} (n\delta)^\frac{1}{4} Q^{-1}(\varepsilon)=-30.13$ nats, indicating that the first-order asymptotics overestimates the covert transmission rate $\frac{\log M^*}{\sqrt{n}}$ by a factor of $\frac{1.53}{0.98}\approx 1.6$. The situation is even worse for smaller blocklengths. When $n = 500$, the second-order term equals $-19.25$ nats, and the first-order asymptotics overestimates the covert transmission rate by a factor of $\frac{1.53}{0.67}\approx 2.3$.

Theorem \ref{theorem_awgn_second} also reveals the spatial gain of MIMO in improving the covert transmission rate over AWGN channels. Recall that both channel matrices $(\bH_\rmb,\bH_\rmw)$ have full rank and the rank is given by $m$, which can be understood as the spatial degree of freedom. The key parameter $k$ is a function of $m$. Thus, both the first- and second-order terms are functions of the spatial degrees of freedom $m$. To illustrate the impact of $m$ on the theoretical benchmark, in Fig. \ref{fig:antenna_m}, we plot the first- and second-order asymptotics for the covert transmission rate $\frac{\log M^*}{\sqrt{n}}$ as a function of $m$ when $n=1000$, $\varepsilon=0.01$, $\delta=0.1$ for MIMO AWGN channels with identical full-rank channel matrices, where $\bH_\rmb = \bH_\rmw$ and the GSVD yields singular values $\lambda_{\rmb,j} = \lambda_{\rmw,j} = \frac{1}{\sqrt{2}}$ for $j\in[m]$. When $m=16$, compared with the single antenna case of $m=1$, the second-order asymptotics is improved by a factor of $\frac{1.01}{0.06}\approx 16.8$; when $m=64$, the improvement factor increases to $\frac{2.47}{0.06}\approx 41.2$. This result highlights the importance of adopting MIMO to improve the covert transmission rate.
Furthermore, as the number of antennas increases, the gap between the first- and second-order asymptotics becomes larger, advocating the necessity of second-order analysis in approximating the finite blocklength performance of optimal codes for MIMO covert communication.

\section{Achievability Proof}
\label{3section_achieve_epsilon}
This section presents the achievability proof of Theorem \ref{theorem_awgn_second}. Specifically, Section \ref{subsec:4.1} presents a random coding scheme using truncated complex Gaussian distributions, Section \ref{subsec:awgn ach covert} analyzes the covertness constraint and yields an upper bound of the transmission power, Section \ref{subsec:4.3} analyzes the reliability part and yields a lower bound on the number of transmitted messages with vanishing transmission power, and finally, Section \ref{subsec:4.4} derives the optimal power allocation and yields the desired result.

\subsection{Coding Scheme}
\label{subsec:4.1}
\subsubsection{Codebook Generation}
Recall from Section \ref{sec:2.1 channel model} that the channel matrices satisfy $\rank(\bH_\rmb)=\rank(\bH_\rmw)=m$ and can be decomposed into $m$ parallel sub-channels via GSVD. We use a truncated complex Gaussian codebook, where each codeword lies within a thin spherical shell. To define the codeword distribution, let $\mu\in(0,1)$ be a constant, and $\bPsi(n):=(\Psi_1(n),\ldots,\Psi_m(n))$ be a vector of decreasing power functions satisfying $\Psi_j(n)=\Theta(\frac{1}{\sqrt{n}})$ for any $j\in[m]$, both which are specified later. Fix $r\in\bbR_+$ and let $\calB_0^n(r)$ be the $n$-dimensional sphere with center $\bf0$ and radius $r$, i.e., $\calB_0^n(r):=\{x^n\in\bbC^n:\|x^n\|\leq r\}$.

\begin{definition}
\label{def:distributions}
Fix any $j\in[m]$. The pdf for complex Gaussian satisfies that for any $x_j^n\in\calX^n$,
\begin{align}\label{eq:G}
\Pi_{X_j^n}^\rmG(x_j^n):=\frac{\exp(-(\mu\Psi_j(n))^{-1}\|x_j^n\|^2)}{(\pi\mu\Psi_j(n))^{n}}.
\end{align}
The pdf for the truncated complex Gaussian satisfies that for any $x_j^n\in\calX^n$,
\begin{align}\label{eq:tG}
\Pi_{X_j^n}^\mathrm{tG}(x_j^n):=
\begin{cases}
\displaystyle\frac{1}{\Delta_j^{(n)} }\Pi_{X_j^n}^\rmG(x_j^n)
&\mathrm{if}~\sqrt{\mu^2n\Psi_j(n)}\le \| x_j^n  \| \le\sqrt{n\Psi_j(n)} \\*
~0
& \mathrm{otherwise},
\end{cases}
\end{align}
where the normalized coefficient $\Delta_j^{(n)}$ equals
\begin{align}\label{eq:def Delta}
\Delta_j^{(n)} =\Pr_{\Pi^\rmG_{X_j^n}}\Big\{X_j^n\in\big(\calB_0^n(\sqrt{n\Psi_j(n)})\setminus \calB_0^n(\sqrt{\mu^2n\Psi_j(n)})\big)\Big\}.
\end{align}
\end{definition}

Fix any $(M,L)\in\bbN^2$ such that $M\ge n-1$.
Let
\begin{align}
\label{eq:def m0 m}
M_0:=\bigg\lceil\frac{nM}{n-1}\bigg\rceil.
\end{align}
Based on Definition \ref{def:distributions}, a random candidate codebook $\{\bX^n(w,k)\}_{w\in[M_0],k\in[L]}$ is generated such that each codeword $\bX^n(w,k)\in\calX^{m\times n}$ is independently drawn from $\Pi_{\bX^n}^{\mathrm{tG}}:=\prod_{j\in[m]} \Pi_{X_j^n}^{\mathrm{tG}}(X^n_j)$.
To satisfy the maximal error probability constraint uniformly over all messages and keys, consistent with \cite[Sec.~III-B]{tahmasbi_first-_2019}, we select codebooks and expurgate codewords as specified later.
We refer to a codebook that satisfies the selection rule as a chosen codebook and to the codebook obtained after codeword expurgation as an expurgated codebook.
After expurgation, let $\{\bX^n(w,k)\}_{w\in[M],k\in[L]}$ be the retained and renumbered codewords.
The power allocation vector $\bPsi(n)$ differs from the classical water-filling strategy \cite[Section III]{yang2014quasi}. Classical water-filling aims to maximize the communication rate under a total transmit power constraint, ignores the possibility of being detected by Willie, and therefore could violate the covertness constraint \cite[Section III]{wang_covert_2021}. In contrast, our proposed covert power allocation is obtained by optimizing the reliability lower bound under the KLD covertness constraint, resulting in a power allocation that favors directions with stronger legitimate receiver's channel gains and weaker warden's channel gains, as will be presented in Section~\ref{subsec:4.4}.

Consistent with \cite{yu_finite_2021,yu_second_2023}, we use the truncated complex Gaussian codebook as an analytically convenient construction for the achievability proof, which can be viewed as an approximation to spherical codebooks while preserving an absolutely continuous density.
As we shall show later, the truncated complex Gaussian codebook can confuse Willie and achieve covert communication, and achieve the optimal second-order asymptotic performance for covert communication over MIMO AWGN channels.
Note that in the truncated complex Gaussian codebook, the power of each codeword is constrained via a lower and an upper bound.
The upper bound $\|x_j^n\|^2 \leq n\Psi_j(n)$ removes high-energy Gaussian tails and guarantees the power constraint required by covertness, while the lower bound $\|x_j^n\|^2 \geq \mu^2n\Psi_j(n)$ excludes very low-energy codewords so that the information density can be uniformly controlled under the maximal error probability criterion.

\subsubsection{Encoding and Decoding}
Recall the GSVD in Section \ref{sec:2.1 channel model} such that the channel matrix from Alice to Bob satisfies $\bH_\rmb=\bU_\rmb\bLambda_\rmb\bV^\rmH$ and the channel matrix from Alice to Willie satisfies $\bH_\rmw=\bU_\rmw\bLambda_\rmw\bV^\rmH$. When Alice is active and aims to transmit a message $W\in[M]$ via a secret key $K\in[L]$, Alice selects the codeword $\bX^n(W,K)$ for transmission, applies the precoding matrix $(\bV^\rmH)^{-1}$ and transmits ${\bX'}^n(W,K):=(\bV^\rmH)^{-1}{\bX}^n(W,K)$. With a slight abuse of notation, we reuse ${\bX}^n(W,K)$ to represent ${\bX'}^n(W,K)$, and similarly for ${\bY}_\rmb^n$, ${\bY}_\rmw^n$, ${\bZ}_\rmb^n$ and ${\bZ}_\rmw^n$.

Recall from \eqref{equ_model_awgn_yb} that Bob receives the noisy channel output $\bY_\rmb^n=(\bY_{\rmb,1},\ldots,\bY_{\rmb,n})\in\calY_\rmb^{N_\rmb\times n}$, where for each $i\in[n]$, $\bY_{\rmb,i}=\bH_\rmb \bX_i(W,K)+\bZ_{\rmb,i}$. Using the GSVD procedure, Bob post-processes the observation $\bY_\rmb^n$ by unitary transformation via $\bU_\rmb^\rmH$ to obtain ${\bY'}_\rmb^n:=\bU_\rmb^\rmH\bY_\rmb^n\in\calY_\rmb^{m\times n}$. Recall that $\bLambda_\rmb$ is the matrix of singular values of $\bH_\rmb$. As a result, it follows that for each $i\in[n]$, ${\bY}_{\rmb,i}=\bLambda_\rmb\bX_i(W,K)+{\bZ}_{\rmb,i}$, where ${\bZ}_{\rmb,i}\sim\calC\calN(\mathbf{0},\bI_{m})$.
Fix any $k\in[L]$.
After receiving ${\by}_\rmb^n$, Bob applies the sequential threshold decoding to estimate the message as $\barw$. Specifically, let $P_{\bY_\rmb^n|\bX^n}\in\calP(\calY_\rmb^{m\times n}|\calX^{m\times n})$ be the conditional output distribution at Bob, and fix an auxiliary output distribution $\tilP_{\bY_\rmb^n}\in\calP(\calY_\rmb^{m\times n})$, there is an associated threshold $\gamma_\mu^{(n)}(w,k)\in\bbR_+$ for codewords, and the decoder computes the information density
\begin{align}
i(\bx^n(\barw,k);\by_\rmb^n)=\log\frac{\rmd P_{\bY_\rmb^n|\bX^n=\bx^n(\barw,k)}}{\rmd \tilP_{\bY_\rmb^n}}(\by_\rmb^n),\label{eq:def ixy}
\end{align}
for each $\barw\in[M]$ sequentially in an increasing order of $\barw$ and selects the first codeword that satisfies $i(\bx^n(\barw,k);\by_\rmb^n)>\log\gamma_\mu^{(n)}(\barw,k)$.

Analogously, it follows from \eqref{equ_model_awgn_yw} and GSVD that Willie receives the noisy channel output ${\bY}_\rmw^n\in\calY_\rmw^{m\times n}$ via $\bU_\rmw^\rmH$. Recall that $\bLambda_\rmw$ is the matrix of singular values of $\bH_\rmw$.
For $i\in[n]$, we have ${\bY}_{\rmw,i}=\bLambda_\rmw\bX_i(W,K)+{\bZ}_{\rmw,i}$, where ${\bZ}_{\rmw,i}\sim\calC\calN(\mathbf{0},\bI_{m})$. Given $\bY_\rmw^n$, Willie uses BHT to determine whether Alice is communicating with Bob. By applying the Neyman–Pearson Lemma \cite[Appendix B]{polyanskiy_channel_2010}, the optimal approach for Willie to minimize the detection error probability is the likelihood ratio test.
For a fixed expurgated codebook, the distributions of Willie's output $\bY_\rmw^n$ under states $(\rmS_1,\rmS_0)$ are given by
\begin{align}
Q_1^{(n)}&=\frac1{ML}\sum_{k\in[L]}\sum_{w\in[M]}
P_{\bY_\rmw^n|\bX^n=\bx^n(w,k)},\label{eq:scheme actual output}\\*
Q_0^{(n)}&=\prod_{j\in[m]}\calC\calN(\mathbf0,\bI_n),\label{eq:scheme silent output}
\end{align}
respectively. Consequently, the covertness constraint in \eqref{eq2:both constraints} can be written as
\begin{align}
\label{eq4:covertness constraint}
\bbD(Q_1^{(n)}\| Q_0^{(n)})\leq \delta.
\end{align}

\subsubsection{Codebook Selection and Expurgation}
To satisfy the maximal error probability constraint uniformly over all messages and keys defined in Section \ref{sec:II-B}, we select codebooks and expurgate codewords as follows.
Fix any $k\in[L]$. Recall that $M_0=\lceil\frac{nM}{n-1}\rceil$ with $M\ge n-1$.
For a candidate codebook realization $\{\bx^n(w,k)\}_{w\in[M_0]}$, accept the codebook precisely when it belongs to
\begin{align}
\calA_n:=\Bigg\{\{\bx^n(w,k)\}_{w\in[M_0]}:\frac1{M_0}\sum_{w\in[M_0]}\sum_{u\in[M_0],u\ne w}
\Pr_{\bY_\rmb^n|\bX^n=\bx^n(w,k)}
\big\{i(\bx^n(u,k);\bY_\rmb^n)>\log\gamma_\mu^{(n)}(u,k)\big\}
\leq n^{-\frac{3}{2}}\Bigg\}.
\label{eq:scheme acceptance}
\end{align}
If the condition fails, independently generate a new candidate codebook of $M_0$ codewords from the truncated Gaussian distribution $\Pi_{\bX^n}^{\rmtG}$ in \eqref{eq:tG} and repeat the generation process until we have a codebook that belongs to $\calA_n$. In the chosen codebook, retain the first $M$ candidate indices $w\in[M_0]$, in their original order, satisfying
\begin{align}
\sum_{u\in[M_0],u\ne w}
\Pr_{\bY_\rmb^n|\bX^n=\bx^n(w,k)}
\big\{i(\bx^n(u,k);\bY_\rmb^n)>\log\gamma_\mu^{(n)}(u,k)\big\}
\leq n^{-\frac{1}{2}},
\label{eq:scheme eligibility}
\end{align}
remove all other candidates, and renumber the retained indices by $[M]$.
Choose the auxiliary output distribution as
\begin{align}
\tilP_{\bY_\rmb^n}
&=\prod_{j\in[m]}\calCN\big(\bzero,
\big(1+\lambda_{\rmb,j}^2\mu\Psi_j(n)\big)\bI_n\big).
\label{eq:scheme auxiliary output}
\end{align}
For any $w\in[M_0]$ and $k\in[L]$, let the decoding threshold satisfy
\begin{align}
\log\gamma_\mu^{(n)}(w,k)\ge\log M_0+\sum_{j\in[m]}\log\frac1{\Delta_j^{(n)}}+\frac{13}{2}\log n.
\label{eq:selection-threshold}
\end{align}
The following lemma justifies the above codebook selection and codeword expurgation procedures under the chosen auxiliary distribution \eqref{eq:scheme auxiliary output} and the stated threshold condition \eqref{eq:selection-threshold}, and provides the necessary bounds.
\begin{lemma}
\label{lemma:codebook_selection}
For any sufficiently large $n\in\bbN$ and $k\in[L]$,
\begin{align}
\Pr\big\{\{\bX^n(w,k)\}_{w\in[M_0]}\notin\calA_n\big\}\le n^{-5}.
\label{eq:selection-probability}
\end{align}
Furthermore, \eqref{eq:scheme eligibility} retains exactly $M$ codewords from every chosen codebook, and
\begin{align}
\frac M{M_0}\ge 1-\frac2n.
\label{eq:selection-deletion-fraction}
\end{align}
\end{lemma}
The proof of Lemma~\ref{lemma:codebook_selection} is provided in Appendix~\ref{appendix:select codebook and codeword}.

All selection and expurgation take place before communication, and the resulting expurgated codebook is fixed before transmission and is known to all parties, while the realized key is known only to Alice and Bob.
We shall show that the above construction provides a common expurgated codebook for the subsequent covertness and reliability analyses.

For ease of subsequent analyses, Table \ref{tab:notations} summarizes the symbols used throughout the paper.

\begin{table}[tb]
\centering
\scriptsize
\caption{Commonly Used Notation}
\label{tab:notations}
\renewcommand{\arraystretch}{1.2}
\begin{tabular}{cc}
\hline
Symbols & Meaning\\*
\hline
$m$ & The number of parallel sub-channels \\*
$\mu$ & A truncation parameter with value in $(0,1)$ \\*
$\bPsi(n)$ & A vector of power functions satisfying $\{\Psi_j(n)\}_{j\in[m]}=\Theta(\frac{1}{\sqrt{n}})$ \\*
$\bH_\rmb$ & Channel matrix from Alice to Bob with $\rank(\bH_\rmb)=m$ \\*
$\bH_\rmw$ & Channel matrix from Alice to Willie with $\rank(\bH_\rmw)=m$ \\*
$\bLambda_\rmb$ & Singular values of $\bH_\rmb$ with $\bLambda_\rmb=\diag(\{\lambda_{\rmb,j}\}_{j\in[m]})$ \\*
$\bLambda_\rmw$ & Singular values of $\bH_\rmw$ with $\bLambda_\rmw=\diag(\{\lambda_{\rmw,j}\}_{j\in[m]})$ \\*
$\Pi_{\bX^n}^\rmG$ & Complex Gaussian distribution with \eqref{eq:G} \\*
$\Pi_{\bX^n}^\mathrm{tG}$ & Truncated complex Gaussian distribution with \eqref{eq:tG} \\*
$Q_1^{(n)}$ & Actual output distribution at Willie averaged over messages and keys \\*
$Q_0^{(n)}$ & Noise distribution at Willie \\*
\hline
\end{tabular}
\end{table}

\subsection{Covertness Analysis}
\label{subsec:awgn ach covert}
This section shows our coding scheme satisfies the covertness constraint when the power of the truncated Gaussian codebook is set properly. Recall that $\bPsi(n)=(\Psi_1(n),\ldots,\Psi_m(n))$ is a vector of decreasing power functions. Let $\mu=1-\frac{1}{n}$. Fix any $\delta\in\bbR_+$.

\begin{lemma}\label{lemma:covert}
For any sufficiently large $n\in\bbN$, there exists a realization of the expurgated codebook satisfying the covertness constraint \eqref{eq4:covertness constraint} if the power vector $\bPsi(n)$ satisfies
\begin{align}
\label{eq4:power level}
\frac{n}{2}\sum_{j\in[m]}\lambda_{\rmw,j}^4\Psi_j^2(n)+6\sum_{j\in[m]}\lambda_{\rmw,j}^2\Psi_j(n)+\frac{8\log n}{n}\le\delta.
\end{align}
\end{lemma}

The proof of Lemma \ref{lemma:covert} is provided in Appendix \ref{appendix:ach covertness}.
Specifically, we explicitly analyze the KLD between Willie's actual output distribution and the noise distribution by introducing an auxiliary Gaussian output distribution. To do so, we first bound the KLD between the output induced by the ideal truncated Gaussian input $\Pi_{\bX^n}^{\rmtG}$ in \eqref{eq:tG} and the auxiliary Gaussian output, and then analyze the changes caused by codebook selection, key averaging and codeword expurgation to bound the actual output KLD and obtain a sufficient power condition for covertness.

In Lemma \ref{lemma:covert}, the power level $\Psi_j(n) = \Theta(\frac{1}{\sqrt{n}})$ for $j\in[m]$ follows the square root law. Our choice of power level $\bPsi(n)$ plays a similar role in controlling covertness as in \cite{bloch_covert_2016,wang_covert_2021,zhang2019undetectable}. In \cite[Section III-A]{bloch_covert_2016}, a Bernoulli distribution is used to generate codewords, where $\alpha_n$ represents the probability that the communication symbol appears, controlling the sparsity of informative symbols. In \cite[Eq.~(32)]{wang_covert_2021}, random codebooks are generated by independently drawing vanishing power binary phase shift keying (BPSK) symbols on each sub-channel, where $\rho_{n,j}$ specifies the symbol power on the $j$-th sub-channel. In \cite[Section~III]{zhang2019undetectable}, a BPSK scheme with root raised cosine pulse is proposed and shown to achieve the optimal first-order covert rate over the discrete-time AWGN channel.
Essentially, these parameters control either the probability that an informative symbol appears or the symbol power, so that Willie's output distribution remains close to that of pure noise. For the complex-valued MIMO AWGN channels considered here, quadrature phase shift keying (QPSK) is another possible choice since it uses both the real and imaginary components. However, the analysis of QPSK based coding scheme is significantly different and beyond the scope of the present paper.

\subsection{Reliability Analysis}
\label{subsec:4.3}
This section presents the reliability analysis with a vanishing power constraint $\bPsi(n)=(\Psi_1(n),\ldots,\Psi_m(n))$, where $\{\Psi_j(n)\}_{j\in[m]} = \Theta(\frac{1}{\sqrt{n}})$. Recall from Table \ref{tab:notations} that $m$ is the number of parallel sub-channels, and $\{\lambda_{\rmb,j}\}_{j\in[m]}$ are singular values of $\bH_\rmb$. Recall that $\mu=1-\frac{1}{n}$. Define the channel capacity and the channel dispersion as follows:
\begin{align}
\hatC_\mu(\bPsi(n))&:=\sum_{j\in[m]}\log(1+\lambda_{\rmb,j}^2\mu\Psi_j(n)),\label{eq:ach C}\\*
\hatV_\mu(\bPsi(n))
&:=\sum_{j\in[m]}\bigg(\frac{\lambda_{\rmb,j}^2\mu\Psi_j(n)}{1+\lambda_{\rmb,j}^2\mu\Psi_j(n)}\bigg)^2\cdot\bigg( 1+\frac{2}{\lambda_{\rmb,j}^2\mu^2\Psi_j(n)} \bigg).\label{eq4:V lemma3}
\end{align}
Recall that $M$ is the number of messages retained by the coding scheme in Section~\ref{subsec:4.1}.

\begin{lemma}
\label{lemma:awgn_ach_reliability}
For MIMO AWGN channels with $\bPsi(n)$ and $\veps\in(0,1)$, it follows that
\begin{align}
\label{eq4:lemma3 ach}
\log M \geq n\hatC_\mu(\bPsi(n))-\sqrt{n\hatV_\mu(\bPsi(n))}Q^{-1}(\veps)-\frac{m+13}{2}\log n+O(1).
\end{align}
\end{lemma}

The proof of Lemma \ref{lemma:awgn_ach_reliability} is provided in Appendix \ref{appendix:awgn_ach_reliability}.
For the expurgated codebook, we first derive a non-asymptotic upper bound on the decoding error probability for each message and key under the threshold decoder. We next apply the Berry--Esseen theorem under vanishing power to choose the decoding thresholds and determine the number of candidate codewords, and then derive the second-order lower bound on $\log M$ after codeword expurgation.

Although our achievability bound resembles \cite[Eq. (291)]{polyanskiy_channel_2010}, it differs significantly in both numerical behavior and proof techniques.
Without the covertness constraint, \cite[Theorem 54]{polyanskiy_channel_2010} presents the second-order asymptotic result for the maximal number of messages that can be reliably transmitted over AWGN channels using deterministic codebooks with non-vanishing transmission power. Specifically, the non-asymptotic bound is derived using the $\kappa\beta$ bound \cite[Theorem 25]{polyanskiy_channel_2010}, where the codebook is constructed on the surface of an $n$-dimensional sphere with radius $\sqrt{n\Psi}$, and the power $\Psi$ is positive and non-vanishing.
To satisfy the covertness constraint, we use the truncated complex Gaussian codebook with \emph{random} codebooks and a \emph{vanishing} power, and establish the corresponding non-asymptotic and second-order asymptotic bounds.
With the vanishing power $\{\Psi_j(n)\}_{j\in[m]} = \Theta(\frac{1}{\sqrt{n}})$, both the second and third moments of the information density take different forms and we prove that the third absolute moment of the information density is bounded by $O(n^{-\frac{3}{4}})$.

In contrast to \cite[Theorem 6]{yu_finite_2021} that considers real value single-antenna AWGN channel, we consider the complex value multi-antenna scenario. To address the additional space domain, we leverage the GSVD and carefully bound the second and third moments of the information density in the complex domain. Furthermore, we streamline the proof of \cite[Theorem 6]{yu_finite_2021}, whose original derivation was difficult to generalize to MIMO AWGN channels.

\subsection{Optimal Power Allocation and Final Steps}
\label{subsec:4.4}

Using the covertness analysis in Lemma \ref{lemma:covert} and the reliability analysis in Lemma \ref{lemma:awgn_ach_reliability}, we optimize the power vector $\bPsi(n)=(\Psi_1(n),\ldots,\Psi_m(n))$, and lower bound $M^*(n,\varepsilon,\delta)$ in \eqref{eq2:both constraints}. Recall from Table \ref{tab:notations} that $m$ is the number of parallel sub-channels. Let $\bPsi^*(n):=(\Psi_1^*(n),\ldots,\Psi_m^*(n))$ be the optimal power allocation.
\begin{lemma}
\label{lemma:optimized power}
Among all power vector allocations $\bPsi(n)$ satisfying the KLD covertness constraint in \eqref{eq4:power level}, the optimal power allocation $\bPsi^*(n)$ that maximizes the finite blocklength reliability lower bound in \eqref{eq4:lemma3 ach} is that for any $j\in[m]$ and sufficiently large $n\in\bbN$,
\begin{align}
\Psi_j^*(n)
=\frac{\lambda_{\rmb,j}^2 \lambda_{\rmw,j}^{-4}}{\sqrt{\tr(\bLambda_\rmb^4 \bLambda_\rmw^{-4})}}\cdot\sqrt{\frac{2\delta}{n}+\frac{36m-16\log n}{n^2}}-\frac6{n\lambda_{\rmw,j}^2}.\label{eq:optimal power ach}
\end{align}
\end{lemma}
The proof of Lemma \ref{lemma:optimized power} is provided in Appendix \ref{appendix:optimized power}. Specifically, we first show that optimizing only the leading term of the reliability lower bound in \eqref{eq4:lemma3 ach} is sufficient for determining its first- and second-order coefficients, and then solve the resulting optimization problem via the Cauchy--Schwarz inequality.

Since the reliability bound in Lemma \ref{lemma:awgn_ach_reliability} holds for every expurgated codebook constructed according to the coding scheme in Section \ref{subsec:4.1}, the covertness analysis in Lemma \ref{lemma:covert} guarantees the existence of a code satisfying both the reliability and covertness constraints.
Combining with the optimal covert power allocation in Lemma \ref{lemma:optimized power}, we lower bound $M^*(n,\varepsilon,\delta)$ in \eqref{eq2:both constraints}. Fix any $n\in\bbN$. Let $V_1(n):=\hatV_\mu(\bPsi^*(n))$. Recall that $\mu=1-\frac{1}{n}$, and $M$ is the number of messages retained by the coding scheme in Section~\ref{subsec:4.1}. For any sufficiently large $n$, it follows that
\begin{align}
\log M^*(n, \varepsilon, \delta)
&\geq\log M\label{eq4:C cal 1}\\*
&\geq n\sum_{j\in[m]}\log\bigg(1+\lambda_{\rmb,j}^2\mu\cdot \bigg(\frac{\lambda_{\rmb,j}^2 \lambda_{\rmw,j}^{-4}}{\sqrt{\tr(\bLambda_\rmb^4 \bLambda_\rmw^{-4})}}\cdot\sqrt{\frac{2\delta}{n}+\frac{36m-16\log n}{n^2}}-\frac6{n\lambda_{\rmw,j}^2}\bigg)\bigg)\nn\\*
&\qquad\qquad-\sqrt{nV_1(n)}Q^{-1}(\varepsilon)-\frac{m+13}{2}\log n+O(1)\label{eq4:C cal 2}\\*
&= n\sum_{j\in[m]}\log\bigg(1+\frac{\lambda_{\rmb,j}^4 \lambda_{\rmw,j}^{-4}(1-\frac{1}{n})}{n\sqrt{\tr(\bLambda_\rmb^4 \bLambda_\rmw^{-4})}}\cdot\sqrt{2n\delta+36m-16\log n}-\frac{6(1-\frac{1}{n})\lambda_{\rmb,j}^2}{n\lambda_{\rmw,j}^2} \bigg)\nn\\*
&\qquad\qquad-\sqrt{nV_1(n)}Q^{-1}(\varepsilon)-\frac{m+13}{2}\log n+O(1)\label{eq4:C cal 3}\\*
&=\sum_{j\in[m]}\frac{\lambda_{\rmb,j}^4 \lambda_{\rmw,j}^{-4}\sqrt{2n\delta}}{\sqrt{\tr(\bLambda_\rmb^4 \bLambda_\rmw^{-4})}}
-\sqrt{nV_1(n)}Q^{-1}(\varepsilon)-\frac{m+13}{2}\log n+O(1)\label{eq4:C cal 5}\\*
&=\sqrt{2\tr(\bLambda_\rmb^4 \bLambda_\rmw^{-4})n\delta}
-\sqrt{nV_1(n)}Q^{-1}(\varepsilon)-\frac{m+13}{2}\log n+O(1)\label{eq4:C cal 6},
\end{align}
where \eqref{eq4:C cal 1} follows from the definition of $M^*(n,\veps,\delta)$ in \eqref{eq2:both constraints} and the fact that the constructed $(n,M,L)$-code satisfies both the reliability and covertness constraints, \eqref{eq4:C cal 2} follows from Lemmas \ref{lemma:awgn_ach_reliability} and \ref{lemma:optimized power}, \eqref{eq4:C cal 3} follows from the fact that $\mu=1-\frac{1}{n}$, \eqref{eq4:C cal 5} follows from the Taylor series expansions of $\log(1+x)$ and $(1+x)^{\frac{1}{2}}$ around $x=0$ which imply that $\log(1+x)=x+O(x^2)$ and $(1+x)^{\frac{1}{2}}=1+\frac{1}{2}x+O(x^2)$, and \eqref{eq4:C cal 6} follows from the fact that $\bLambda_\rmb$ and $\bLambda_\rmw$ are diagonal matrices obtained from the GSVD, which imply that $\tr(\bLambda_\rmb^4\bLambda_\rmw^{-4})=\sum_{j\in[m]}\lambda_{\rmb,j}^4\lambda_{\rmw,j}^{-4}$.

Using the definitions of $\bPsi^*(n)$ in \eqref{eq:optimal power ach} and $\hatV_\mu(\cdot)$ in \eqref{eq4:V lemma3}, and the fact that $\mu=1-\frac{1}{n}$, it follows that
\begin{align}
nV_1(n)
&=n\sum_{j\in[m]}\bigg(\frac{\lambda_{\rmb,j}^2\mu\Psi_j^*(n)}{1+\lambda_{\rmb,j}^2\mu\Psi_j^*(n)}\bigg)^2
\cdot\bigg(1+\frac2{\lambda_{\rmb,j}^2\mu^2\Psi_j^*(n)}\bigg)\label{eq4:V cal 1}\\*
&=\sum_{j\in[m]}n\lambda_{\rmb,j}^2\mu\Psi_j^*(n)\cdot
\frac{\mu\lambda_{\rmb,j}^2\mu\Psi_j^*(n)+2}{\mu(1+\lambda_{\rmb,j}^2\mu\Psi_j^*(n))^2}\label{eq4:V cal 2}\\*
&=\sum_{j\in[m]}\frac{\lambda_{\rmb,j}^4\lambda_{\rmw,j}^{-4}\sqrt{2n\delta}}{\sqrt{\tr(\bLambda_\rmb^4\bLambda_\rmw^{-4})}}
\cdot\bigg(2+O\Big(\frac1{\sqrt n}\Big)\bigg)\label{eq4:V cal 3}\\*
&=2\sqrt{2\tr(\bLambda_\rmb^4\bLambda_\rmw^{-4})n\delta}+O(1),\label{eq4:V cal 4}
\end{align}
where \eqref{eq4:V cal 3} follows from the Taylor series expansions of $(1+x)^{\frac{1}{2}}$ and $(1+x)^{-2}$ around $x=0$, which imply $(1+x)^{\frac{1}{2}}=1+\frac{1}{2}x+o(x)$ and $(1+x)^{-2}=1-2x+o(x)$, and the fact that $\frac{\log n}{n}=O(\frac{1}{\sqrt{n}})$.

Combining \eqref{eq4:C cal 6} and \eqref{eq4:V cal 4} leads to
\begin{align}
\log M^*(n,\varepsilon,\delta)
&\geq \sqrt{2\tr(\bLambda_\rmb^4 \bLambda_\rmw^{-4})n\delta}
-\sqrt{2\sqrt{2\tr(\bLambda_\rmb^4 \bLambda_\rmw^{-4})n\delta}}\cdot Q^{-1}(\varepsilon)-\frac{m+13}{2}\log n+O(1).
\end{align}

The achievability proof of Theorem \ref{theorem_awgn_second} is now completed.

\section{Converse Proof}
\label{section:converse proof}
This section presents the converse proof of Theorem \ref{theorem_awgn_second}. Specifically, Section \ref{subsec:con covert} analyzes the covertness constraint and yields the power level required for arbitrary codebooks, Section \ref{subsec:5.3} analyzes the reliability part and yields an upper bound on the number of transmitted messages with vanishing transmission power, and finally, Section \ref{subsec:5.4} wraps the above analyses and yields the desired result.

\subsection{Covertness Analysis}
\label{subsec:con covert}

This section analyzes the implication of the covertness constraint for arbitrary codebooks. In contrast to the achievability, where a specific randomized truncated complex Gaussian codebook is constructed, the converse must hold for every possible codebook.
Based on the GSVD in Section~\ref{sec:2.1 channel model}, let $x_{ij}(w,k)\in\calX$ be the symbol transmitted on the $j$-th GSVD sub-channel at $i$-th channel use for message $w\in[M]$ and key $k\in[L]$. Define a vector of average power functions $\bPsi_\rma(n):=(\Psi_{\rma,1}(n),\ldots,\Psi_{\rma,m}(n))$ where for any $j\in[m]$,
\begin{align}
\label{eq:def of psi aj}
\Psi_{\rma,j}(n):=\frac{1}{nML}\sum_{i\in[n]}\sum_{w\in[M]}\sum_{k\in[L]}\big|x_{ij}(w,k)\big|^2.
\end{align}
Recall from Table \ref{tab:notations} that $\bLambda_\rmw=\diag(\{\lambda_{\rmw,j}\}_{j\in[m]})$ are singular values of $\bH_\rmw$.

\begin{lemma}
\label{lemma:converse power}
Any $(n,M,L)$-code that satisfies the covertness constraint in \eqref{eq2:both constraints} has average power $\Psi_{\rma,j}(n)$ such that
\begin{align}
\label{eq:con power bound}
\frac{n}{2}\sum_{j\in[m]}\lambda_{\rmw,j}^4\Psi_{\rma,j}^2(n)\le\delta+O(n^{-\frac{1}{2}}).
\end{align}
\end{lemma}

The proof of Lemma \ref{lemma:converse power} is provided in Appendix \ref{appendix:con power}. Analogously to \cite{bloch_covert_2016, tahmasbi_first-_2019} for DMCs, the core idea is to convert the covertness constraint, which is imposed on the channel output distributions, into a constraint on the average power over messages and keys in each sub-channel. Subsequently, we use the Gaussian maximum-entropy property under second moment constraints to derive an upper bound on the average power induced by the covertness constraint in \eqref{eq2:both constraints}.

\subsection{Reliability Analysis}
\label{subsec:5.3}
This section presents the reliability analysis with a vanishing power constraint $\bPsi_\rma(n)=(\Psi_{\rma,1}(n),\ldots,\Psi_{\rma,m}(n))$ satisfying \eqref{eq:con power bound}, which implies $\Psi_{\rma,j}(n)=O(\frac{1}{\sqrt{n}})$ for any $j\in[m]$. The average power constraint in Lemma \ref{lemma:converse power} is imposed over messages and keys, and the reliability upper bound is derived using an auxiliary code and \cite[Lemma 39]{polyanskiy_channel_2010}.
Recall from Table \ref{tab:notations} that $m$ is the number of parallel sub-channels, and $\{\lambda_{\rmb,j}\}_{j\in[m]}$ are singular values of $\bH_\rmb$.
Define the channel capacity and the channel dispersion as follows:
\begin{align}
C(\bPsi_\rma(n))&:=\sum_{j\in[m]}\log(1+\lambda_{\rmb,j}^2\Psi_{\rma,j}(n))\label{eq:con C}\\*
V(\bPsi_\rma(n))
&:=\sum_{j\in[m]}\bigg(\frac{\lambda_{\rmb,j}^2\Psi_{\rma,j}(n)}{1+\lambda_{\rmb,j}^2\Psi_{\rma,j}(n)}\bigg)^2\cdot\bigg( 1+\frac{2}{\lambda_{\rmb,j}^2\Psi_{\rma,j}(n)} \bigg).\label{eq:con V}
\end{align}
Compared with the definitions in \eqref{eq:ach C} and \eqref{eq4:V lemma3}, the expressions in \eqref{eq:con C} and \eqref{eq:con V} do not involve the truncation parameter $\mu$. In Section \ref{subsec:4.3}, the achievability analysis uses a truncated complex Gaussian codebook, where $\mu$ serves to constrain the codeword power. In contrast, the converse analysis focuses on the upper bound for arbitrary codebooks under an average power constraint, and therefore does not rely on any specific codebook.

Let $\tilf_j(w,k)$ be the $j$-th row of the codeword $f(w,k)$.
Given a blocklength $n\in\bbN$ and an error probability constraint $\varepsilon\in(0,1)$, define the maximal number of transmitted messages for MIMO AWGN channels subject to an average power constraint $\bPsi_\rma(n)=(\Psi_{\rma,1}(n),\ldots,\Psi_{\rma,m}(n))$ as
\begin{align}
\label{eq:def M avg}
M_\mathrm{avg}^*(n,\varepsilon,\bPsi_\rma(n))
&:=\sup\big\{M:\exists~ \mathrm{an}~(n,M,L)\mathrm{-code}\nn\\*
&\qquad\qquad\mathrm{s.t.}~\rmP_\rme^{(n)}\leq\varepsilon~\text{and}~\frac{1}{ML}\sum_{w\in[M]}\sum_{k\in[L]}\|\tilf_j(w,k)\|^2\leq n\Psi_{\rma,j}(n),~\forall~j\in[m]\big\}.
\end{align}
\begin{lemma}
\label{lemma:awgn_con_reliability}
For MIMO AWGN channels with average power function $\bPsi_\rma(n)$ and $\varepsilon\in(0,1)$, it follows that
\begin{align}
\label{eq:converse fbl reliability}
\log M_\avg^*(n,\varepsilon,\bPsi_\rma(n))\leq nC(\bPsi_\rma(n))-\sqrt{nV(\bPsi_\rma(n))}Q^{-1}(\varepsilon)+\Theta(\log n).
\end{align}
\end{lemma}
The proof of Lemma \ref{lemma:awgn_con_reliability} is provided in Appendix \ref{appendix:awgn_con_reliability}.
We first establish an equal power reliability bound for MIMO AWGN channels with vanishing power using the meta-converse theorem \cite[Theorem 31]{polyanskiy_channel_2010} and the Berry--Esseen theorem \cite[Theorem 44]{polyanskiy_channel_2010}, and then construct an auxiliary scalar AWGN code by combining Bob's received coordinates and apply \cite[Lemma~39]{polyanskiy_channel_2010} to obtain the average power reliability bound.

\subsection{Converse Power Optimization and Final Steps}
\label{subsec:5.4}

Using the covertness analysis in Lemma \ref{lemma:converse power} and the reliability analysis in Lemma \ref{lemma:awgn_con_reliability}, we optimize the power vector $\bPsi_\rma(n)=(\Psi_{\rma,1}(n),\ldots,\Psi_{\rma,m}(n))$, and upper bound $M^*(n,\varepsilon,\delta)$ in \eqref{eq2:both constraints}. Let $\bPsi_\rma^*(n):=(\Psi_{\rma,1}^*(n),\ldots,\Psi_{\rma,m}^*(n))$ be the power vector that maximizes the converse bound.
\begin{lemma}
\label{lemma:converse_optimized_power}
Among all average power allocations $\bPsi_\rma(n)$ satisfying the KLD covertness constraint in \eqref{eq:con power bound}, the optimal power allocation $\bPsi_\rma^*(n)$ that maximizes the finite blocklength reliability upper bound in \eqref{eq:converse fbl reliability} is that for any $j\in[m]$,
\begin{align}
\Psi_{\rma,j}^*(n)=\frac{\lambda_{\rmb,j}^2\lambda_{\rmw,j}^{-4}}{\sqrt{\tr(\bLambda_\rmb^4\bLambda_\rmw^{-4})}}\cdot\sqrt{\frac{2\delta}{n}}+O(n^{-1}).
\label{eq:converse_optimized_power}
\end{align}
\end{lemma}
The proof of Lemma~\ref{lemma:converse_optimized_power} is identical to that of Lemma~\ref{lemma:optimized power}, except that $\Psi_j(n)$ in \eqref{eq:optimal solve} is replaced by $\Psi_{\rma,j}(n)$, and the constraint \eqref{eq:optimal constraint} is replaced by \eqref{eq:con power bound}.

Using the reliability analysis in Lemma \ref{lemma:awgn_con_reliability} and the optimal average power allocation in Lemma \ref{lemma:converse_optimized_power}, we now upper bound $M^*(n,\varepsilon,\delta)$ in \eqref{eq2:both constraints}. Fix any $n\in\bbN$. Let $V_2(n):=V(\bPsi_\rma^*(n))$. For any sufficiently large $n$, it follows that
\begin{align}
\log M^*(n,\varepsilon,\delta)
&\leq \sup_{\bPsi_\rma(n)}\log M_\avg^*(n,\varepsilon,\bPsi_\rma(n))\label{eq:con 1 1}\\*
&\leq n\sum_{j\in[m]}\log\bigg(1+\frac{\lambda_{\rmb,j}^4\lambda_{\rmw,j}^{-4}}{\sqrt{\tr(\bLambda_\rmb^4\bLambda_\rmw^{-4})}}\cdot\sqrt{\frac{2\delta}{n}}+O(n^{-1})\bigg)-\sqrt{nV_2(n)}Q^{-1}(\varepsilon)+\Theta(\log n)\label{eq:con 1 3}\\*
&=\sum_{j\in[m]}\bigg(\frac{\lambda_{\rmb,j}^4\lambda_{\rmw,j}^{-4}}{\sqrt{\tr(\bLambda_\rmb^4\bLambda_\rmw^{-4})}}\cdot\sqrt{2n\delta}-\frac{\delta\lambda_{\rmb,j}^8\lambda_{\rmw,j}^{-8}}{\tr(\bLambda_\rmb^4\bLambda_\rmw^{-4})}\bigg)-\sqrt{nV_2(n)}Q^{-1}(\varepsilon)+\Theta(\log n)\label{eq:con 1 5}\\*
&=\sqrt{2\tr(\bLambda_\rmb^4\bLambda_\rmw^{-4})n\delta}-\sqrt{nV_2(n)}Q^{-1}(\varepsilon)+\Theta(\log n)\label{eq:con 1 7}\\*
&=\sqrt{2\tr(\bLambda_\rmb^4 \bLambda_\rmw^{-4})n\delta}
-\sqrt{2\sqrt{2\tr(\bLambda_\rmb^4 \bLambda_\rmw^{-4})n\delta}}\cdot Q^{-1}(\varepsilon)+\Theta(\log n),\label{eq:con 1 8}
\end{align}
where \eqref{eq:con 1 1} follows from Lemma~\ref{lemma:converse power} and the definition of $M_\avg^*(n,\varepsilon,\bPsi_\rma(n))$ in \eqref{eq:def M avg}, since every code satisfying the covertness constraint has an average power vector satisfying \eqref{eq:con power bound}, and the supremum is taken over all such power vectors, \eqref{eq:con 1 3} follows from Lemmas \ref{lemma:awgn_con_reliability} and \ref{lemma:converse_optimized_power}, \eqref{eq:con 1 5} follows from the Taylor series expansion of $\log(1+x)$ around $x=0$ which implies $\log(1+x)=x-\frac{x^2}{2}+o(x^2)$, \eqref{eq:con 1 7} follows from the fact that $\tr(\bLambda_\rmb^4\bLambda_\rmw^{-4})=\sum_{j\in[m]}\lambda_{\rmb,j}^4\lambda_{\rmw,j}^{-4}$ and absorbing the lower-order terms into $\Theta(\log n)$, and \eqref{eq:con 1 8} follows by using the definitions of $\bPsi_\rma^*(n)$ in \eqref{eq:converse_optimized_power} and $V(\cdot)$ in \eqref{eq:con V} and following the same steps as in \eqref{eq4:V cal 1}--\eqref{eq4:V cal 4}, yielding
\begin{align}
nV_2(n)=2\sqrt{2\tr(\bLambda_\rmb^4\bLambda_\rmw^{-4})n\delta}+O(1).
\label{eq:V con 4}
\end{align}

The converse proof of Theorem \ref{theorem_awgn_second} is now completed.

\section{Conclusion}
\label{section:conclusion}
We established the exact second-order asymptotics for covert communication over MIMO AWGN channels under the KLD covertness metric. Specifically, we showed that the number of covertly and reliably transmitted nats follows the square root law and scales in the order of $\Theta(n^\frac{1}{2})$ with a second-order correction term in the order of $\Theta(n^\frac{1}{4})$ to account for the penalty of performance at finite blocklengths. In particular, we showed that both the first- and second-order terms are functions of singular values for the channel matrices of the legitimate and adversarial channels and demonstrated the significant impact of blocklength and number of antennas on the performance of covert communication over MIMO AWGN channels. Our theoretical benchmark not only strengthened existing first-order bounds \cite{abdelaziz2017fundamental, wang_covert_2021} but also provided new insights beyond single antenna second-order asymptotics~\cite{tahmasbi_first-_2019, yu_second_2023}. To analyze the covertness constraint, we explicitly bounded the KLD between Willie's actual output distribution and the noise distribution, accounting for codebook selection, key averaging and codeword expurgation. We also derived the finite blocklength reliability analysis using the Berry--Esseen theorem with vanishing transmission power.

We next discuss future research directions.
Firstly, we used truncated complex Gaussian codebooks in our achievability proof. Notably, spherical codebooks are known to be second- and even third-order optimal for data transmission over AWGN channels without the covertness constraint \cite{polyanskiy_channel_2010,tan2015third}. It would be of interest to investigate whether spherical codebooks can achieve the optimal second-order asymptotics for covert communication.
Secondly, we considered MIMO AWGN channels without fading. However, practical wireless environments suffer from time-varying fading. It is thus valuable to consider the effects of quasi-static fading channel on the performance of covert communication. To do so, the angle threshold decoding technique \cite[Section IV-A]{yang2014quasi} can be helpful. Thirdly, we assumed that a key with unlimited length is provided for the legitimate transmitter and receiver. However, in practice, the key size is always limited. It would be beneficial to study the key size required for low-latency covert communication over MIMO AWGN channels using ideas from \cite{tahmasbi_first-_2019,wang_covert_2021}.  Fourthly, we studied covert communication over P2P MIMO links. In practice, multi-user communication is popular. Thus, it is worthwhile to generalize our results to multiple access \cite{arumugam2019covert} and broadcast \cite{tan2018time} scenarios.
Finally, our achievability proof uses truncated complex Gaussian codebooks. In practice, QPSK is a possible choice for the complex-valued model, analogous to the BPSK schemes for real-valued AWGN channels in~\cite{wang_covert_2021,zhang2019undetectable}. It would be worthwhile to study whether QPSK with vanishing power control is second-order optimal for covert communication over MIMO AWGN channels.

\appendix

\subsection{Proof of Lemma \ref{lemma:codebook_selection}}
\label{appendix:select codebook and codeword}

Fix any key $k\in[L]$. Let $\scC:=\{\bX^n(w,k)\}_{w\in[M_0]}$ consist of independent candidates drawn from $\Pi_{\bX^n}^{\rmtG}$ before selection and expurgation.
It follows that
\begin{align}
\Pr\{\scC\notin\calA_n\}
&\leq\frac{n^\frac{3}{2}}{M_0}\sum_{w\in[M_0]}\sum_{u\in[M_0],u\ne w}\bbE_\scC\Bigg[\Pr_{P_{\bY_\rmb^n|\bX^n=\bX^n(w,k)}}\big\{i(\bX^n(u,k);\bY_\rmb^n)>\log\gamma_\mu^{(n)}(u,k)\big\}\Bigg]\label{eq:selection rejection -1}\\*
&\leq\frac{n^{\frac{3}{2}}}{M_0\prod_{j\in[m]}\Delta_j^{(n)}}\sum_{w\in[M_0]}\sum_{u\in[M_0],u\ne w}\bbE_{\bX^n(u,k)}\Bigg[\Pr_{\tilP_{\bY_\rmb^n}}\bigg\{\exp\big(i(\bX^n(u,k);\bY_\rmb^n)\big)>\frac{M_0n^{\frac{13}{2}}}{\prod_{j\in[m]}\Delta_j^{(n)}}\bigg\}\Bigg]\label{eq:selection rejection -2}\\*
&\leq\frac1{M_0^2n^5}\sum_{w\in[M_0]}\sum_{u\in[M_0],u\ne w}\bbE_{\bX^n(u,k)}\Bigg[\int_{\calY_\rmb^{m\times n}}\exp\big(i(\bX^n(u,k);\by_\rmb^n)\big)\tilP_{\bY_\rmb^n}(\by_\rmb^n)\rmd\by_\rmb^n\Bigg]\label{eq:selection rejection -3}\\*
&=\frac1{M_0^2n^5}\sum_{w\in[M_0]}\sum_{u\in[M_0],u\ne w}\bbE_{\bX^n(u,k)}\Bigg[\int_{\calY_\rmb^{m\times n}}P_{\bY_\rmb^n|\bX^n=\bX^n(u,k)}(\by_\rmb^n)\rmd\by_\rmb^n\Bigg]\label{eq:selection rejection -4}\\*
&=\Big(1-\frac1{M_0}\Big)n^{-5}\label{eq:selection rejection -5}\\*
&\leq n^{-5},\label{eq:selection rejection -6}
\end{align}
where \eqref{eq:selection rejection -1} follows from \eqref{eq:scheme acceptance} and the Markov inequality which implies that $\Pr\{X>a\}\leq\frac{\bbE[X]}{a}$ for any nonnegative random variable $X$ and any $a\in\bbR_+$, \eqref{eq:selection rejection -2} follows from \eqref{eq:tG}, \eqref{eq:scheme auxiliary output}, \eqref{eq:selection-threshold} and the independence of $\bX^n(w,k)$ and $\bX^n(u,k)$ for any $u\ne w$, together with the fact that $\bbE_X[\int f(X,y)\rmd y]=\int \bbE_X[f(X,y)]\rmd y$ for any nonnegative measurable function $f$, \eqref{eq:selection rejection -3} follows from the Markov inequality for the nonnegative likelihood ratio under $\tilP_{\bY_\rmb^n}$, \eqref{eq:selection rejection -4} follows from \eqref{eq:def ixy},
\eqref{eq:selection rejection -5} follows from the fact that $\int_{\calY_\rmb^{m\times n}}P_{\bY_\rmb^n|\bX^n=\bX^n(u,k)}(\by_\rmb^n)\rmd\by_\rmb^n=1$ and $\sum_{w\in[M_0]}\sum_{u\in[M_0],\,u\ne w}1=M_0(M_0-1)$, and \eqref{eq:selection rejection -6} follows from the assumption before \eqref{eq:def m0 m} that $M_0\geq n$ for any sufficiently large $n$.

Let $|\cdot|$ denote set cardinality below. For any chosen codebook in $\calA_n$, the number of eligible candidates satisfies
\begin{align}
&\Bigg|\bigg\{w\in[M_0]:\sum_{u\in[M_0],u\ne w}\Pr_{P_{\bY_\rmb^n|\bX^n=\bx^n(w,k)}}\big\{i(\bx^n(u,k);\bY_\rmb^n)>\log\gamma_\mu^{(n)}(u,k)\big\}\leq n^{-\frac{1}{2}}\bigg\}\Bigg|\nn\\*
&=M_0-\Bigg|\bigg\{w\in[M_0]:\sum_{u\in[M_0],u\ne w}\Pr_{P_{\bY_\rmb^n|\bX^n=\bx^n(w,k)}}\big\{i(\bx^n(u,k);\bY_\rmb^n)>\log\gamma_\mu^{(n)}(u,k)\big\}>n^{-\frac{1}{2}}\bigg\}\Bigg|\label{eq:selection eligible -1}\\*
&\geq M_0-\sqrt n\sum_{w\in[M_0]}\sum_{u\in[M_0],u\ne w}\Pr_{P_{\bY_\rmb^n|\bX^n=\bx^n(w,k)}}\big\{i(\bx^n(u,k);\bY_\rmb^n)>\log\gamma_\mu^{(n)}(u,k)\big\}\label{eq:selection eligible -2}\\*
&\geq\Big(1-\frac1n\Big)M_0\label{eq:selection eligible -3}\\*
&\geq M,\label{eq:selection eligible -4}
\end{align}
where \eqref{eq:selection eligible -1} follows from partitioning $[M_0]$ into eligible and ineligible indices, \eqref{eq:selection eligible -2} follows from every ineligible candidate contributing more than $n^{-\frac{1}{2}}$ to the sum of total competing codewords, \eqref{eq:selection eligible -3} follows from \eqref{eq:scheme acceptance}, and \eqref{eq:selection eligible -4} follows from \eqref{eq:def m0 m} and the fact that $\ceil{x}\ge x$ for any $x\in\bbR$.
Consequently, the first $M$ eligible indices in \eqref{eq:scheme eligibility} always exist.
It follows that
\begin{align}
\frac M{M_0}
&=\frac{\lfloor(1-\frac{1}{n})M_0\rfloor}{M_0}\label{eq:selection fraction -1}\\*
&\geq1-\frac1n-\frac1{M_0}\label{eq:selection fraction -2}\\*
&\geq1-\frac2n,\label{eq:selection fraction -3}
\end{align}
where \eqref{eq:selection fraction -1} follows from \eqref{eq:def m0 m}, \eqref{eq:selection fraction -2} follows from $\lfloor x\rfloor\geq x-1$ for any $x\in\bbR$, and \eqref{eq:selection fraction -3} follows from the fact that $M_0=\lceil\frac{nM}{n-1}\rceil\geq n$ for $M\geq n-1$.

\subsection{Proof of Lemma \ref{lemma:covert}}
\label{appendix:ach covertness}

In this proof, we analyze the covertness part for the achievability.
Fix any sufficiently large $n\in\bbN$ and recall that $\mu=1-\frac{1}{n}$. Recall from \eqref{eq:scheme actual output} and \eqref{eq:scheme silent output} that $Q_1^{(n)}$ is Willie's output distribution averaged over the independent uniform message $W\in[M]$ and key $K\in[L]$, while $Q_0^{(n)}$ is the noise output distribution.
Define an auxiliary output distribution:
\begin{align}
Q_{\bY_\rmw^n}^\rmG:=\prod_{j\in[m]}\calCN\bigl(\bzero,(1+\mu\lambda_{\rmw,j}^2\Psi_j(n))\bI_n\bigr).
\label{eq:achcov-07}
\end{align}
To derive a sufficient condition on the power vector $\bPsi(n)$ for the covertness constraint in \eqref{eq4:covertness constraint}, we explicitly expand $\bbD(Q_1^{(n)}\|Q_0^{(n)})$ as follows:
\begin{align}
&\bbD(Q_1^{(n)}\| Q_0^{(n)})\nn\\*
&=\bbE_{Q_1^{(n)}}\Bigg[\log\frac{Q_1^{(n)}(\bY_\rmw^n)}{Q_0^{(n)}(\bY_\rmw^n)}\Bigg]\label{eq:ach cov exp -1}\\*
&=\bbD(Q_1^{(n)}\| Q_{\bY_\rmw^n}^\rmG)
+\bbE_{Q_1^{(n)}}\Bigg[\log\frac{Q_{\bY_\rmw^n}^\rmG(\bY_\rmw^n)}{Q_0^{(n)}(\bY_\rmw^n)}\Bigg]\label{eq:ach cov exp -2}\\*
&=\bbD(Q_1^{(n)}\| Q_{\bY_\rmw^n}^\rmG)-n\sum_{j\in[m]}
\log\bigl(1+\mu\lambda_{\rmw,j}^2\Psi_j(n)\bigr)+\sum_{j\in[m]}
\frac{\mu\lambda_{\rmw,j}^2\Psi_j(n)}
{1+\mu\lambda_{\rmw,j}^2\Psi_j(n)}
\bbE_{Q_1^{(n)}}\bigl[\|{Y_{\rmw,j}^n}\|^2\bigr]\label{eq:ach cov exp -3}\\*
&=\bbD(Q_1^{(n)}\| Q_{\bY_\rmw^n}^\rmG)
-n\sum_{j\in[m]}\log(1+\mu\lambda_{\rmw,j}^2\Psi_j(n))+\sum_{j\in[m]}\frac{\mu\lambda_{\rmw,j}^2\Psi_j(n)}{1+\mu\lambda_{\rmw,j}^2\Psi_j(n)}
\bigl(n+\lambda_{\rmw,j}^2\bbE_{W,K}\|{x_j^n(W,K)}\|^2\bigr)\label{eq:ach cov exp -4}\\*
&\le\bbD(Q_1^{(n)}\| Q_{\bY_\rmw^n}^\rmG)
+n\sum_{j\in[m]}\biggl[\mu\lambda_{\rmw,j}^2\Psi_j(n)-\log(1+\mu\lambda_{\rmw,j}^2\Psi_j(n))+\frac{\mu(1-\mu)\lambda_{\rmw,j}^4\Psi_j^2(n)}{1+\mu\lambda_{\rmw,j}^2\Psi_j(n)}\biggr]\label{eq:ach cov exp -5}\\*
&\le\bbD(Q_1^{(n)}\| Q_{\bY_\rmw^n}^\rmG)
+\frac n2\mu(2-\mu)\sum_{j\in[m]}\lambda_{\rmw,j}^4\Psi_j^2(n)\label{eq:ach cov exp -6}\\*
&\le\bbD(Q_1^{(n)}\| Q_{\bY_\rmw^n}^\rmG)
+\frac n2\sum_{j\in[m]}\lambda_{\rmw,j}^4\Psi_j^2(n),\label{eq:ach cov exp -7}
\end{align}
where \eqref{eq:ach cov exp -1} follows from the definition of KLD, \eqref{eq:ach cov exp -2} follows by introducing the auxiliary distribution $Q_{\bY_\rmw^n}^\rmG$, \eqref{eq:ach cov exp -3} follows from \eqref{eq:achcov-07} and the fact that $Q_0^{(n)}=\prod_{j\in[m]}\calCN(\bzero,\bI_n)$, \eqref{eq:ach cov exp -4} follows from the fact that $Y_{\rmw,j}^n=\lambda_{\rmw,j}x_j^n(W,K)+Z_{\rmw,j}^n$ and $\bbE[\|Z_{\rmw,j}^n\|^2]=n$ for any $j\in[m]$, \eqref{eq:ach cov exp -5} follows from the fact that $\|x_j^n(w,k)\|^2\le n\Psi_j(n)$ for any $w\in[M]$ and $k\in[L]$, \eqref{eq:ach cov exp -6} follows from the fact that $t-\log(1+t)\le\frac{t^2}{2}$ for $t\ge0$ and $1+\mu\lambda_{\rmw,j}^2\Psi_j(n)\ge1$, and \eqref{eq:ach cov exp -7} follows from the fact that $\mu=1-\frac{1}{n}$.

Let $Q_{\bY_\rmw^n}^{\rmtG}$ denote the output distribution induced by the ideal truncated Gaussian input $\Pi_{\bX^n}^{\rmtG}$ in \eqref{eq:tG}. This output distribution is obtained by averaging the output over the random candidate codebooks before selection and expurgation, whereas $Q_1^{(n)}$ is obtained by averaging over messages and keys for a fixed expurgated codebook. We therefore divide the following analysis into two steps: \emph{1)} bound $\bbD(Q_{\bY_\rmw^n}^{\rmtG}\|Q_{\bY_\rmw^n}^{\rmG})$ for the ideal truncated Gaussian output; \emph{2)} transfer this bound to $\bbD(Q_1^{(n)}\|Q_{\bY_\rmw^n}^{\rmG})$ by analyzing the changes caused by codebook selection, key averaging and codeword expurgation, and obtain a sufficient power condition for covertness.

\subsubsection{KLD Bound for the Truncated Gaussian Output}

To realize the auxiliary output $Q_{\bY_\rmw^n}^\rmG$ defined in \eqref{eq:achcov-07} through Willie's channel, construct independent Gaussian input $\barX_j^n\sim\calCN\bigl(\bzero,\mu\Psi_j(n)\bI_n\bigr)$ for any $j\in[m]$, independently of the channel noise.
To express the squared input distance as the squared difference of the norms, we construct $\barX_j^n$ in the same direction as the truncated Gaussian input row $X_j^n\sim\Pi_{X_j^n}^{\rmtG}$.
Specifically, independently of $X_j^n$, draw the norm of $\barX_j^n$ according to the norm distribution of $\calCN(\bzero,\mu\Psi_j(n)\bI_n)$, and choose its direction to satisfy
\begin{align}
\frac{\barX_j^n}{\|\barX_j^n\|}=\frac{X_j^n}{\|X_j^n\|}.
\label{eq:achcov-common-direction}
\end{align}
Since the truncated Gaussian density depends only on the norm, the direction of $X_j^n$ is uniform on the complex unit sphere and independent of its norm. The constructed $\barX_j^n$ therefore has a uniform direction independent of its Gaussian norm, which yields $\barX_j^n\sim\calCN(\bzero,\mu\Psi_j(n)\bI_n)$ for any $j\in[m]$.
Construct the pairs $(X_j^n,\barX_j^n)$ independently across $j\in[m]$, and let $(Q_{\bY_\rmw^n}^{\rmtG},Q_{\bY_\rmw^n}^\rmG)$ denote Willie's output distributions induced by $(\{X_j^n\}_{j\in[m]},\{\barX_j^n\}_{j\in[m]})$, respectively. Note that $Q_{\bY_\rmw^n}^{\rmtG}$ is the ideal output induced by the truncated Gaussian input, before codebook selection and codeword expurgation.

All expectations below are over the joint distribution of the constructed input pairs $\{(X_j^n,\barX_j^n)\}_{j\in[m]}$.
It follows that
\begin{align}
&\bbD\bigl(Q_{\bY_\rmw^n}^{\rmtG}\| Q_{\bY_\rmw^n}^{\rmG}
\bigr)\nn\\*
&=\int_{\calY_\rmw^{m\times n}}\bbE\Bigg[\prod_{j\in[m]}P_{Y_{\rmw,j}^n| X_j^n}(y_{\rmw,j}^n| X_j^n)\Bigg]\cdot
\log\frac{\bbE\Big[\prod_{j\in[m]}P_{Y_{\rmw,j}^n| X_j^n}(y_{\rmw,j}^n| X_j^n)\Big]}{\bbE\Big[\prod_{j\in[m]}P_{Y_{\rmw,j}^n| X_j^n}(y_{\rmw,j}^n|\barX_j^n)\Big]}\rmd\by_\rmw^n
\label{eq:kld tg g -1}\\*
&\le\bbE\Bigg[\bbD\Bigg(\prod_{j\in[m]}\calCN(\lambda_{\rmw,j}X_j^n,\bI_n)\bigg\|\prod_{j\in[m]}\calCN(\lambda_{\rmw,j}\barX_j^n,\bI_n)\Bigg)\Bigg]
\label{eq:kld tg g -2}\\*
&=\bbE\Bigg[\int_{\calY_\rmw^{m\times n}}\Bigg(\prod_{\ell\in[m]}P_{Y_{\rmw,\ell}^n| X_\ell^n}(y_{\rmw,\ell}^n| X_\ell^n)\Bigg)\sum_{j\in[m]}\log\frac{P_{Y_{\rmw,j}^n| X_j^n}(y_{\rmw,j}^n| X_j^n)}{P_{Y_{\rmw,j}^n| X_j^n}(y_{\rmw,j}^n|\barX_j^n)}\rmd\by_\rmw^n\Bigg]
\label{eq:kld tg g -3}\\*
&=\sum_{j\in[m]}\bbE\Bigg[\Bigg(\int_{\calY_\rmw^n}P_{Y_{\rmw,j}^n| X_j^n}(y_{\rmw,j}^n| X_j^n)\cdot\log\frac{P_{Y_{\rmw,j}^n| X_j^n}(y_{\rmw,j}^n| X_j^n)}{P_{Y_{\rmw,j}^n| X_j^n}(y_{\rmw,j}^n|\barX_j^n)}\rmd y_{\rmw,j}^n\Bigg)\prod_{\ell\in[m],\ell\ne j}\Bigg(\int_{\calY_\rmw^n}P_{Y_{\rmw,\ell}^n| X_\ell^n}(y_{\rmw,\ell}^n| X_\ell^n)\rmd y_{\rmw,\ell}^n\Bigg)\Bigg]
\label{eq:kld tg g -4}\\*
&=\sum_{j\in[m]}\bbE\Bigg[\int_{\calY_\rmw^n}P_{Y_{\rmw,j}^n| X_j^n}(y_{\rmw,j}^n| X_j^n)\cdot\log\frac{P_{Y_{\rmw,j}^n| X_j^n}(y_{\rmw,j}^n| X_j^n)}{P_{Y_{\rmw,j}^n| X_j^n}(y_{\rmw,j}^n|\barX_j^n)}\rmd y_{\rmw,j}^n\Bigg]
\label{eq:kld tg g -5}\\*
&=\sum_{j\in[m]}\bbE\Big[\bbD\Big(\calCN(\lambda_{\rmw,j}X_j^n,\bI_n)\big\|\calCN(\lambda_{\rmw,j}\barX_j^n,\bI_n)\Big)\Big],
\label{eq:kld tg g -6}
\end{align}
where \eqref{eq:kld tg g -1} follows from the definition of KLD and the fact that $Q_{\bY_\rmw^n}^{\rmtG}(\by_\rmw^n)=\bbE\big[\prod_{j\in[m]}P_{Y_{\rmw,j}^n| X_j^n}(y_{\rmw,j}^n| X_j^n)\big]$ and
$Q_{\bY_\rmw^n}^{\rmG}(\by_\rmw^n)=\bbE\big[\prod_{j\in[m]}P_{Y_{\rmw,j}^n| X_j^n}(y_{\rmw,j}^n|\barX_j^n)\big]$, \eqref{eq:kld tg g -2} follows from the Jensen inequality which implies that $\bbE[f(X)]\ge f(\bbE[X])$ for a convex function $f(\cdot)$ and a random variable $X$, \eqref{eq:kld tg g -3} follows from the definition of KLD and by expanding the logarithm of a product into a sum, \eqref{eq:kld tg g -4} follows from the fact that the logarithmic
ratio in the $j$-th summand depends only on $y_{\rmw,j}^n$,
while $\int_{\calY_\rmw^n}P_{Y_{\rmw,\ell}^n|X_\ell^n}(y_{\rmw,\ell}^n| X_\ell^n)\rmd y_{\rmw,\ell}^n=1$ for any $\ell\ne j$, \eqref{eq:kld tg g -5} follows from the fact that $\int_{\calY_\rmw^n}P_{Y_{\rmw,\ell}^n| X_\ell^n}(y_{\rmw,\ell}^n| X_\ell^n)\rmd y_{\rmw,\ell}^n=1$ for any $\ell\in[m]$, and \eqref{eq:kld tg g -6} follows from the definition of KLD and the fact that $P_{Y_{\rmw,j}^n| X_j^n}(\cdot| X_j^n)=\calCN(\lambda_{\rmw,j}X_j^n,\bI_n)$ and $P_{Y_{\rmw,j}^n| X_j^n}(\cdot|\barX_j^n)=\calCN(\lambda_{\rmw,j}\barX_j^n,\bI_n)$.
The above bound reduces the comparison of the two output distributions to the KLD between conditional Gaussian distributions with the same covariance matrix $\bI_n$. We next analyze the right hand side of \eqref{eq:kld tg g -6}. For any $j\in[m]$, it follows that
\begin{align}
&\bbE\Big[\bbD\Big(\calCN(\lambda_{\rmw,j}X_j^n,\bI_n)\|\calCN(\lambda_{\rmw,j}\barX_j^n,\bI_n)\Big)\Big]\nn\\*
&=\bbE\Bigg[\int_{\calY_\rmw^n}\frac{\Exp{-\|y_{\rmw,j}^n-\lambda_{\rmw,j}X_j^n\|^2}}{\pi^n}\cdot\Big(\|y_{\rmw,j}^n-\lambda_{\rmw,j}\barX_j^n\|^2-\|y_{\rmw,j}^n-\lambda_{\rmw,j}X_j^n\|^2\Big)\rmd y_{\rmw,j}^n\Bigg]
\label{eq:cn x hatx -1}\\*
&=\bbE\Bigg[\int_{\calY_\rmw^n}P_{Y_{\rmw,j}^n| X_j^n}(y_{\rmw,j}^n| X_j^n)\cdot\bigg(\lambda_{\rmw,j}^2\|X_j^n-\barX_j^n\|^2+2\lambda_{\rmw,j}\Re\Big((X_j^n-\barX_j^n)^\rmH(y_{\rmw,j}^n-\lambda_{\rmw,j}X_j^n)\Big)\bigg)\rmd y_{\rmw,j}^n\Bigg]
\label{eq:cn x hatx -2}\\*
&=\lambda_{\rmw,j}^2\bbE\bigl[\|X_j^n-\barX_j^n\|^2\bigr]
\label{eq:cn x hatx -3}\\*
&=\lambda_{\rmw,j}^2\bbE\Big[\big(\|X_j^n\|-\|\barX_j^n\|\big)^2\Big]\label{eq:cn x hatx -4}\\*
&\le \lambda_{\rmw,j}^2\cdot\bigg(2\bbE\bigg[\Bigl(\|{X_j^n}\|-\sqrt{\mu n\Psi_j(n)}\Bigr)^2\bigg]+2\bbE\bigg[\Bigl(\|{\barX_j^n}\|-\sqrt{\mu n\Psi_j(n)}\Bigr)^2\bigg]\bigg)\label{eq:cn x hatx -5}\\*
&\le\lambda_{\rmw,j}^2\cdot\Big( 2n(1-\mu)^2\Psi_j(n)+2\mu\Psi_j(n)\Big)\label{eq:cn x hatx -6}\\*
&=2\lambda_{\rmw,j}^2\Psi_j(n),\label{eq:cn x hatx -7}
\end{align}
where \eqref{eq:cn x hatx -1} follows from the fact that $P_{Y_{\rmw,j}^n|X_j^n}(y_{\rmw,j}^n| X_j^n)=\frac{\exp(-\|y_{\rmw,j}^n-\lambda_{\rmw,j}X_j^n\|^2)}{\pi^n}$ and $P_{Y_{\rmw,j}^n| X_j^n}(y_{\rmw,j}^n|\barX_j^n)=\frac{\exp(-\|y_{\rmw,j}^n-\lambda_{\rmw,j}\barX_j^n\|^2)}{\pi^n}$, \eqref{eq:cn x hatx -3} follows from the fact that $Y_{\rmw,j}^n-\lambda_{\rmw,j}X_j^n=Z_{\rmw,j}^n$, where $Z_{\rmw,j}^n$ has zero mean and is independent of
$(X_j^n,\barX_j^n)$, and $\int_{\calY_\rmw^n}P_{Y_{\rmw,j}^n| X_j^n}(y_{\rmw,j}^n| X_j^n)\rmd y_{\rmw,j}^n=1$, \eqref{eq:cn x hatx -4} follows from the common direction construction in \eqref{eq:achcov-common-direction}, \eqref{eq:cn x hatx -5} follows by introducing an auxiliary term of $\sqrt{\mu n\Psi_j(n)}$ and applying $(a-b)^2\le 2a^2+2b^2$ for any $(a,b)\in\bbR^2$, \eqref{eq:cn x hatx -6} follows from the fact that $\mu\sqrt{n\Psi_j(n)}\le\|{X_j^n}\|\le\sqrt{n\Psi_j(n)}$ defined in \eqref{eq:tG} and $\mu\in(0,1)$, which yields $|{\|{X_j^n}\|-\sqrt{\mu n\Psi_j(n)}}|\le(1-\mu)\sqrt{n\Psi_j(n)}$ and from the fact that
\begin{align}
\bbE\bigg[\Big(\|{\barX_j^n}\|-\sqrt{\mu n\Psi_j(n)}\Big)^2\bigg]
&=\bbE\Bigg[\Bigg(\frac{\|{\barX_j^n}\|^2-\mu n\Psi_j(n)}{\|{\barX_j^n}\|+\sqrt{\mu n\Psi_j(n)}}\Bigg)^2\Bigg]\label{eq:achcov-17}\\*
&\le\frac{n\mu^2\Psi_j^2(n)}{\mu n\Psi_j(n)}\label{eq:achcov-18}=\mu\Psi_j(n),
\end{align}
where \eqref{eq:achcov-17} follows from the difference of squares formula, and \eqref{eq:achcov-18} follows from the fact that $\|\bar X_j^n\|\ge0$, which yields $(\|\bar X_j^n\|+\sqrt{\mu n\Psi_j(n)})^2\ge\mu n\Psi_j(n)$, and the fact that $\barX_j^n\sim\calCN(\bzero,\mu\Psi_j(n)\bI_n)$, which yields
$\bbE[(\|\barX_j^n\|^2-\mu n\Psi_j(n))^2]=\var(\|\barX_j^n\|^2)=n\mu^2\Psi_j^2(n)$, and \eqref{eq:cn x hatx -7} follows from the fact that $\mu=1-\frac{1}{n}$.
Substituting \eqref{eq:cn x hatx -7} into \eqref{eq:kld tg g -6} leads to
\begin{align}
\label{eq:results tg g}
\bbD\bigl(Q_{\bY_\rmw^n}^{\rmtG}\| Q_{\bY_\rmw^n}^{\rmG}
\bigr)\le 2\sum_{j\in[m]}\lambda_{\rmw,j}^2\Psi_j(n).
\end{align}

\subsubsection{KLD Bound for the Actual Output}

The preceding analysis bounds the KLD between the ideal truncated Gaussian output distribution $Q_{\bY_\rmw^n}^{\rmtG}$ and the auxiliary Gaussian output distribution $Q_{\bY_\rmw^n}^{\rmG}$ in \eqref{eq:results tg g}.
We next use \eqref{eq:results tg g} to bound the KLD between the output averaged over chosen codebooks and $Q_{\bY_\rmw^n}^{\rmG}$, and then transfer this bound to the actual output distribution $Q_1^{(n)}$ through key averaging and codeword expurgation.

Under the coding scheme in Section~\ref{subsec:4.1}, fix any sufficiently large $n\in\bbN$ and then fix any sufficiently large $L\in\bbN$.
All expectations below are over the $L$ independently generated chosen codebooks obtained according to \eqref{eq:scheme acceptance}. The corresponding expurgated codebooks are obtained according to \eqref{eq:scheme eligibility}.
We show in Appendix~\ref{appendix:awgn_ach_actual_G} that
\begin{align}
\bbE\Big[\bbD\big(Q_1^{(n)}\|Q_{\bY_\rmw^n}^{\rmG}\big)\Big]\le6\sum_{j\in[m]}\lambda_{\rmw,j}^2\Psi_j(n)+\frac{8\log n}{n}.
\label{eq:awgn_ach_actual_G_transfer}
\end{align}
Taking the expectation in \eqref{eq:ach cov exp -7} over the independently generated chosen codebooks and using \eqref{eq:awgn_ach_actual_G_transfer}, we obtain
\begin{align}
\bbE\Big[\bbD\big(Q_1^{(n)}\|Q_0^{(n)}\big)\Big]\leq\frac{n}{2}\sum_{j\in[m]}\lambda_{\rmw,j}^4\Psi_j^2(n)+6\sum_{j\in[m]}\lambda_{\rmw,j}^2\Psi_j(n)+\frac{8\log n}{n}.
\label{eq:awgn_ach_expected_covertness}
\end{align}
To obtain an expurgated codebook satisfying the covertness constraint in \eqref{eq4:covertness constraint}, it suffices to choose $\bPsi(n)$ such that the right hand side of \eqref{eq:awgn_ach_expected_covertness} is at most $\delta$, i.e.,
\begin{align}
\frac n2\sum_{j\in[m]}\lambda_{\rmw,j}^4\Psi_j^2(n)+6\sum_{j\in[m]}\lambda_{\rmw,j}^2\Psi_j(n)+\frac{8\log n}{n}\le\delta.
\end{align}
Under this condition, $\bbE[\bbD(Q_1^{(n)}\|Q_0^{(n)})]\le\delta$, so there exists a realization of the expurgated codebook satisfying $\bbD(Q_1^{(n)}\|Q_0^{(n)})\le\delta$.
Fixing such a realization establishes the desired covertness guarantee. The proof of Lemma~\ref{lemma:covert} is now completed.

\subsection{Proof of \texorpdfstring{\eqref{eq:awgn_ach_actual_G_transfer}}{(\ref{eq:awgn_ach_actual_G_transfer})}}
\label{appendix:awgn_ach_actual_G}

The proof proceeds in three steps: \emph{1)} bound the KLD between the output distribution averaged over chosen codebooks and the Gaussian output distribution $Q_{\bY_\rmw^n}^\rmG$; \emph{2)} approximate this distribution by averaging over a sufficiently large finite number of independently generated chosen codebooks; \emph{3)} control the effect of codeword expurgation and combine the preceding bounds to obtain the desired result in \eqref{eq:awgn_ach_actual_G_transfer}.

\subsubsection{Codebook Selection}

Fix any $k\in[L]$. Recall that $\scC=\{\bX^n(w,k)\}_{w\in[M_0]}$ is the random candidate codebook before selection, and $\calA_n$ is the set of chosen codebooks defined in \eqref{eq:scheme acceptance}.
Before codeword expurgation, define Willie's output density conditioned on the acceptance indicator $\bbo\{\scC\in\calA_n\}$ by
\begin{align}
\label{eq:def of q 1 10}
Q_{\bY_\rmw^n|\bbo\{\scC\in\calA_n\}}(\by_\rmw^n):=\bbE_\scC\Bigg[\frac1{M_0}\sum_{w\in[M_0]}P_{\bY_\rmw^n|\bX^n}(\by_\rmw^n|\bX^n(w,k))\Big|\bbo\{\scC\in\calA_n\}\Bigg].
\end{align}
This part focuses on analyzing $\bbD(Q_{\bY_\rmw^n|\bbo\{\scC\in\calA_n\}=1}\|Q_{\bY_\rmw^n}^{\rmG})$. If $\P{\scC\notin\calA_n}=0$, then $Q_{\bY_\rmw^n|\bbo\{\scC\in\calA_n\}=1}=Q_{\bY_\rmw^n}^{\rmtG}$, and the desired bound follows directly from the previously established bound for $Q_{\bY_\rmw^n}^{\rmtG}$ in \eqref{eq:results tg g}. We therefore consider $\P{\scC\notin\calA_n}>0$ below.
Fix any decoding threshold $\gamma_\mu^{(n)}(w,k)$ satisfying \eqref{eq:selection-threshold}.
It follows that
\begin{align}
&\Pr\{\scC\in\calA_n\}{\mathbb{D}\Big(Q_{\bY_\rmw^n|\bbo\{\scC\in\calA_n\}=1}\|Q_{\bY_\rmw^n}^{\rmG}\Big)}\nn\\*
&\le\bbE_\scC\Big[\bbD\big(Q_{\bY_\rmw^n|\bbo\{\scC\in\calA_n\}}\|
Q_{\bY_\rmw^n}^{\rmG}\big)\Big]
\label{eq:achcov intro tg-1}\\*
&=\underbrace{\bbE_\scC\Bigg[\int_{\calY_\rmw^{m\times n}}Q_{\bY_\rmw^n|\bbo\{\scC\in\calA_n\}}(\by_\rmw^n)\log\frac{Q_{\bY_\rmw^n|\bbo\{\scC\in\calA_n\}}(\by_\rmw^n)}{Q_{\bY_\rmw^n}^{\rmtG}(\by_\rmw^n)}\rmd\by_\rmw^n\Bigg]}_{:=\calE_1}+\underbrace{\int_{\calY_\rmw^{m\times n}}\bbE_\scC\Big[Q_{\bY_\rmw^n|\bbo\{\scC\in\calA_n\}}(\by_\rmw^n)\Big]\log\frac{Q_{\bY_\rmw^n}^{\rmtG}(\by_\rmw^n)}{Q_{\bY_\rmw^n}^{\rmG}(\by_\rmw^n)}\rmd\by_\rmw^n}_{:=\calE_2},\label{eq:achcov intro tg-2}
\end{align}
where \eqref{eq:achcov intro tg-1} follows by adding the nonnegative KLD contribution corresponding to rejection, and \eqref{eq:achcov intro tg-2} follows by introducing $Q_{\bY_\rmw^n}^{\rmtG}$ as an auxiliary output distribution and splitting the logarithm. Let $I(\cdot;\cdot)$ and $H(\cdot)$ be mutual information and discrete entropy, respectively.

For the first term $\calE_1$ in \eqref{eq:achcov intro tg-2}, it follows that
\begin{align}
\calE_1
&=\sum_{b\in\{0,1\}}\P{\bbo\{\scC\in\calA_n\}=b}\int_{\calY_\rmw^{m\times n}}Q_{\bY_\rmw^n|\bbo\{\scC\in\calA_n\}=b}(\by_\rmw^n)\log\frac{Q_{\bY_\rmw^n|\bbo\{\scC\in\calA_n\}=b}(\by_\rmw^n)}{Q_{\bY_\rmw^n}^{\rmtG}(\by_\rmw^n)}\rmd\by_\rmw^n\label{eq:i h -1}\\*
&=I\Big(\bbo\{\scC\in\calA_n\};\bY_\rmw^n\Big)\label{eq:i h -2}\\*
&\le H\Big(\bbo\{\scC\in\calA_n\}\Big)\label{eq:i h -3}\\*
&=-\P{\scC\in\calA_n}\log\P{\scC\in\calA_n}-\P{\scC\notin\calA_n}\log\P{\scC\notin\calA_n}\label{eq:i h -4}\\*
&\le\P{\scC\notin\calA_n}-\P{\scC\notin\calA_n}\log\P{\scC\notin\calA_n}\label{eq:i h -5}\\*
&\le n^{-5}(1+5\log n),\label{eq:i h -6}
\end{align}
where \eqref{eq:i h -1} follows by expanding the expectation over the two values of the acceptance indicator $\bbo\{\scC\in\calA_n\}$, \eqref{eq:i h -2} follows from the definition of mutual information and the fact that $Q_{\bY_\rmw^n}^{\rmtG}(\by_\rmw^n)$ is the marginal density of $\bY_\rmw^n$ under the joint distribution of $(\bbo\{\scC\in\calA_n\},\bY_\rmw^n)$ before codebook selection since
\begin{align}
\bbE_\scC\Big[
Q_{\bY_\rmw^n|\bbo\{\scC\in\calA_n\}}(\by_\rmw^n)\Big]
&=\bbE_\scC\Bigg[\bbE_\scC\Bigg[\frac1{M_0}\sum_{w\in[M_0]}P_{\bY_\rmw^n|\bX^n}(\by_\rmw^n|\bX^n(w,k))\Big|\bbo\{\scC\in\calA_n\}\Bigg]\Bigg]\label{eq:marginal Q tg-1}\\*
&=\bbE_\scC\Bigg[\frac1{M_0}\sum_{w\in[M_0]}P_{\bY_\rmw^n|\bX^n}
(\by_\rmw^n|\bX^n(w,k))\Bigg]\label{eq:marginal Q tg-2}\\*
&=\frac1{M_0}\sum_{u\in[M_0]}\int_{\bbC^{m\times n}}\Pi_{\bX^n}^{\rmtG}(\bx^n)P_{\bY_\rmw^n|\bX^n}(\by_\rmw^n|\bx^n)\rmd\bx^n\label{eq:marginal Q tg-4}\\*
&=Q_{\bY_\rmw^n}^{\rmtG}(\by_\rmw^n),\label{eq:marginal Q tg-5}
\end{align}
where \eqref{eq:marginal Q tg-1} follows from the definition of $Q_{\bY_\rmw^n|\bbo\{\scC\in\calA_n\}}$ in \eqref{eq:def of q 1 10}, \eqref{eq:marginal Q tg-2} follows from the law of total expectation, \eqref{eq:marginal Q tg-4} follows from linearity of expectation and the fact that each candidate has marginal distribution $\Pi_{\bX^n}^{\rmtG}$ before selection, and \eqref{eq:marginal Q tg-5} follows from the definition of $Q_{\bY_\rmw^n}^{\rmtG}$ and the fact that all $M_0$ summands equal the same output density. Eq. \eqref{eq:i h -3} follows from the fact that $I(\bbo\{\scC\in\calA_n\};\bY_\rmw^n)=H(\bbo\{\scC\in\calA_n\})-H(\bbo\{\scC\in\calA_n\}|\bY_\rmw^n)$ and $H(\bbo\{\scC\in\calA_n\}|\bY_\rmw^n)\ge0$, \eqref{eq:i h -4} follows from the definition of entropy for the binary acceptance indicator, \eqref{eq:i h -5} follows from the fact that $-(1-t)\log(1-t)\le t$ for $t\in[0,1)$, and \eqref{eq:i h -6} follows from \eqref{eq:selection-probability} in
Lemma~\ref{lemma:codebook_selection} and the monotonicity of $(t-t\log t)$ on $(0,1]$.

For the second term $\calE_2$ in \eqref{eq:achcov intro tg-2}, it follows that
\begin{align}
\calE_2
&=\int_{\calY_\rmw^{m\times n}}Q_{\bY_\rmw^n}^{\rmtG}(\by_\rmw^n)\log\frac{Q_{\bY_\rmw^n}^{\rmtG}(\by_\rmw^n)}{Q_{\bY_\rmw^n}^{\rmG}(\by_\rmw^n)}\rmd\by_\rmw^n\label{eq:e2 d cal-1}\\*
&\le2\sum_{j\in[m]}\lambda_{\rmw,j}^2\Psi_j(n),\label{eq:e2 d cal-3}
\end{align}
where \eqref{eq:e2 d cal-1} follows from \eqref{eq:marginal Q tg-5}, and \eqref{eq:e2 d cal-3} follows from the definition of KLD and \eqref{eq:results tg g}.
It follows from \eqref{eq:achcov intro tg-2} that
\begin{align}
\bbD\Big(Q_{\bY_\rmw^n|\bbo\{\scC\in\calA_n\}=1}\|Q_{\bY_\rmw^n}^{\rmG}\Big)
&\le\frac{\calE_1+\calE_2}{\P{\scC\in\calA_n}}\label{eq:selection-final-bound-1}\\*
&\le\frac{n^{-5}(1+5\log n)+2\sum_{j\in[m]}\lambda_{\rmw,j}^2\Psi_j(n)}
{1-n^{-5}}\label{eq:selection-final-bound-2}\\*
&\le3\sum_{j\in[m]}\lambda_{\rmw,j}^2\Psi_j(n)+n^{-2},
\label{eq:selection-final-bound-3}
\end{align}
where \eqref{eq:selection-final-bound-2} follows from \eqref{eq:selection-probability} in Lemma~\ref{lemma:codebook_selection}, which implies $\P{\scC\in\calA_n}=1-\P{\scC\notin\calA_n}\ge1-n^{-5}$, together with \eqref{eq:i h -6} and \eqref{eq:e2 d cal-3}, and \eqref{eq:selection-final-bound-3} follows from the fact that $\frac{2}{1-n^{-5}}\le 3$ and
$\frac{n^{-5}(1+5\log n)}{1-n^{-5}}\le n^{-2}$ for sufficiently large $n$, yielding a bound sufficient for the subsequent second-order achievability analysis. This establishes the desired KLD bound for the output averaged over chosen codebooks, before key averaging and codeword expurgation.

\subsubsection{Key Averaging}
For any key $k\in[L]$, independently generate a chosen codebook according to the selection rule in \eqref{eq:scheme acceptance}, and denote its $M_0$ candidates before codeword expurgation by $\{\bX^n(w,k)\}_{w\in[M_0]}$. Each codebook has the same distribution as $\scC$ conditioned on $\scC\in\calA_n$.
Define the output density for any $k\in[L]$ and that averaged over the keys and candidates by
\begin{align}
Q_{\bY_\rmw^n}^{(k)}(\by_\rmw^n)&:=\frac1{M_0}\sum_{w\in[M_0]}P_{\bY_\rmw^n|\bX^n}(\by_\rmw^n|\bX^n(w,k)),\label{eq:def k Q}\\*
\barQ_{\bY_\rmw^n}^{(L)}(\by_\rmw^n)&:=\frac1L\sum_{k\in[L]}Q_{\bY_\rmw^n}^{(k)}(\by_\rmw^n),
\label{eq:key-average-output}
\end{align}
respectively.
In this part, we shall show that, for any sufficiently large $n\in\bbN$, there exists a finite $L\in\bbN$ such that
\begin{align}
\bbE[\bbD(\barQ_{\bY_\rmw^n}^{(L)}\|Q_{\bY_\rmw^n}^{\rmG})]\le3\sum_{j\in[m]}\lambda_{\rmw,j}^2\Psi_j(n)+4n^{-2},
\end{align}
which will be used, together with the subsequent codeword expurgation analysis, to establish the covertness constraint. Here, the expectation is over the independently generated chosen codebooks for all $k\in[L]$, and the same convention applies to all expectations in this part unless otherwise specified.
For the following approximation argument, fix any sufficiently large $n\in\bbN$ and consider the limit $L\to\infty$.
Introducing $Q_{\bY_\rmw^n|\bbo\{\scC\in\calA_n\}=1}$ as an auxiliary output distribution and splitting the logarithm lead to
\begin{align}
\bbE\Big[\bbD\Big(\barQ_{\bY_\rmw^n}^{(L)}
\|Q_{\bY_\rmw^n}^{\rmG}\Big)\Big]=\bbE\Big[\bbD\Big(\barQ_{\bY_\rmw^n}^{(L)}\|Q_{\bY_\rmw^n|\bbo\{\scC\in\calA_n\}=1}\Big)\Big]+\underbrace{\int_{\calY_\rmw^{m\times n}}\bbE\Big[\barQ_{\bY_\rmw^n}^{(L)}(\by_\rmw^n)\Big]\log\frac{Q_{\bY_\rmw^n|\bbo\{\scC\in\calA_n\}=1}(\by_\rmw^n)}{Q_{\bY_\rmw^n}^{\rmG}(\by_\rmw^n)}\rmd\by_\rmw^n}_{:=\calE_3}.
\label{eq:key-average-gaussian-two}
\end{align}

For the first term in \eqref{eq:key-average-gaussian-two}, it follows that
\begin{align}
\bbE\Big[\bbD\Big(\barQ_{\bY_\rmw^n}^{(L)}\|Q_{\bY_\rmw^n|\bbo\{\scC\in\calA_n\}=1}\Big)\Big]
&=\frac1L\sum_{k\in[L]}\bbE\Bigg[\int_{\calY_\rmw^{m\times n}}
Q_{\bY_\rmw^n}^{(k)}(\by_\rmw^n)\cdot\log\frac{\barQ_{\bY_\rmw^n}^{(L)}(\by_\rmw^n)}{Q_{\bY_\rmw^n|\bbo\{\scC\in\calA_n\}=1}(\by_\rmw^n)}\rmd\by_\rmw^n\Bigg]
\label{eq:key-average-kld-2}\\*
&=\bbE\Bigg[\int_{\calY_\rmw^{m\times n}}Q_{\bY_\rmw^n}^{(1)}(\by_\rmw^n)\cdot\log\frac{\barQ_{\bY_\rmw^n}^{(L)}(\by_\rmw^n)}{Q_{\bY_\rmw^n|\bbo\{\scC\in\calA_n\}=1}(\by_\rmw^n)}\rmd\by_\rmw^n\Bigg]
\label{eq:key-average-kld-3}\\*
&=\bbE\Bigg[\int_{\calY_\rmw^{m\times n}}Q_{\bY_\rmw^n}^{(1)}(\by_\rmw^n)\cdot\bbE\Bigg[\log\frac{\barQ_{\bY_\rmw^n}^{(L)}(\by_\rmw^n)}{Q_{\bY_\rmw^n|\bbo\{\scC\in\calA_n\}=1}(\by_\rmw^n)}\Big|\{\bX^n(u,1)\}_{u\in[M_0]}\Bigg]\rmd\by_\rmw^n\Bigg]
\label{eq:key-average-kld-4}\\*
&\le\bbE\Bigg[\int_{\calY_\rmw^{m\times n}}Q_{\bY_\rmw^n}^{(1)}(\by_\rmw^n)\cdot\log\frac{\bbE\Big[\barQ_{\bY_\rmw^n}^{(L)}(\by_\rmw^n)\big|\{\bX^n(u,1)\}_{u\in[M_0]}\Big]}{Q_{\bY_\rmw^n|\bbo\{\scC\in\calA_n\}=1}(\by_\rmw^n)}\rmd\by_\rmw^n\Bigg]
\label{eq:key-average-kld-5}\\*
&=\bbE\Bigg[\int_{\calY_\rmw^{m\times n}}Q_{\bY_\rmw^n}^{(1)}(\by_\rmw^n)\cdot\log\bigg(\frac{L-1}{L}+\frac{Q_{\bY_\rmw^n}^{(1)}(\by_\rmw^n)}{L\cdot Q_{\bY_\rmw^n|\bbo\{\scC\in\calA_n\}=1}(\by_\rmw^n)}\bigg)\rmd\by_\rmw^n\Bigg]
\label{eq:key-average-kld-6}\\*
&\le\bbE\Bigg[\int_{\calY_\rmw^{m\times n}}Q_{\bY_\rmw^n}^{(1)}(\by_\rmw^n)\cdot\log\bigg(1+\frac{Q_{\bY_\rmw^n}^{(1)}(\by_\rmw^n)}{L\cdot Q_{\bY_\rmw^n|\bbo\{\scC\in\calA_n\}=1}(\by_\rmw^n)}\bigg)\rmd\by_\rmw^n\Bigg],
\label{eq:key-average-kld-7}
\end{align}
where \eqref{eq:key-average-kld-2} follows from the definition
of KLD and \eqref{eq:key-average-output}, and \eqref{eq:key-average-kld-3} follows since the $L$ terms of the i.i.d. chosen codebooks are equal by symmetry across the keys, \eqref{eq:key-average-kld-4} follows from the law of total expectation after conditioning on the first chosen codebook $\{\bX^n(u,1)\}_{u\in[M_0]}$, and \eqref{eq:key-average-kld-5} follows from the Jensen inequality which implies that $\bbE[f(X)]\ge f(\bbE[X])$ for a convex function $f(\cdot)$ and a random variable $X$, \eqref{eq:key-average-kld-6} follows from \eqref{eq:def of q 1 10} and the independence of the chosen codebooks across keys, which imply $\bbE[ Q_{\bY_{\rmw}^n}^{(k)}(\by_{\rmw}^n)|\{\bX^n(u,1)\}_{u\in[M_0]} ] =\bbE[ Q_{\bY_{\rmw}^n}^{(k)}(\by_{\rmw}^n)]=Q_{\bY_{\rmw}^n| \bbo\{\scC\in\calA_n\}=1}(\by_{\rmw}^n)$ for any $k\in[2:L]$, and \eqref{eq:key-average-kld-7} follows from the fact that $\frac{L-1}{L}\le1$ and the monotonicity of the logarithm. We next bound the right hand side of \eqref{eq:key-average-kld-7}, beginning with separate evaluations of $Q_{\bY_\rmw^n}^{(1)}(\by_\rmw^n)$ and $Q_{\bY_\rmw^n|\bbo\{\scC\in\calA_n\}=1}(\by_\rmw^n)$. It follows from \eqref{eq:def k Q} that
\begin{align}
Q_{\bY_\rmw^n}^{(1)}(\by_\rmw^n)
&=\frac1{M_0}\sum_{w\in[M_0]}P_{\bY_\rmw^n|\bX^n}(\by_\rmw^n|\bX^n(w,1))\label{eq:Q(1)-1}\\*
&=\frac{Q_0^{(n)}(\by_\rmw^n)}{M_0}\sum_{w\in[M_0]}\exp\bigg(2\sum_{j\in[m]}\lambda_{\rmw,j}\Re\big((y_{\rmw,j}^n)^\rmH X_j^n(w,1)\big)-\sum_{j\in[m]}\lambda_{\rmw,j}^2\|{X_j^n(w,1)}\|^2\bigg)\label{eq:Q(1)-2}\\*
&\le\frac{Q_0^{(n)}(\by_\rmw^n)}{M_0}\sum_{w\in[M_0]}\exp\bigg(2\sum_{j\in[m]}\lambda_{\rmw,j}\|X_j^n(w,1)\|\cdot \|y_{\rmw,j}^n\|\bigg)\label{eq:Q(1)-3}\\*
&\le\frac{Q_0^{(n)}(\by_\rmw^n)}{M_0}\sum_{w\in[M_0]}\exp\bigg(2\sqrt{\sum_{j\in[m]}\|{y_{\rmw,j}^n}\|^2}\sqrt{\sum_{j\in[m]}\lambda_{\rmw,j}^2\|{X_j^n(w,1)}\|^2}\bigg)\label{eq:Q(1)-4}\\*
&\le Q_0^{(n)}(\by_\rmw^n)\exp\bigg(2\|{\by_\rmw^n}\|\sqrt{n\sum_{j\in[m]}\lambda_{\rmw,j}^2\Psi_j(n)}\bigg),\label{eq:Q(1)-6}
\end{align}
where \eqref{eq:Q(1)-2} follows from the fact that $P_{Y_{\rmw,j}^n|X_j^n}(y_{\rmw,j}^n|x_j^n)=\frac1{\pi^n}\exp(-\|y_{\rmw,j}^n-\lambda_{\rmw,j}x_j^n\|^2)$ for any $j\in[m]$ and the definition of $Q_0^{(n)}(\by_\rmw^n)$ in \eqref{eq:scheme silent output}, \eqref{eq:Q(1)-3} follows from the Cauchy--Schwarz inequality, which implies $|(y_{\rmw,j}^n)^\rmH X_j^n(w,1)|\le\|X_j^n(w,1)\|\cdot \|y_{\rmw,j}^n\|$, together with the fact that $\Re(z)\le |z|$ for any $z\in\bbC$ and the nonnegativity of the subtracted term, \eqref{eq:Q(1)-4} follows from the Cauchy--Schwarz inequality, which implies $(\sum_{j\in[m]}a_j b_j)^2\le(\sum_{j\in[m]}a_j^2)(\sum_{j\in[m]}b_j^2)$ for any real numbers, and \eqref{eq:Q(1)-6} follows by using $\|{X_j^n(w,1)}\|^2\le n\Psi_j(n)$ and $\sum_{j\in[m]}\|{y_{\rmw,j}^n}\|^2=\|{\by_\rmw^n}\|^2$, and noting that all $M_0$ summands in the resulting bound are identical.
It follows from \eqref{eq:def of q 1 10} that
\begin{align}
&Q_{\bY_\rmw^n|\bbo\{\scC\in\calA_n\}=1}(\by_\rmw^n)\nn\\*
&=\bbE_\scC\Bigg[\frac1{M_0}\sum_{w\in[M_0]}P_{\bY_\rmw^n|\bX^n}
(\by_\rmw^n|\bX^n(w,k))\Big|\scC\in\calA_n\Bigg]\label{eq:cal q=1 key -1}\\*
&=\frac{Q_0^{(n)}(\by_\rmw^n)}{M_0}\bbE_\scC\Bigg[\sum_{w\in[M_0]}\exp\bigg(2\sum_{j\in[m]}\lambda_{\rmw,j}\Re\big((y_{\rmw,j}^n)^\rmH X_j^n(w,k)\big)-\sum_{j\in[m]}\lambda_{\rmw,j}^2\|{X_j^n(w,k)}\|^2\bigg)\Big|\scC\in\calA_n\Bigg]\label{eq:cal q=1 key -2}\\*
&\ge\frac{Q_0^{(n)}(\by_\rmw^n)}{M_0}\bbE_\scC\Bigg[\sum_{w\in[M_0]}\exp\bigg(-2\sqrt{\sum_{j\in[m]}\|{y_{\rmw,j}^n}\|^2}\sqrt{\sum_{j\in[m]}\lambda_{\rmw,j}^2\|{X_j^n(w,k)}\|^2}-\sum_{j\in[m]}\lambda_{\rmw,j}^2\|{X_j^n(w,k)}\|^2\bigg)\Big|\scC\in\calA_n
\Bigg]\label{eq:cal q=1 key -3}\\*
&\ge Q_0^{(n)}(\by_\rmw^n)\exp\bigg(-2\|{\by_\rmw^n}\|\sqrt{n\sum_{j\in[m]}\lambda_{\rmw,j}^2\Psi_j(n)}-n\sum_{j\in[m]}\lambda_{\rmw,j}^2\Psi_j(n)\bigg),\label{eq:cal q=1 key -5}
\end{align}
where \eqref{eq:cal q=1 key -2} follows from the fact that $P_{Y_{\rmw,j}^n|X_j^n}(y_{\rmw,j}^n|x_j^n)=\frac1{\pi^n}\exp(-\|y_{\rmw,j}^n-\lambda_{\rmw,j}x_j^n\|^2)$ for any $j\in[m]$ and the definition of $Q_0^{(n)}(\by_\rmw^n)$ in \eqref{eq:scheme silent output}, \eqref{eq:cal q=1 key -3} follows from the fact that $\Re(z)\ge -|z|$ for any $z\in\bbC$ and the Cauchy--Schwarz inequality, \eqref{eq:cal q=1 key -5} follows by using $\|{X_j^n(w,k)}\|^2\le n\Psi_j(n)$ and $\sum_{j\in[m]}\|{y_{\rmw,j}^n}\|^2=\|{\by_\rmw^n}\|^2$, and noting that the summand in the resulting bound is independent of both $w$ and $\scC$. Substituting \eqref{eq:Q(1)-6} and \eqref{eq:cal q=1 key -5} into \eqref{eq:key-average-kld-7} leads to
\begin{align}
&\bbE\Big[\bbD\Big(\barQ_{\bY_\rmw^n}^{(L)}\|Q_{\bY_\rmw^n|\bbo\{\scC\in\calA_n\}=1}\Big)\Big]\nn\\*
&\le\bbE\Bigg[\int_{\calY_\rmw^{m\times n}}Q_{\bY_\rmw^n}^{(1)}(\by_\rmw^n)\log\bigg(1+\frac1L\exp\bigg(4\|{\by_\rmw^n}\|\sqrt{n\sum_{j\in[m]}\lambda_{\rmw,j}^2\Psi_j(n)}+n\sum_{j\in[m]}\lambda_{\rmw,j}^2\Psi_j(n)\bigg)\bigg)\rmd\by_\rmw^n\Bigg]
\label{eq:key-average-integral-upper}\\*
&\le\frac1L\cdot\bbE\Bigg[\int_{\calY_\rmw^{m\times n}}Q_{\bY_\rmw^n}^{(1)}(\by_\rmw^n)\exp\bigg({4\|{\by_\rmw^n}\|\sqrt{n\sum_{j\in[m]}\lambda_{\rmw,j}^2\Psi_j(n)}+n\sum_{j\in[m]}\lambda_{\rmw,j}^2\Psi_j(n)}\bigg)\rmd\by_\rmw^n\Bigg]
\label{eq:key-average-explicit-1}\\*
&\le\frac1{L\pi^{mn}}\int_{\bbC^{m\times n}}\exp\bigg({-\|{\by_\rmw^n}\|^2+6\|{\by_\rmw^n}\|\sqrt{n\sum_{j\in[m]}\lambda_{\rmw,j}^2\Psi_j(n)}+n\sum_{j\in[m]}\lambda_{\rmw,j}^2\Psi_j(n)}\bigg)\rmd\by_\rmw^n\label{eq:key-average-explicit-3}\\*
&\le\frac{2^{mn}}L\exp\bigg({19n\sum_{j\in[m]}\lambda_{\rmw,j}^2\Psi_j(n)}\bigg),\label{eq:key-average-explicit-5}
\end{align}
where \eqref{eq:key-average-explicit-1} follows from the fact that $\log(1+t)\le t$ for any $t\ge0$, \eqref{eq:key-average-explicit-3} follows from \eqref{eq:Q(1)-6} and the definition of $Q_0^{(n)}(\by_\rmw^n)$ in \eqref{eq:scheme silent output}, \eqref{eq:key-average-explicit-5} follows from the fact that $6ab\le \frac{a^2}{2}+18b^2$ for any $a,b\ge0$ and the Gaussian integral, which implies $\int_{\calY_\rmw^{m\times n}}\exp(-\frac12\|\by_\rmw^n\|^2)\rmd\by_\rmw^n=(2\pi)^{mn}$. For this fixed $n$, choose a finite $L\in\bbN$ satisfying
\begin{align}
L\ge n^2 2^{mn}\exp\bigg(19n\sum_{j\in[m]}\lambda_{\rmw,j}^2\Psi_j(n)\bigg).
\end{align}
Such a choice is permitted by the unrestricted shared key size and ensures that
\begin{align}
\bbE\Big[\bbD\Big(\barQ_{\bY_\rmw^n}^{(L)}\|Q_{\bY_\rmw^n|\bbo\{\scC\in\calA_n\}=1}\Big)\Big]\le n^{-2}.
\label{eq:key-average-approximation}
\end{align}
We henceforth fix such an $L$.

Recall that the expectation is over the independently generated chosen codebooks for all $k\in[L]$.
For the second term $\calE_3$ in \eqref{eq:key-average-gaussian-two}, it follows from \eqref{eq:key-average-output} that
\begin{align}
\bbE\Big[\barQ_{\bY_\rmw^n}^{(L)}(\by_\rmw^n)\Big]
&=\frac1L\sum_{k\in[L]}\bbE\Big[Q_{\bY_\rmw^n}^{(k)}(\by_\rmw^n)\Big]\label{eq:key-average-output-mean-1}\\*
&=\frac1L\sum_{k\in[L]}\bbE\Bigg[\frac1{M_0}\sum_{w\in[M_0]}P_{\bY_\rmw^n|\bX^n}(\by_\rmw^n|\bX^n(w,k))\Bigg]\label{eq:key-average-output-mean-2}\\*
&=Q_{\bY_\rmw^n|\bbo\{\scC\in\calA_n\}=1}(\by_\rmw^n),\label{eq:key-average-output-mean}
\end{align}
where \eqref{eq:key-average-output-mean-2} follows from \eqref{eq:def k Q}, and \eqref{eq:key-average-output-mean} follows from \eqref{eq:def of q 1 10}.
Consequently, we obtain
\begin{align}
\calE_3=\bbD\Big(Q_{\bY_\rmw^n|\bbo\{\scC\in\calA_n\}=1}\|Q_{\bY_\rmw^n}^{\rmG}\Big).
\label{eq:E 3 cal re}
\end{align}
Combining \eqref{eq:selection-final-bound-3}, \eqref{eq:key-average-gaussian-two}, \eqref{eq:key-average-approximation}, and \eqref{eq:E 3 cal re} yields
\begin{align}
\bbE\Big[\bbD\Big(\barQ_{\bY_\rmw^n}^{(L)}\|Q_{\bY_\rmw^n}^{\rmG}\Big)\Big]\le 3\sum_{j\in[m]}\lambda_{\rmw,j}^2\Psi_j(n)+2n^{-2}.
\label{eq:key-average-final-bound}
\end{align}
This establishes the desired KLD bound after key averaging and before codeword expurgation.

\subsubsection{Codeword Expurgation}

Recall from \eqref{eq:def m0 m} that $M_0=\ceil{\frac{nM}{n-1}}>M$ and that exactly $M$ candidates are retained for every key, and from \eqref{eq:scheme actual output} that $Q_1^{(n)}$ is Willie's actual output distribution after codeword expurgation, averaged uniformly over the $M$ messages and $L$ keys. We finally bound the effect of codeword expurgation on $\bbE[\bbD(Q_1^{(n)}\|Q_{\bY_\rmw^n}^{\rmG})]$. The expectation remains over the independently generated chosen codebooks, with expurgation determined by \eqref{eq:scheme eligibility}. For any $k\in[L]$, relabel the retained candidates by $[M]$ and the removed candidates by $\{M+1,\ldots,M_0\}$. Define the output density averaged uniformly over the removed candidates and keys by
\begin{align}
Q_{\bY_\rmw^n}^{\rmd}(\by_\rmw^n):=\frac1{L(M_0-M)}\sum_{k\in[L]}\sum_{w\in[M+1:M_0]}P_{\bY_\rmw^n|\bX^n}(\by_\rmw^n|\bX^n(w,k)).
\label{eq:deletion-output-density}
\end{align}
Introducing $\barQ_{\bY_\rmw^n}^{(L)}$ as an auxiliary output distribution and splitting the logarithm lead to
\begin{align}
&\bbE\Big[\bbD\Big(Q_1^{(n)}\|Q_{\bY_\rmw^n}^{\rmG}\Big)\Big]\nn\\*
&=\bbE\Big[\bbD\Big(Q_1^{(n)}\|\barQ_{\bY_\rmw^n}^{(L)}\Big)\Big]+\bbE\Bigg[\int_{\calY_\rmw^{m\times n}}Q_1^{(n)}(\by_\rmw^n)\log\frac{\barQ_{\bY_\rmw^n}^{(L)}(\by_\rmw^n)}{Q_{\bY_\rmw^n}^{\rmG}(\by_\rmw^n)}\rmd\by_\rmw^n\Bigg]\label{eq:deletion-kld-1}\\*
&=\bbE\Big[\bbD\Big(Q_1^{(n)}\|\barQ_{\bY_\rmw^n}^{(L)}\Big)\Big]+\frac{M_0}{M}\cdot\bbE\Big[\bbD\Big(\barQ_{\bY_\rmw^n}^{(L)}\|Q_{\bY_\rmw^n}^{\rmG}\Big)\Big]-\frac{M_0-M}{M}\cdot\bbE\Bigg[\int_{\calY_\rmw^{m\times n}}Q_{\bY_\rmw^n}^{\rmd}(\by_\rmw^n)\log\frac{\barQ_{\bY_\rmw^n}^{(L)}(\by_\rmw^n)}{Q_{\bY_\rmw^n}^{\rmG}(\by_\rmw^n)}\rmd\by_\rmw^n\Bigg]\label{eq:deletion-kld-2}\\*
&\le\frac{M_0}{M}\cdot\bbE\Big[\bbD\Big(\barQ_{\bY_\rmw^n}^{(L)}\|Q_{\bY_\rmw^n}^{\rmG}\Big)\Big]+\bbE\Big[\bbD\Big(Q_1^{(n)}\|\barQ_{\bY_\rmw^n}^{(L)}\Big)\Big]+\frac{M_0-M}{M}\cdot\bbE\Big[\bbD\Big(Q_{\bY_\rmw^n}^{\rmd}\|\barQ_{\bY_\rmw^n}^{(L)}\Big)\Big]\label{eq:deletion-kld-4}\\*
&\le\frac{M_0}{M}\cdot\bbE\Big[\bbD\Big(\barQ_{\bY_\rmw^n}^{(L)}\|Q_{\bY_\rmw^n}^{\rmG}\Big)\Big]-\log\frac M{M_0}-\frac{M_0-M}{M}\log\Big(1-\frac M{M_0}\Big),\label{eq:deletion-kld-5}
\end{align}
where \eqref{eq:deletion-kld-2} follows from \eqref{eq:scheme actual output}, \eqref{eq:key-average-output} and \eqref{eq:deletion-output-density}, which yield
\begin{align}
Q_1^{(n)}(\by_\rmw^n)=\frac{M_0}{M}\barQ_{\bY_\rmw^n}^{(L)}(\by_\rmw^n)-\frac{M_0-M}{M}Q_{\bY_\rmw^n}^{\rmd}(\by_\rmw^n),
\label{eq:Q1 two part mo}
\end{align}
\eqref{eq:deletion-kld-4} follows by splitting the logarithm in the integral term through $Q_{\bY_\rmw^n}^{\rmd}$ and using the nonnegativity of $\bbD(Q_{\bY_\rmw^n}^{\rmd}
\|Q_{\bY_\rmw^n}^{\rmG})$ to drop the subtracted term, and \eqref{eq:deletion-kld-5} follows from the definition of KLD, the bounds $Q_1^{(n)}(\by_\rmw^n)\le\frac{M_0}{M} \barQ_{\bY_\rmw^n}^{(L)}(\by_\rmw^n)$ and $\barQ_{\bY_\rmw^n}^{(L)}(\by_\rmw^n)\ge(1-\frac M{M_0})Q_{\bY_\rmw^n}^{\rmd}(\by_\rmw^n)$ implied by \eqref{eq:Q1 two part mo}, and the fact that $\int_{\calY_\rmw^{m\times n}}Q_1^{(n)}(\by_\rmw^n)\rmd\by_\rmw^n=\int_{\calY_\rmw^{m\times n}}Q_{\bY_\rmw^n}^{\rmd}(\by_\rmw^n)\rmd\by_\rmw^n=1$, which together yield $\bbD(Q_1^{(n)}\|\barQ_{\bY_\rmw^n}^{(L)})\le-\log\frac M{M_0}$ and $\bbD(Q_{\bY_\rmw^n}^{\rmd} \|\barQ_{\bY_\rmw^n}^{(L)})\le-\log(1-\frac M{M_0})$, respectively, for every realization of the chosen codebooks and hence also after taking expectations.

For sufficiently large $n$, substituting \eqref{eq:selection-deletion-fraction} in Lemma~\ref{lemma:codebook_selection} and \eqref{eq:key-average-final-bound} into \eqref{eq:deletion-kld-5} leads to
\begin{align}
\bbE\Big[\bbD\Big(Q_1^{(n)}\|Q_{\bY_\rmw^n}^{\rmG}\Big)\Big]
&\le\frac{n}{n-2}\bigg(3\sum_{j\in[m]}\lambda_{\rmw,j}^2\Psi_j(n)+2n^{-2}\bigg)-\log\Big(1-\frac2n\Big)-\frac{2}{n-2}\log\frac2n\label{eq:deletion-final-1}\\*
&\le\frac{n}{n-2}\bigg(3\sum_{j\in[m]}\lambda_{\rmw,j}^2\Psi_j(n)+2n^{-2}\bigg)+\frac{2}{n-2}\Big(1+\log\frac n2\Big)\label{eq:deletion-final-2}\\*
&\le6\sum_{j\in[m]}\lambda_{\rmw,j}^2\Psi_j(n)+\frac{8\log n}{n},\label{eq:deletion-final-bound}
\end{align}
where \eqref{eq:deletion-final-2} follows from the fact that $-\log(1-t)\le \frac{t}{1-t}$ for any $t\in[0,1)$, and \eqref{eq:deletion-final-bound} follows from the inequalities $2(1+\log\frac{n}{2})\le3\log n$, $\frac{n}{n-2}\le2$ and $2n^{-2}\le\frac{\log n}{n}$, all of which hold for $n\ge4$.
This establishes the required KLD bound for the actual output after codeword expurgation, and completes the proof of \eqref{eq:awgn_ach_actual_G_transfer}.

\subsection{Proof of Lemma \ref{lemma:awgn_ach_reliability}}
\label{appendix:awgn_ach_reliability}
In this proof, we analyze the reliability part for the achievability.
Recall that $\{\lambda_{\rmb,j}\}_{j\in[m]}$ are singular values of $\bH_\rmb$ and $Z_{\rmb,j}^n\sim\calC\calN(\mathbf{0},\bI_n)$ is independent noise vector.
From Section \ref{sec:2.1 channel model}, the MIMO AWGN channel \eqref{equ_model_awgn_yb} can be transformed into the set of $m$ parallel AWGN sub-channels such that for any $j\in[m]$,
\begin{align}\label{eq_Y_jach}
Y^n_{\rmb,j}=\lambda_{\rmb,j} X^n_j+Z^n_{\rmb,j},
\end{align}
by performing a GSVD.
The proof consists of the following three steps: \emph{1)} recall the coding scheme and give the non-asymptotic bound; \emph{2)} find a decoding threshold to control the error probability; \emph{3)} derive the second-order asymptotics.

\subsubsection{Non-Asymptotic Bound}
\label{appendix:subsubI.1}
Recall that $M$ is the number of messages retained by the coding scheme in Section~\ref{subsec:4.1}. Fix any message $w\in[M]$. Recall from Section \ref{subsec:4.1} that $\bx^n(w,k)=\{x_j^n(w,k)\}_{j\in[m]}$ is the retained codeword in the effective GSVD input coordinates for any message $w\in[M]$ and key $k\in[L]$.
Recall that $\mu=1-\frac{1}{n}$ is a parameter to constrain the power of codewords, and $\bPsi(n)=(\Psi_1(n),\ldots,\Psi_m(n))$ is a vector of decreasing power functions, where $\{\Psi_j(n)\}_{j\in[m]} = \Theta(\frac{1}{\sqrt{n}})$.
For any $j\in[m]$, define two sets
\begin{align}
\calF^n_j&:= \big\{x^n_j\in\calX^n:\|x^n_j\|^2\leq n\Psi_j(n)\big\},\\*
\bar{\calF}^n_j&:=\big\{x^n_j\in\calX^n:\mu^2\cdot n\Psi_j(n)\leq \|x^n_j\|^2\leq n\Psi_j(n)\big\}\subseteq \calF^n_j.
\end{align}
Let $\bar{\calF}^{m\times n}:=\prod_{j\in[m]}\bar{\calF}^n_j$, and $\bx^n(w,k)\in\bar{\calF}^{m\times n}$ for any $w\in[M]$ and $k\in[L]$.
Let $P_{\bY_\rmb^n|\bX^n}\in\calP(\calY_\rmb^{m\times n}|\calX^{m\times n})$ and $P_{\bY_\rmb^n|\bX^n=\bx^n(w,k)}=\prod_{j\in[m]}P_{Y_{\rmb,j}^n| X_j^n=x_j^n(w,k)}$, where $P_{Y_{\rmb,j}^n|X_j^n=x_j^n(w,k)}=\calC\calN(\lambda_{\rmb,j} x_j^n(w,k),\bI_n)$.
Let $\tilP_{\bY_\rmb^n}\in\calP(\calY_\rmb^{m\times n})$ be an auxiliary output distribution.
The decoding is through a sequential threshold test. For each $\bx^n(w,k)$, there is an associated threshold $\gamma_\mu^{(n)}(w,k)\in\bbR_+$, and the decoder computes the information density $i(\bx^n(w,k);\by_\rmb^n)=\log\frac{\rmd P_{\bY_\rmb^n|\bX^n=\bx^n(w,k)}}{\rmd \tilP_{\bY_\rmb^n}}(\by_\rmb^n)$ for the received channel output $\by_\rmb^n$ and selects the first message that satisfies $i(\bx^n(w,k);\by_\rmb^n)>\log\gamma_\mu^{(n)}(w,k)$.

It follows from \eqref{eq:reliability maximal error} that
\begin{align}
\rmP_\rme^{(n)}
&=\max_{w\in[M]}\max_{k\in[L]}~\Pr\big\{\barW\ne W|W=w,K=k\big\}\label{eq:rel_error}\\*
&\leq\max_{w\in[M]}\max_{k\in[L]}\Big\{\Pr\big\{i(\bx^n(w,k);\bY_\rmb^n)\leq\log\gamma_\mu^{(n)}(w,k)|W=w,K=k\big\} \nn\\*
&\qquad+\sum_{u\in[M],u\ne w}\Pr\big\{i(\bx^n(u,k);\bY_\rmb^n)>\log\gamma_\mu^{(n)}(u,k)|W=w,K=k\big\}\Big\}\label{eq:rel_union}\\*
&\leq\max_{w\in[M]}\max_{k\in[L]}~\Pr\big\{i(\bx^n(w,k);\bY_\rmb^n)\leq\log\gamma_\mu^{(n)}(w,k)|W=w,K=k\big\}+n^{-\frac{1}{2}},
\label{eq:rel_pointwise}
\end{align}
where \eqref{eq:rel_union} follows from the sequential threshold decoder and the union bound, since decoding is correct whenever the transmitted codeword passes the threshold and every other retained codeword fails it, and \eqref{eq:rel_pointwise} follows from the codeword expurgation rule defined in \eqref{eq:scheme eligibility} and the fact that $M_0=\lceil\frac{nM}{n-1}\rceil$.
All probabilities are for the fixed expurgated codebook and taken only over Bob's channel noise.

We shall bound the right hand side of \eqref{eq:rel_pointwise} in the next subsection to ensure that the reliability constraint is satisfied. Before doing so, we first derive an explicit expression for the information density $i(\cdot;\cdot)$ in \eqref{eq:rel_pointwise}.
Fix any $w\in[M]$ and $k\in[L]$.
For any $j\in[m]$, fix a power level $R_j^{(n)}(w,k)\in[\mu^2\Psi_j(n),\Psi_j(n)]$. It follows from \cite[Eqs. (199)--(202)]{polyanskiy_channel_2010} that the conditional distribution of $i(\bx^n(w,k);\bY_\rmb^n)$ given $(W,K)=(w,k)$ depends only through the norm. Consequently, we choose $\bx^n(w,k)=\bx^n_1(w,k):=(x^n_{1,1}(w,k),\ldots,x^n_{1,m}(w,k))^\rmT$, where $x^n_{1,j}(w,k):=(\sqrt{R_j^{(n)}(w,k)},\ldots,\sqrt{R_j^{(n)}(w,k)})$ for $j\in[m]$.
Consistent with \cite[Theorem 67]{polyanskiy_channel_2010} and \cite[Theorem 6]{yu_finite_2021}, the role of $\bx^n_1$ is only to evaluate the information density for a fixed norm, so that the derived bound applies to codewords generated from the truncated Gaussian distribution.
Furthermore, we choose the auxiliary output distribution $\tilP_{\bY_\rmb^n}=\prod_{j\in[m]}\tilP_{Y^n_{\rmb,j}}$, where $\tilP_{Y^n_{\rmb,j}}=\mathcal{CN}(\mathbf{0},(1+\lambda_{\rmb,j}^2 \mu \Psi_j(n))\mathbf{I}_n)$. Let $Z_{\rmb,ij}$ be the $(i,j)$-th entry of $\bZ_\rmb^n$.
Let $H_\mu^{(n)}(w,k)$ be the information density $i(\bx_1^n(w,k);\bY_\rmb^n)$ under $P_{\bY_\rmb^n|\bX^n=\bx_1^n(w,k)}$, it follows that
\begin{align}
&H_\mu^{(n)}(w,k)\nn\\*
&=\log\frac{\rmd P_{\bY_\rmb^n\mid \bX^n=\bx_1^n(w,k)}}{\rmd \tilP_{\bY_\rmb^n}}(\bY_\rmb^n)\label{eq:i 1}\\*
&=\sum_{j\in[m]}\log\frac{\rmd P_{Y_{\rmb,j}^n\mid X^n_j=x_{1,j}^n(w,k)}}{\rmd \tilP_{Y_{\rmb,j}^n}}(Y_{\rmb,j}^n)\label{eq:i bu}\\*
&=\sum_{j\in[m]}\bigg(n\log (1+\lambda_{\rmb,j}^2\mu\Psi_j(n)) + \frac{(Y_{\rmb,j}^n)^\rmH Y_{\rmb,j}^n}{1+\lambda_{\rmb,j}^2\mu\Psi_j(n)}-(Y_{\rmb,j}^n-\lambda_{\rmb,j} x_{1,j}^n(w,k))^\rmH (Y_{\rmb,j}^n-\lambda_{\rmb,j} x_{1,j}^n(w,k))\bigg)\label{eq:i 3}\\*
&=\sum_{j\in[m]}\bigg(n\log (1+\lambda_{\rmb,j}^2\mu\Psi_j(n))
+\sum_{i\in[n]}\bigg( \frac{\big(\lambda_{\rmb,j}\sqrt{R_j^{(n)}(w,k)}+Z_{\rmb,ij}\big)^\rmH \big(\lambda_{\rmb,j}\sqrt{R_j^{(n)}(w,k)}+Z_{\rmb,ij}\big)}{1+\lambda_{\rmb,j}^2\mu\Psi_j(n)}-Z_{\rmb,ij}^\rmH Z_{\rmb,ij} \bigg)\bigg) \label{eq:H mu1}\\*
&=\sum_{j\in[m]}\bigg(n\log (1+\lambda_{\rmb,j}^2\mu\Psi_j(n))+\frac{n\lambda_{\rmb,j}^2 R_j^{(n)}(w,k) }{1+\lambda_{\rmb,j}^2\mu\Psi_j(n)}+ \frac{1}{1+\lambda_{\rmb,j}^2\mu\Psi_j(n)}\sum_{i\in[n]}\Big( 2\lambda_{\rmb,j}\sqrt{R_j^{(n)}(w,k)}\cdot\Re(Z_{\rmb,ij})\nn \\*
&\qquad\qquad- \lambda_{\rmb,j}^2\mu\Psi_j(n) Z_{\rmb,ij}^\rmH Z_{\rmb,ij} \Big)\bigg) ,\label{eq:H mu3}
\end{align}
where \eqref{eq:i 1} follows from the definition of information density, \eqref{eq:i bu} follows from the fact that $\tilP_{\bY_\rmb^n}=\prod_{j\in[m]}\tilP_{Y^n_{\rmb,j}}$ and $P_{\bY_\rmb^n|\bX^n=\bx^n_1(w,k)}=\prod_{j\in[m]}P_{Y_{\rmb,j}^n| X_j^n=x_{1,j}^n(w,k)}$, \eqref{eq:i 3} follows from the fact that $P_{Y_{\rmb,j}^n| X_j^n=x_{1,j}^n(w,k)}=\calC\calN(\lambda_{\rmb,j} x_{1,j}^n(w,k),\bI_n)$ and $\tilP_{Y_{\rmb,j}^n}=\calC\calN(\mathbf{0},(1+\lambda_{\rmb,j}^2 \mu \Psi_j(n))\mathbf{I}_n)$, and \eqref{eq:H mu1} follows from the fact that $Y^n_{\rmb,j} = \lambda_{\rmb,j} x^n_{1,j}(w,k) + Z_{\rmb,j}^n$ with $x^n_{1,j}(w,k)=(\sqrt{R_j^{(n)}(w,k)},\ldots,\sqrt{R_j^{(n)}(w,k)})$ and $Z^n_{\rmb,j}$ is generated i.i.d. from $\calC\calN(0,\bI_n)$ for $j\in[m]$.
Let $C_{\mu,j}(\Psi_j(n)):=\log (1+\lambda_{\rmb,j}^2\mu\Psi_j(n))$ and
\begin{align}
\label{eq:def Si}
S_{ij}^{(n)}(w,k):=\frac{1}{1+\lambda_{\rmb,j}^2\mu\Psi_j(n)}\Big( \lambda_{\rmb,j}^2\mu\Psi_j(n) Z_{\rmb,ij}^\rmH Z_{\rmb,ij} -2\lambda_{\rmb,j}\sqrt{R_j^{(n)}(w,k)}\cdot\Re(Z_{\rmb,ij}) \Big).
\end{align}
It follows from \eqref{eq:H mu3} that
\begin{align}
\label{eq:H Si}
H_\mu^{(n)}(w,k)=\sum_{j\in[m]}\bigg(nC_{\mu,j}(\Psi_j(n))+\frac{n\lambda_{\rmb,j}^2 R_j^{(n)}(w,k) }{1+\lambda_{\rmb,j}^2\mu\Psi_j(n)}-\sum_{i\in[n]}S_{ij}^{(n)}(w,k)\bigg).
\end{align}

\subsubsection{Verification of the Reliability Constraint}
Fix any $w\in[M]$ and $k\in[L]$.
To apply the Berry--Esseen theorem \cite[Theorem 44]{polyanskiy_channel_2010} and analyze second-order asymptotics, define
\begin{align}
V_\mu^{(n)}(w,k)&:=\frac1n\var\big(i(\bx_1^n(w,k);\bY_\rmb^n)\big),\label{eq:def V ach}\\*
T_\mu^{(n)}(w,k)
&:=\bbE\Bigg[
\bigg|\sum_{j\in[m]}
\Big(S_{ij}^{(n)}(w,k)
-\bbE[S_{ij}^{(n)}(w,k)]\Big)
\bigg|^3\Bigg]\label{eq:def T ach}\\*
B_\mu^{(n)}(w,k)&:=\frac{6T_\mu^{(n)}(w,k)}{V_\mu^{(n)}(w,k)^\frac{3}{2}},\label{eq:def B ach}
\end{align}
respectively.
It follows from \eqref{eq:def Si} that $\bbE\big[S_{ij}^{(n)}(w,k) \big]=\frac{\lambda_{\rmb,j}^2\mu\Psi_j(n)}{1+\lambda_{\rmb,j}^2\mu\Psi_j(n)}$ and
\begin{align}
\bbE\big[ \big(S_{ij}^{(n)}(w,k)\big)^2\big]
&=\Big(\frac{1}{1+\lambda_{\rmb,j}^2\mu\Psi_j(n)}\Big)^2
\cdot\bbE\bigg[ \Big( \lambda_{\rmb,j}^2\mu\Psi_j(n) Z_{\rmb,ij}^\rmH Z_{\rmb,ij} -2\lambda_{\rmb,j}\sqrt{R_j^{(n)}(w,k)}\cdot\Re(Z_{\rmb,ij}) \Big)^2 \bigg]\label{eq:s2 1}\\*
&=\Big(\frac{1}{1+\lambda_{\rmb,j}^2\mu\Psi_j(n)}\Big)^2
\cdot\bbE\bigg[ \big(\lambda_{\rmb,j}^2\mu\Psi_j(n)\big)^2|Z_{\rmb,ij}|^4 - 4 \lambda_{\rmb,j}^3\mu\Psi_j(n)\sqrt{R_j^{(n)}(w,k)} |Z_{\rmb,ij}|^2 \cdot \Re(Z_{\rmb,ij}) \nn\\*
&\qquad\qquad+ 4\lambda_{\rmb,j}^2 R_j^{(n)}(w,k)\cdot \Re^2(Z_{\rmb,ij}) \bigg]   \label{eq:s2 2} \\*
&= \Big(\frac{1}{1+\lambda_{\rmb,j}^2\mu\Psi_j(n)}\Big)^2
\cdot\Big(2 \big(\lambda_{\rmb,j}^2\mu\Psi_j(n)\big)^2+2\lambda_{\rmb,j}^2 R_j^{(n)}(w,k) \Big),\label{eq:s2 3}
\end{align}
where \eqref{eq:s2 3} follows from $\bbE[|Z_{\rmb,ij}|^4] = 2$, $\bbE[|Z_{\rmb,ij}|^2\cdot\Re(Z_{\rmb,ij})] = 0$ and $\bbE[\Re^2(Z_{\rmb,ij})] = \frac{1}{2}$.
Then, we have
\begin{align}
V_\mu^{(n)}(w,k)&=\sum_{j\in[m]}\var\big(S_{ij}^{(n)}(w,k)\big)\\*
&=\sum_{j\in[m]}\Big(\bbE\big[\big(S_{ij}^{(n)}(w,k)\big)^2\big]-\bbE\big[S_{ij}^{(n)}(w,k)\big]^2\Big)\\*
&=\sum_{j\in[m]}\Big(\frac{1}{1+\lambda_{\rmb,j}^2\mu\Psi_j(n)}\Big)^2\cdot\Big( \big( \lambda_{\rmb,j}^2\mu\Psi_j(n)\big)^2+2\lambda_{\rmb,j}^2 R_j^{(n)}(w,k) \Big).\label{eq:V mu}
\end{align}
To apply the Berry--Esseen theorem, we need to bound $T_\mu^{(n)}(w,k)$. Let $\hatS_{ij}^{(n)}(w,k):=S_{ij}^{(n)}(w,k)-\bbE\big[S_{ij}^{(n)}(w,k)\big]$.
Calculating \eqref{eq:def T ach} leads to
\begin{align}
\big|\hatS_{ij}^{(n)}(w,k)\big|^3
&=\Big( \frac{1}{1+\lambda_{\rmb,j}^2\mu\Psi_j(n)} \Big)^3\cdot
\Big| \lambda_{\rmb,j}^2\mu\Psi_j(n) Z_{\rmb,ij}^\rmH Z_{\rmb,ij} -2\lambda_{\rmb,j}\sqrt{R_j^{(n)}(w,k)}\cdot\Re(Z_{\rmb,ij}) -\lambda_{\rmb,j}^2\mu\Psi_j(n) \Big|^3\\*
&\leq \Big( \frac{1}{1+\lambda_{\rmb,j}^2\mu\Psi_j(n)} \Big)^3\cdot
\Big( \lambda_{\rmb,j}^2\mu\Psi_j(n) |Z_{\rmb,ij}|^2 +2\lambda_{\rmb,j}\sqrt{R_j^{(n)}(w,k)}\cdot|\Re(Z_{\rmb,ij})| +\lambda_{\rmb,j}^2\mu\Psi_j(n) \Big)^3\label{eq:s 3 2}\\*
&= \Big( \frac{1}{1+\lambda_{\rmb,j}^2\mu\Psi_j(n)} \Big)^3\cdot
\Big( \big( \lambda_{\rmb,j}^2\mu\Psi_j(n) \big)^3 |Z_{\rmb,ij}|^6 + 8\lambda_{\rmb,j}^3R_j^{(n)}(w,k)^\frac{3}{2}\cdot|\Re(Z_{\rmb,ij})|^3 + \big( \lambda_{\rmb,j}^2\mu\Psi_j(n) \big)^3\nn\\*
& \quad + 6\lambda_{\rmb,j}^5\big( \mu\Psi_j(n) \big)^2\sqrt{R_j^{(n)}(w,k)} |Z_{\rmb,ij}|^4\cdot |\Re(Z_{\rmb,ij})| + 3\big(\lambda_{\rmb,j}^2\mu\Psi_j(n)\big)^3 |Z_{\rmb,ij}|^4 \nn\\*
& \quad + 12\lambda_{\rmb,j}^4\mu\Psi_j(n)R_j^{(n)}(w,k)|Z_{\rmb,ij}|^2\cdot\Re^2(Z_{\rmb,ij}) + 12\lambda_{\rmb,j}^4\mu\Psi_j(n)R_j^{(n)}(w,k)\Re^2(Z_{\rmb,ij})\nn\\*
& \quad + 3\big(\lambda_{\rmb,j}^2\mu\Psi_j(n)\big)^3 |Z_{\rmb,ij}|^2 + 6\lambda_{\rmb,j}^5\big( \mu\Psi_j(n) \big)^2\sqrt{R_j^{(n)}(w,k)}\cdot |\Re(Z_{\rmb,ij})| \nn\\*
& \quad + 12\lambda_{\rmb,j}^5\big( \mu\Psi_j(n) \big)^2\sqrt{R_j^{(n)}(w,k)}|Z_{\rmb,ij}|^2\cdot |\Re(Z_{\rmb,ij})| \Big),\label{eq:s 3 3}
\end{align}
where \eqref{eq:s 3 2} follows from the triangle inequality and ensures that each term is nonnegative, and \eqref{eq:s 3 3} follows from expanding the cubic term.
Define the following nonnegative constants:
\begin{align}
C_1&:=8\bbE\big[|\Re(Z_{\rmb,ij})|^3\big],\label{eq:def c1}\\*
C_2&:=12\bbE\big[|Z_{\rmb,ij}|^2\cdot\Re^2(Z_{\rmb,ij})\big] + 12\bbE\big[\Re^2(Z_{\rmb,ij})\big],\\*
C_3&:=6\bbE\big[|Z_{\rmb,ij}|^4 \cdot |\Re(Z_{\rmb,ij})|\big] + 6\bbE\big[|\Re(Z_{\rmb,ij})|\big] + 12\bbE\big[|Z_{\rmb,ij}|^2\cdot |\Re(Z_{\rmb,ij})|\big],\\*
C_4&:=\bbE\big[|Z_{\rmb,ij}|^6\big] + 1 + 3\bbE\big[|Z_{\rmb,ij}|^4 \big] + 3\bbE\big[|Z_{\rmb,ij}|^2\big].\label{eq:def c4}
\end{align}
For any $j\in[m]$, as $\Psi_j(n)=\Theta(\frac{1}{\sqrt{n}})$ and $R_j^{(n)}(w,k)\in[\mu^2\Psi_j(n),\Psi_j(n)]$, it follows that
\begin{align}
&T_\mu^{(n)}(w,k) \nn\\*
&\le \bigg( \sum_{j\in[m]}\Big(\bbE\big[\big|\hatS_{ij}^{(n)}(w,k)\big|^3\big]\Big)^\frac{1}{3} \bigg)^3 \label{eq:Minkowsaki}\\*
&\leq\bigg( \sum_{j\in[m]}\frac{\Big( C_1 \lambda_{\rmb,j}^3R_j^{(n)}(w,k)^\frac{3}{2} + C_2 \lambda_{\rmb,j}^4\mu\Psi_j(n)R_j^{(n)}(w,k) + C_3 \lambda_{\rmb,j}^5\big(\mu\Psi_j(n)\big)^2\sqrt{R_j^{(n)}(w,k)} + C_4 \lambda_{\rmb,j}^6\big(\mu\Psi_j(n)\big)^3 \Big)^\frac{1}{3}}{1+\lambda_{\rmb,j}^2\mu\Psi_j(n)}
\bigg)^3\label{eq:T 2}\\*
&=\Theta(n^{-\frac{3}{4}}),\label{eq:T order}
\end{align}
where \eqref{eq:Minkowsaki} follows from the Minkowski inequality which implies that $(\bbE[|a+b|^p]^\frac{1}{p})\le (\bbE[|a|^p]^\frac{1}{p})+(\bbE[|b|^p]^\frac{1}{p})$ for $a,b>0$ and $p\in[1,\infty)$, \eqref{eq:T 2} follows from the expectation of \eqref{eq:s 3 3}, and \eqref{eq:T order} follows from the fact that the numerator is dominated by $C_1\lambda_{\rmb,j}^3 R_j^{(n)}(w,k)^\frac{3}{2}=\Theta(n^{-\frac{3}{4}})$, which implies that the finite summation term is $\Theta(n^{-\frac{3}{4}})$.
As $\Psi_j(n)=\Theta(\frac{1}{\sqrt{n}})$ and $R_j^{(n)}(w,k)\in[\mu^2\Psi_j(n),\Psi_j(n)]$ for $j\in[m]$, it follows from \eqref{eq:V mu} that $V_\mu^{(n)}(w,k)=\Theta(n^{-\frac{1}{2}})$. Substituting $V_\mu^{(n)}(w,k)$ and $T_\mu^{(n)}(w,k)$ into \eqref{eq:def B ach} leads that $B_\mu^{(n)}(w,k)=\Theta(1)$.
Thus, $\frac{B_\mu^{(n)}(w,k)}{\sqrt{n}}$ tends to $0$ as $n\rightarrow\infty$.
Now define $\alpha_\mu(n):=1-\varepsilon+\frac{2B_\mu^{(n)}(w,k)}{\sqrt{n}}$ and $\zeta_\mu(n):=-\sqrt{nV_\mu^{(n)}(w,k)}Q^{-1}(\alpha_\mu(n))$.
For any $w\in[M]$ and $k\in[L]$, we choose
\begin{align}
\label{eq:gamma}
\log \gamma_\mu^{(n)}(w,k)
&=n\sum_{j\in[m]}C_{\mu,j}(\Psi_j(n))+\sum_{j\in[m]}\frac{n\lambda_{\rmb,j}^2 \big(R_j^{(n)}(w,k)-\mu\Psi_j(n)\big)}{1+\lambda_{\rmb,j}^2\mu\Psi_j(n)}  + \sqrt{nV_\mu^{(n)}(w,k)}Q^{-1}(\alpha_\mu(n)).
\end{align}
It follows from the Berry--Esseen theorem \cite[Theorem 44]{polyanskiy_channel_2010} that
\begin{align}
\bigg|\Pr_{P_{\bY_\rmb^n|\bX^n=\bx_1^n(w,k)}}\big\{i(\bx_1^n(w,k);\bY_\rmb^n)\geq\log\gamma_\mu^{(n)}(w,k)\big\}-\alpha_\mu(n)\bigg|
&=\bigg|\Pr\bigg\{\sum_{i\in[n]}\sum_{j\in[m]}\hatS_{ij}^{(n)}(w,k)\leq\zeta_\mu(n)\bigg\}-\alpha_\mu(n)\bigg| \\*
&\leq\frac{B_\mu^{(n)}(w,k)}{\sqrt{n}}.\label{eq:be thm result -2}
\end{align}
It follows from \eqref{eq:rel_pointwise} that
\begin{align}
\rmP_\rme^{(n)}
&\le\max_{w\in[M]}\max_{k\in[L]}\bigg\{1-\Pr_{P_{\bY_\rmb^n|\bX^n=\bx_1^n(w,k)}}\big\{i(\bx_1^n(w,k);\bY_\rmb^n)\geq\log\gamma_\mu^{(n)}(w,k)\big\}\bigg\}+n^{-\frac{1}{2}}\label{eq:pe last -1}\\*
&\leq\max_{w\in[M]}\max_{k\in[L]}\bigg\{\veps-\frac{B_\mu^{(n)}(w,k)}{\sqrt{n}}\bigg\}+n^{-\frac{1}{2}}\label{eq:pe last -2}\\*
&=\max_{w\in[M]}\max_{k\in[L]}\bigg\{\veps-\frac{B_\mu^{(n)}(w,k)-1}{\sqrt{n}}\bigg\}\label{eq:pe last -3}\\*
&\leq\veps,\label{eq:pe last -4}
\end{align}
where \eqref{eq:pe last -1} follows from the fact that the distribution of the information density depends on the codeword only through its norms \cite[Eqs. (199)--(202)]{polyanskiy_channel_2010} and the continuity of this distribution, which implies $\Pr\{i(\bx_1^n(w,k);\bY_\rmb^n)=\log\gamma_\mu^{(n)}(w,k)\}=0$, \eqref{eq:pe last -2} follows from \eqref{eq:be thm result -2}, and \eqref{eq:pe last -4} follows from the fact that
\begin{align}
B_\mu^{(n)}(w,k)
&\geq\frac{6\Big(\bbE\Big[\Big|\sum_{j\in[m]}\hatS_{ij}^{(n)}(w,k)\Big|^2\Big]\Big)^{\frac32}}{V_\mu^{(n)}(w,k)^{\frac32}}\label{eq:b jensen -1}\\*
&=6,\label{eq:b jensen -2}
\end{align}
where \eqref{eq:b jensen -1} follows from \eqref{eq:def T ach} and \eqref{eq:def B ach} and the Jensen inequality which implies that $\bbE[f(X)]\ge f(\bbE[X])$ for a convex function $f(\cdot)$ and a random variable $X$, and \eqref{eq:b jensen -2} follows from the independence and zero means of $\{\hatS_{ij}^{(n)}(w,k)\}_{j\in[m]}$ and the definition of $V_\mu^{(n)}(w,k)$ in \eqref{eq:def V ach}, and therefore dropping the nonnegative subtracted term $\frac{B_\mu^{(n)}(w,k)-1}{\sqrt{n}}$ gives the upper bound $\veps$, which does not depend on $w$ or $k$.
Consequently, with the above decoding thresholds chosen in \eqref{eq:gamma}, the coding scheme in Section~\ref{subsec:4.1} satisfies $\rmP_\rme^{(n)}\leq\veps$ provided that \eqref{eq:selection-threshold} holds.
We next choose $M_0$ to ensure \eqref{eq:selection-threshold} and derive the resulting second-order lower bound on $\log M$.

\subsubsection{Second-Order Asymptotics}
Recall that $M_0$ is the number of candidates in each chosen codebook, and $M=\lfloor(1-\frac{1}{n})M_0\rfloor$ is the number of retained messages.
Recall that $\mu=1-\frac{1}{n}$, $\Psi_j(n)=\Theta(\frac{1}{\sqrt{n}})$ for any $j\in[m]$, and $\hatC_\mu(\bPsi(n))$ and $\hatV_\mu(\bPsi(n))$ are defined in \eqref{eq:ach C} and \eqref{eq4:V lemma3}, respectively.
For any sufficiently large $n$, choose the largest integer $M\ge n-1$ such that
\begin{align}
M_0&=\bigg\lceil\frac{nM}{n-1}\bigg\rceil\leq\bigg\lfloor\Big(\prod_{j\in[m]}\Delta_j^{(n)}\Big)n^{-\frac{13}{2}}\exp\Big(n\hatC_\mu(\bPsi(n))-\sqrt{n\hatV_\mu(\bPsi(n))}Q^{-1}(\veps)-1\Big)\bigg\rfloor.
\label{eq:rel_candidate_count}
\end{align}
By the maximality of $M$, the selected $M_0$ differs from the right hand side of \eqref{eq:rel_candidate_count} by at most one.
We first verify that this choice satisfies the threshold condition \eqref{eq:selection-threshold} uniformly over all candidates and keys.
For any $w\in[M]$, $k\in[L]$ and sufficiently large $n$, it follows from \eqref{eq:gamma} that
\begin{align}
\log\gamma_\mu^{(n)}(w,k)
&=n\hatC_\mu(\bPsi(n))+\sqrt{nV_\mu^{(n)}(w,k)}Q^{-1}\bigg(1-\veps+\frac{2B_\mu^{(n)}(w,k)}{\sqrt n}\bigg)+O(n^{-\frac{1}{2}})\label{eq:gamma verify -1}\\*
&=n\hatC_\mu(\bPsi(n))+\Big(\sqrt{n\hatV_\mu(\bPsi(n))}+O(n^{-\frac{3}{4}})\Big)\Big(-Q^{-1}(\veps)+O(n^{-\frac{1}{2}})\Big)+O(n^{-\frac{1}{2}})\label{eq:gamma verify -2}\\*
&\geq n\hatC_\mu(\bPsi(n))-\sqrt{n\hatV_\mu(\bPsi(n))}Q^{-1}(\veps)-1,\label{eq:gamma verify -4}
\end{align}
where \eqref{eq:gamma verify -1} follows from \eqref{eq:ach C} and the fact that $\mu=1-\frac{1}{n}$, $\Psi_j(n)=\Theta(\frac{1}{\sqrt{n}})$ and $|R_j^{(n)}(w,k)-\mu\Psi_j(n)|\leq(1-\mu)\Psi_j(n)=O(n^{-\frac{3}{2}})$, \eqref{eq:gamma verify -2} follows from the Taylor series expansion of $Q^{-1}(\alpha_\mu(n))$ around $(1-\varepsilon)$ (cf. \cite[Eqs. (51)--(53)]{chen2020lossless} and \cite[Eqs. (2.31)--(2.34)]{zhou2026lowlatency}) together with $B_\mu^{(n)}(w,k)=\Theta(1)$ verified before, and the fact that
\begin{align}
\sqrt{nV_\mu^{(n)}(w,k)}
&=\bigg(n\hatV_\mu(\bPsi(n))+2n\sum_{j\in[m]}\frac{\lambda_{\rmb,j}^2\big(R_j^{(n)}(w,k)-\Psi_j(n)\big)}{(1+\lambda_{\rmb,j}^2\mu\Psi_j(n))^2}\bigg)^{\frac{1}{2}}\label{eq:nhatv extra -1}\\*
&=\sqrt{n\hatV_\mu(\bPsi(n))}+O(n^{-\frac{3}{4}}),\label{eq:nhatv extra -2}
\end{align}
where \eqref{eq:nhatv extra -1} follows from \eqref{eq4:V lemma3} and \eqref{eq:V mu}, and \eqref{eq:nhatv extra -2} follows from the fact that $|R_j^{(n)}(w,k)-\Psi_j(n)|\leq(1-\mu^2)\Psi_j(n)=O(n^{-\frac{3}{2}})$, $\hatV_\mu(\bPsi(n))=\Theta(n^{-\frac{1}{2}})$ and the Taylor series expansion of $(1+x)^{\frac{1}{2}}$ around $x=0$ which implies $(1+x)^{\frac{1}{2}}=1+\frac{x}{2}+o(x)$, and \eqref{eq:gamma verify -4} follows from the fact that the total remainder is $O(n^{-\frac{1}{4}})$ and hence at least $-1$ for all sufficiently large $n$, uniformly over all $R_j^{(n)}(w,k)\in[\mu^2\Psi_j(n),\Psi_j(n)]$.
For each candidate $w\in[M_0]$ and key $k\in[L]$, we use the same definitions and threshold rule \eqref{eq:gamma}. Since each candidate codeword belongs to $\bar{\calF}^{m\times n}$, the same uniform bound \eqref{eq:gamma verify -4} holds for every candidate. The retained codewords inherit these thresholds upon relabeling.
For any $w\in[M_0]$ and $k\in[L]$, combining \eqref{eq:rel_candidate_count} and \eqref{eq:gamma verify -4} yields
\begin{align}
\log\gamma_\mu^{(n)}(w,k)\geq\log M_0
+\sum_{j\in[m]}\log\frac{1}{\Delta_j^{(n)}}
+\frac{13}{2}\log n.
\end{align}
Consequently, the choice of $M_0$ in \eqref{eq:rel_candidate_count} ensures \eqref{eq:selection-threshold} and hence $\rmP_\rme^{(n)}\leq\veps$ by the preceding reliability analysis.

To derive the lower bound on $\log M$, we first evaluate $\Delta_j^{(n)}$ for any $j\in[m]$. For any $j\in[m]$, it follows from \eqref{eq:def Delta} that
\begin{align}
\Delta_j^{(n)}
&=\Pr\bigg\{n\mu\le\frac{\|X_j^n\|^2}{\mu\Psi_j(n)}\le\frac{n}{\mu}\bigg\}\label{eq:delta cal gamma -1}\\*
&=\int_{n\mu}^{n/\mu}\frac{t^{n-1}\exp(-t)}{(n-1)!}\rmd t\label{eq:delta cal gamma -2}\\*
&=\frac{1+O(n^{-1})}{\sqrt{2\pi n}}\int_{n\mu}^{n/\mu}\exp\Big((n-1)\log\frac{t}{n}-(t-n)\Big)\rmd t\label{eq:delta cal gamma -3}\\*
&=\frac{1}{\sqrt{2\pi n}}
\int_{n\mu}^{n/\mu}\big(1+O(n^{-1})\big)\rmd t
\label{eq:delta cal gamma -4}\\*
&=\sqrt{\frac{2}{\pi}}n^{-\frac{1}{2}}\big(1+O(n^{-1})\big),
\label{eq:delta cal gamma -5}
\end{align}
where \eqref{eq:delta cal gamma -2} follows from the fact that $\frac{\|{X_j^n}\|^2}{\mu\Psi_j(n)}$ has a Gamma distribution with shape parameter $n$ and scale parameter $1$ under $X_j^n\sim\calCN(\bzero,\mu\Psi_j(n)\bI_n)$, whose density is $\frac{t^{n-1}\exp(-t)}{(n-1)!}$ for $t>0$, \eqref{eq:delta cal gamma -3} follows from the Stirling formula, which implies $(n-1)!=\sqrt{2\pi n}n^{n-1}\exp(-n)(1+O(n^{-1}))$, the Taylor series expansion of $(1+x)^{-1}$ around $x=0$ which implies $(1+x)^{-1}=1-x+o(x)$ and the fact that $a^b=\exp(b \log a)$ for any $a\in\bbR_+$ and $b\in\bbR$, \eqref{eq:delta cal gamma -4} follows from the Taylor series expansions of $\log(1+x)$ and $e^x$ around $x=0$ which imply $\log(1+x)=x+O(x^2)$ and $e^x=1+x+O(x^2)$, respectively, and the fact that $t-n=O(1)$ uniformly for $t\in[n\mu,n/\mu]$, and \eqref{eq:delta cal gamma -5} follows from the fact that $\mu=1-\frac{1}{n}$ and the uniformity of the $O(n^{-1})$ term over $t\in[n\mu,n/\mu]$.
It follows that
\begin{align}
\log M
&=\log M_0+\log\frac{M}{M_0}\\*
&\geq n\hatC_\mu(\bPsi(n))-\sqrt{n\hatV_\mu(\bPsi(n))}Q^{-1}(\veps)+\sum_{j\in[m]}\log\Delta_j^{(n)}-\frac{13}{2}\log n-1-\log2+\log\frac{M}{M_0}\label{eq:ach reliability log m -1}\\*
&\geq n\hatC_\mu(\bPsi(n))-\sqrt{n\hatV_\mu(\bPsi(n))}Q^{-1}(\veps)-\frac{m+13}{2}\log n+O(1),\label{eq:ach reliability log m -2}
\end{align}
where \eqref{eq:ach reliability log m -1} follows from \eqref{eq:rel_candidate_count} and the fact that the selected $M_0$ differs from the right hand side therein by at most one, and $\lfloor x\rfloor-1\ge\frac{x}{2}$ for any sufficiently large $x$, and \eqref{eq:ach reliability log m -2} follows from \eqref{eq:selection-deletion-fraction} in Lemma~\ref{lemma:codebook_selection} and \eqref{eq:delta cal gamma -5}, together with the Taylor series expansion of $\log(1\pm x)$ around $x=0$ which implies $\log(1\pm x)=\pm x+o(x)$.
Finally, \eqref{eq:rel_candidate_count} and \eqref{eq:delta cal gamma -5}, together with $n\hatC_\mu(\bPsi(n))=\Theta(\sqrt{n})$ and $\hatV_\mu(\bPsi(n))=\Theta(n^{-\frac{1}{2}})$, imply $M_0\ge n$ and hence $M\ge n-1$ for all sufficiently large $n$.
The proof of Lemma~\ref{lemma:awgn_ach_reliability}
is now completed.

\subsection{Proof of Lemma \ref{lemma:optimized power}}
\label{appendix:optimized power}
To design the optimal power allocation that results in the largest achievable message set size satisfying the covertness constraint, we first formulate the optimization problem by combining \eqref{eq4:power level} and \eqref{eq4:lemma3 ach} in Appendix \ref{subapx:optimal problem}, and then solve the resulting optimization problem in Appendix \ref{subapx:optimal solution}.

\subsubsection{Optimization Formulation}
\label{subapx:optimal problem}
We first show that optimizing only the leading term of the reliability lower bound in \eqref{eq4:lemma3 ach} is sufficient, which yields the following optimization problem:
\begin{align}
&\max_{\Psi_j(n)\ge0,j\in[m]}\sum_{j\in[m]}\lambda_{\rmb,j}^2\Psi_j(n),\label{eq:optimal solve}\\*
&\text{s.t. }\frac n2\sum_{j\in[m]}\lambda_{\rmw,j}^4\Psi_j^2(n)+6\sum_{j\in[m]}\lambda_{\rmw,j}^2\Psi_j(n)+\frac{8\log n}{n}\le \delta.\label{eq:optimal constraint}
\end{align}
It follows from the full-rank assumption that $\lambda_{\rmw,j}>0$ for all $j\in[m]$, and the covertness constraint in \eqref{eq4:power level} implies that for any $j\in[m]$,
\begin{align}
0\le \Psi_j(n)\le
\frac{1}{\lambda_{\rmw,j}^2}\sqrt{\frac{2\delta}{n}}.
\label{eq:app_Psi_order}
\end{align}
Thus, over all feasible $\bPsi(n)$, it follows that $\Psi_j(n)=O(\frac{1}{\sqrt{n}})$ for any $j\in[m]$.
Let $F_n:=n\hatC_\mu(\bPsi(n))-\sqrt{n\hatV_\mu(\bPsi(n))}Q^{-1}(\varepsilon)$. Recall that $\mu=1-\frac{1}{n}$.
It follows from the definitions of $\hatC_\mu(\bPsi(n))$ in \eqref{eq:ach C} and $\hatV_\mu(\bPsi(n))$ in \eqref{eq4:V lemma3} that
\begin{align}
F_n
&=n\sum_{j\in[m]}\log(1+\lambda_{\rmb,j}^2\mu\Psi_j(n))-\sqrt{n\sum_{j\in[m]}\bigg(\frac{\lambda_{\rmb,j}^2\mu\Psi_j(n)}{1+\lambda_{\rmb,j}^2\mu\Psi_j(n)}\bigg)^2\bigg( 1+\frac{2}{\lambda_{\rmb,j}^2\mu^2\Psi_j(n)} \bigg)}Q^{-1}(\varepsilon)\\*
&=n\mu\sum_{j\in[m]}\lambda_{\rmb,j}^2\Psi_j(n)-\sqrt{2n\sum_{j\in[m]}\lambda_{\rmb,j}^2\Psi_j(n)}Q^{-1}(\varepsilon)+O(1),\label{eq:optimal taylor}
\end{align}
where \eqref{eq:optimal taylor} follows from the Taylor series expansions of $\log(1+x)$ and $(1+x)^{-2}$ around $x=0$ which imply $\log(1+x)=x-\frac{x^2}{2}+o(x^2)$ and $(1+x)^{-2}=1-2x+o(x)$, respectively, with the lower-order terms absorbed into $O(1)$ over all feasible $\bPsi(n)$.
Let
\begin{align}
S_n^*:=\max_{\bPsi(n)}
\sum_{j\in[m]}\lambda_{\rmb,j}^2\Psi_j(n),
\label{eq:app_Gn_star}
\end{align}
where the maximum is taken over all feasible $\bPsi(n)$ satisfying \eqref{eq:optimal constraint}, and thus $S^*_n=\Theta(n^{-\frac{1}{2}})$ as verified by the optimal allocation derived below.
Furthermore, define
\begin{align}
\label{eq:replace S*}
F_n^*:=n\mu S_n^*-\sqrt{2n S_n^*}Q^{-1}(\varepsilon).
\end{align}
To show that no feasible power allocation yields a larger lower bound than the one evaluated at the first-order optimum by more than $O(1)$, we compare \eqref{eq:optimal taylor} and \eqref{eq:replace S*} as follows:
\begin{align}
F^*_n-F_n
&=\Big(n\mu S_n^*-\sqrt{2n S_n^*}Q^{-1}(\varepsilon)\Big)-\bigg(n\mu\sum_{j\in[m]}\lambda_{\rmb,j}^2\Psi_j(n)-\sqrt{2n\sum_{j\in[m]}\lambda_{\rmb,j}^2\Psi_j(n)}Q^{-1}(\varepsilon)\bigg)+O(1)\\*
&=\bigg(\sqrt{S_n^*}-\sqrt{\sum_{j\in[m]}\lambda_{\rmb,j}^2\Psi_j(n)}\bigg)\cdot\bigg( n\mu\bigg( \sqrt{S_n^*}+\sqrt{\sum_{j\in[m]}\lambda_{\rmb,j}^2\Psi_j(n)} \bigg)-\sqrt{2n}Q^{-1}(\varepsilon) \bigg)+O(1).\label{eq:F*-F}
\end{align}
It follows from $0\le \sum_{j\in[m]}\lambda_{\rmb,j}^2\Psi_j(n)\le S_n^*$ that the first factor in \eqref{eq:F*-F} is nonnegative. If $Q^{-1}(\varepsilon)\le 0$, the second factor is nonnegative. If $Q^{-1}(\varepsilon)>0$, it follows from $S_n^*=\Theta(\frac{1}{\sqrt{n}})$ that $n\mu\sqrt{S_n^*}=\Theta(n^\frac{3}{4})$ and $\sqrt{2n}Q^{-1}(\varepsilon)=\Theta(n^\frac{1}{2})$, and thus the second factor is also nonnegative for sufficiently large $n$. Consequently,
\begin{align}
F_n\le F_n^*+O(1),
\label{eq:uniform bound fn*}
\end{align}
which implies that optimizing only the leading term $\sum_{j\in[m]}\lambda_{\rmb,j}^2\Psi_j(n)$ is sufficient for determining the first- and second-order coefficients of \eqref{eq4:lemma3 ach}.

\subsubsection{Optimal Solution}
\label{subapx:optimal solution}
Recall that $\lambda_{\rmw,j}>0$ for any ${j\in[m]}$.
For any feasible $\bPsi(n)$, it follows from the Cauchy--Schwarz inequality that
\begin{align}
\bigg(\sum_{j\in[m]}\lambda_{\rmb,j}^2\Psi_j(n)+\frac6n\sum_{j\in[m]}\lambda_{\rmb,j}^2\lambda_{\rmw,j}^{-2}\bigg)^2
&=\bigg(\sum_{j\in[m]}\Big(\lambda_{\rmw,j}^2\Psi_j(n)+\frac6n\Big)\frac{\lambda_{\rmb,j}^2}{\lambda_{\rmw,j}^2}\bigg)^2 \label{eq:app_opt_cs_1}\\*
&\le\bigg(\sum_{j\in[m]}\Big(\lambda_{\rmw,j}^2\Psi_j(n)+\frac6n\Big)^2\bigg)\bigg(\sum_{j\in[m]}\lambda_{\rmb,j}^4\lambda_{\rmw,j}^{-4}\bigg)
\label{eq:app_opt_cs_2}\\*
&\le\Big(\frac{2\delta}{n}+\frac{36m-16\log n}{n^2}\Big)\sum_{j\in[m]}\lambda_{\rmb,j}^4\lambda_{\rmw,j}^{-4},\label{eq:app_opt_cs_3}
\end{align}
where \eqref{eq:app_opt_cs_3} follows by completing the square in \eqref{eq:optimal constraint}, which implies
\begin{align}
\frac n2\sum_{j\in[m]}\Big(\lambda_{\rmw,j}^2\Psi_j(n)+\frac6n\Big)^2
&=\frac n2\sum_{j\in[m]}\lambda_{\rmw,j}^4\Psi_j^2(n)+6\sum_{j\in[m]}\lambda_{\rmw,j}^2\Psi_j(n)+\frac{18m}{n}\\*
&\leq\delta+\frac{18m-8\log n}{n}.\label{eq:completed square constraint}
\end{align}
It remains to show that the upper bound in \eqref{eq:app_opt_cs_3} is achievable. It follows from the Cauchy--Schwarz inequality that the equality in \eqref{eq:app_opt_cs_2} holds if and only if there exists a constant $c>0$ such that for any $j\in[m]$,
\begin{align}
\lambda_{\rmw,j}^2\Psi_j(n)+\frac6n=c\cdot\frac{\lambda_{\rmb,j}^2}{\lambda_{\rmw,j}^2}.\label{eq:app_opt_equality_1}
\end{align}
To satisfy the constraint in \eqref{eq:optimal constraint} with equality, we choose $c$ such that
\begin{align}
\frac n2 c^2\sum_{j\in[m]}\lambda_{\rmb,j}^4\lambda_{\rmw,j}^{-4}=\delta+\frac{18m-8\log n}{n}.\label{eq:app_opt_c_2}
\end{align}
Substituting \eqref{eq:app_opt_c_2} into \eqref{eq:app_opt_equality_1} yields, for any $j\in[m]$,
\begin{align}
\Psi_j(n)=\frac{\lambda_{\rmb,j}^2\lambda_{\rmw,j}^{-4}}{\sqrt{\sum_{j\in[m]}\lambda_{\rmb,j}^4\lambda_{\rmw,j}^{-4}}}\cdot \sqrt{\frac{2\delta}{n}+\frac{36m-16\log n}{n^2}}-\frac6{n\lambda_{\rmw,j}^2}.
\label{eq:app_opt_Psi_star_sum}
\end{align}
Note that $\Psi_j(n)$ satisfies both the constraint in \eqref{eq:optimal constraint} and the equality condition of the Cauchy--Schwarz inequality in \eqref{eq:app_opt_cs_2}, which implies that \eqref{eq:app_opt_Psi_star_sum} attains the global upper bound in \eqref{eq:optimal solve}.
Consequently, we obtain that for any $j\in[m]$,
\begin{align}
\Psi_j^*(n)
&=\frac{\lambda_{\rmb,j}^2 \lambda_{\rmw,j}^{-4}}{\sqrt{\tr(\bLambda_\rmb^4 \bLambda_\rmw^{-4})}}\cdot\sqrt{\frac{2\delta}{n}+\frac{36m-16\log n}{n^2}}-\frac6{n\lambda_{\rmw,j}^2} .
\end{align}
Choosing $\bPsi(n)=\bPsi^*(n)$, it follows from \eqref{eq:optimal taylor} and \eqref{eq:app_Gn_star} that $F_n=F_n^*+O(1)$.
Together with the uniform upper bound \eqref{eq:uniform bound fn*} over all power allocations satisfying \eqref{eq:optimal constraint}, we show that $\bPsi^*(n)$ achieves the maximum of $F_n$ within an $O(1)$ gap.
Since $O(1)=o(n^\frac{1}{4})$, optimizing only the leading term $\sum_{j\in[m]}\lambda_{\rmb,j}^2\Psi_j(n)$ is sufficient for determining the first- and second-order coefficients of \eqref{eq4:lemma3 ach}.

\subsection{Proof of Lemma \ref{lemma:converse power}}
\label{appendix:con power}

In this proof, we analyze the covertness part for the converse. Recall that $W$ and $K$ are independent and uniform over $[M]$ and $[L]$, respectively. For any $i\in[n]$, let $\bX_i(W,K):=(X_{i1}(W,K),\ldots,X_{im}(W,K))$ be the random input vector, whose realization when $W=w$ and $K=k$ is $\bx_i(w,k):=(x_{i1}(w,k),\ldots,x_{im}(w,k))\in\calX^m$. For any $i\in[n]$, let $\Psi_{ij}(n):=\frac{1}{ML}\sum_{w\in[M]}\sum_{k\in[L]}|x_{ij}(w,k)|^2$. It follows from the definition of $\Psi_{\rma,j}(n)$ in \eqref{eq:def of psi aj} that for any $j\in[m]$, $\Psi_{\rma,j}(n)=\frac{1}{n}\sum_{i\in[n]}\Psi_{ij}(n)$.
Based on the GSVD in Section~\ref{sec:2.1 channel model}, Willie's observation at the $i$-th channel use is
\begin{align}
\bY_{\rmw,i}=\bLambda_{\rmw}\bX_i(W,K)+\bZ_{\rmw,i},\label{eqB:Willie_single_use}
\end{align}
where the noise vectors
$\bZ_{\rmw,i}\sim\calC\calN(\mathbf0,\bI_m)$ are independent across $i$ and independent of $(W,K)$.
Let $Q_{1,i}$ denote the marginal distribution of $\bY_{\rmw,i}$ under $\rmS_1$, induced by $\bX_i(W,K)$ with $\Psi_{ij}(n)=\bbE[|X_{ij}(W,K)|^2]$ for $j\in[m]$. Let $Q_{0,i}:=\calC\calN(\mathbf0,\bI_m)$ denote the noise distribution under $\rmS_0$, which implies that
\begin{align}
Q_0^{(n)}=\prod_{i=1}^n Q_{0,i}.
\label{eqB:Q0_product}
\end{align}
It follows from \cite[Eq. (13)]{wang_fundamental_2016} that
\begin{align}
\bbD(Q_1^{(n)}\|Q_0^{(n)})\ge\sum_{i=1}^n\bbD(Q_{1,i}\|Q_{0,i}).\label{eqB:chain_rule_lower}
\end{align}
Let $\bY_{\rmw,i}=(Y_{\rmw,i1},\ldots,Y_{\rmw,im})$. We next lower bound $\bbD(Q_{1,i}\|Q_{0,i})$:
\begin{align}
\bbD(Q_{1,i}\|Q_{0,i})
&=-h(\bY_{\rmw,i})+\bbE_{Q_{1,i}}\bigg[\log \frac{1}{Q_{0,i}(\bY_{\rmw,i})}\bigg]\label{eq:KLD h 1}\\*
&=-h(\bY_{\rmw,i})+\sum_{j\in[m]}\bbE_{Q_{1,i}}\bigg[\log \frac{1}{\pi^{-1}\exp(-|Y_{\rmw,ij}|^2)}\bigg]\label{eq:KLD h 2}\\*
&=-h(\bY_{\rmw,i})+m\log \pi+\sum_{j\in[m]}\big(1+\lambda_{\rmw,j}^2\Psi_{ij}(n)\big)\label{eq:KLD h 3}\\*
&\geq-\sum_{j\in[m]}\log\big(\pi e\big(1+\lambda_{\rmw,j}^2\Psi_{ij}(n)\big)\big)+m\log \pi+\sum_{j\in[m]}\big(1+\lambda_{\rmw,j}^2\Psi_{ij}(n)\big)\label{eq:KLD h 4}\\*
&=\sum_{j\in[m]}\Big( \lambda_{\rmw,j}^2\Psi_{ij}(n)-\log\big(1+\lambda_{\rmw,j}^2\Psi_{ij}(n)\big) \Big),\label{eq:KLD h 5}
\end{align}
where \eqref{eq:KLD h 1} follows from the definition of KLD and $h(\cdot)$ is differential entropy, \eqref{eq:KLD h 2} follows since the noise components in the $m$ parallel sub-channels obtained via GSVD are independent and each follows $\calC\calN(0,1)$, \eqref{eq:KLD h 3} follows from the fact that $\bbE_{Q_{1,i}}[|Y_{\rmw,ij}|^2]=1+\lambda_{\rmw,j}^2\Psi_{ij}(n)$, and \eqref{eq:KLD h 4} follows from the fact that a zero-mean multivariate Gaussian distribution is the maximizer of the entropy functional under the second moment constraint \cite[Chapter~12]{cover1999elements}.

Combining \eqref{eqB:chain_rule_lower} and \eqref{eq:KLD h 5} leads to
\begin{align}
\bbD(Q_1^{(n)}\|Q_0^{(n)})&\ge\sum_{i\in[n]}\sum_{j\in[m]}\Big(\lambda_{\rmw,j}^2\Psi_{ij}(n)-\log\big(1+\lambda_{\rmw,j}^2\Psi_{ij}(n)\big)\Big)\label{eqB:sum_vector_KLD_lower-1}\\*
&\ge n\sum_{j\in[m]}\bigg(\lambda_{\rmw,j}^2\Big(\frac1n\sum_{i=1}^n\Psi_{ij}(n)\Big)-\log\Big(1+\lambda_{\rmw,j}^2\frac1n\sum_{i=1}^n\Psi_{ij}(n)\Big)\bigg)\label{eqB:sum_vector_KLD_lower-2}\\*
&=n\sum_{j\in[m]}\Big(\lambda_{\rmw,j}^2\Psi_{\rma,j}(n)-\log\big(1+\lambda_{\rmw,j}^2\Psi_{\rma,j}(n)\big)\Big),\label{eqB:sum_vector_KLD_lower-3}
\end{align}
where \eqref{eqB:sum_vector_KLD_lower-2} follows from the Jensen inequality which implies that $\bbE[f(X)]\ge f(\bbE[X])$ for a convex function $f(\cdot)$ and a random variable $X$, and \eqref{eqB:sum_vector_KLD_lower-3} follows from the definition of $\Psi_{\rma,j}(n)$ in \eqref{eq:def of psi aj}.
It follows from \eqref{eq2:both constraints} that
\begin{align}
n\sum_{j\in[m]}\Big(\lambda_{\rmw,j}^2\Psi_{\rma,j}(n)-\log\big(1+\lambda_{\rmw,j}^2\Psi_{\rma,j}(n)\big)\Big)\le\delta.
\label{eq:con power exact}
\end{align}
For any $j\in[m]$, it follows that
\begin{align}
0\le \Big(\sqrt{1+\lambda_{\rmw,j}^2\Psi_{\rma,j}(n)}-1\Big)^2\le \lambda_{\rmw,j}^2\Psi_{\rma,j}(n)-\log\big(1+\lambda_{\rmw,j}^2\Psi_{\rma,j}(n)\big),
\label{eq:small verify con covertness}
\end{align}
where the second inequality follows from the fact that $\log t\le t-1$ for any $t>0$, which implies $\log(1+t)=2\log\sqrt{1+t}\le2(\sqrt{1+t}-1)$ for any $t>-1$. Since the summands in \eqref{eq:con power exact} are nonnegative and their sum is at most $\frac{\delta}{n}$, each summand is at most $\frac{\delta}{n}$.
Combining \eqref{eq:con power exact} with \eqref{eq:small verify con covertness} and solving the resulting inequality for $\Psi_{\rma,j}(n)$ yields
\begin{align}
\Psi_{\rma,j}(n)\le\frac{1}{\lambda_{\rmw,j}^2}\bigg(\bigg(\sqrt{\frac{\delta}{n}}+1\bigg)^2-1\bigg)=O(n^{-\frac{1}{2}}).
\label{eq:psi aj order}
\end{align}
It follows from \eqref{eqB:sum_vector_KLD_lower-3} that
\begin{align}
\bbD(Q_1^{(n)}\|Q_0^{(n)})&\ge\frac n2\sum_{j\in[m]}\lambda_{\rmw,j}^4\Psi_{\rma,j}^2(n)+O\Big(n\sum_{j\in[m]}\lambda_{\rmw,j}^6\Psi_{\rma,j}^3(n)\Big)\label{eqB:sum_vector_KLD_lower-4}\\*
&=\frac n2\sum_{j\in[m]}\lambda_{\rmw,j}^4\Psi_{\rma,j}^2(n)+O(n^{-\frac{1}{2}}),
\label{eqB:sum_vector_KLD_lower-5}
\end{align}
where \eqref{eqB:sum_vector_KLD_lower-4} follows from the Taylor series expansion of $\log(1+x)=x-\frac{x^2}{2}+O(x^3)$ around $x=0$, and \eqref{eqB:sum_vector_KLD_lower-5} follows from \eqref{eq:psi aj order} and the fact that $m$ is fixed.
Consequently, to satisfy the covertness constraint \eqref{eq2:both constraints}, the average power vector $\bPsi_\rma(n)=(\Psi_{\rma,1}(n),\ldots,\Psi_{\rma,m}(n))$ for any $(n,M,L)$-code satisfies
\begin{align}
\frac{n}{2}\sum_{j\in[m]}\lambda_{\rmw,j}^4\Psi_{\rma,j}^2(n)\le\delta+O(n^{-\frac{1}{2}}).
\end{align}

\subsection{Proof of Lemma \ref{lemma:awgn_con_reliability}}
\label{appendix:awgn_con_reliability}

In this proof, we analyze the reliability part for the converse.
Recall from \eqref{eq:def of psi aj} that $\bPsi_\rma(n)=(\Psi_{\rma,1}(n),\ldots,\Psi_{\rma,m}(n))$ is a vector of average power functions, and Lemma~\ref{lemma:awgn_con_reliability} concerns $M_\avg^*(n,\veps,\bPsi_\rma(n))$ in \eqref{eq:def M avg}. We first prove an equal power reliability bound, and then select a key and combine Bob's received coordinates into a scalar complex AWGN code. Applying \cite[Lemma 39]{polyanskiy_channel_2010} gives the required average-power bound.
It follows from GSVD in Section \ref{sec:2.1 channel model} that Bob's effective channel is
\begin{align}
Y_{\rmb,j}^n=\lambda_{\rmb,j}X_j^n+Z_{\rmb,j}^n,
\label{eq:bob channel}
\end{align}
where $\{\lambda_{\rmb,j}\}_{j\in[m]}$ are singular values of $\bH_\rmb$ and $Z_{\rmb,j}^n\sim\calC\calN(\mathbf{0},\bI_n)$ is the independent noise vector for any $j\in[m]$.
Recall that $Z_{\rmb,ij}$ is the $(i,j)$-th entry of $\bZ_\rmb^n$.

\subsubsection{Equal Power Constraint}

Fix any $w\in[M]$ and $k\in[L]$. Recall that $P_{\bY_\rmb^n|\bX^n=\bx^n(w,k)}=\prod_{j\in[m]}P_{Y_{\rmb,j}^n|X^n_j=x^n_j(w,k)}$, where $P_{Y_{\rmb,j}^n|X^n_j=x^n_j(w,k)}=\calC\calN(\lambda_{\rmb,j} x^n_j(w,k),\bI_n)$.
Let $\bPsi(n):=(\Psi_1(n),\ldots,\Psi_m(n))$ be a vector of decreasing power functions satisfying $\{\Psi_j(n)\}_{j\in[m]}=O(\frac{1}{\sqrt{n}})$.
For any $j\in[m]$, define the codeword set under the equal power constraint as
\begin{align}
\calF_{\equ,j}^{n}:=\big\{x_j^n\in\calX^n:\|x_j^n\|^2=n\Psi_j(n)\big\}.\label{eq:equal set}
\end{align}
Let $\calF_\equ^{m\times n}:=\prod_{j\in[m]}\calF_{\equ,j}^n$, and $\bx^n(w,k)\in\calF_\equ^{m\times n}$ for any $w\in[M]$ and $k\in[L]$. Let $\gamma_n(w,k)\in\bbR_+$ be an auxiliary threshold associated with $\bx^n(w,k)$.
Given two distributions $P$ and $Q$ on a common measurable space $\calY$, a randomized test between $P$ and $Q$ is defined as a random transformation $P_{S|Y}:\calY\mapsto\{0,1\}$ where $0$ indicates that the test chooses $Q$. Define the minimum error probability under hypothesis $Q$ if the error probability under hypothesis $P$ is not larger than $1-\alpha$ as
\begin{align}
\label{eq:def beta}
\beta_\alpha(P,Q):=\min\int P_{S|Y}(1|y)Q(\rmd y),
\end{align}
where the minimum is over all probability distributions $P_{S|Y}$satisfying
\begin{align}
\label{eq:def beta min}
\int P_{S|Y}(1|y)P(\rmd y)\geq\alpha.
\end{align}
Fix any $k\in[L]$.
By the meta-converse theorem \cite[Theorem 31]{polyanskiy_channel_2010}, we have that for any $\varepsilon\in(0,1)$ and any $\tilP_{\bY_\rmb^n}\in\calP(\calY_\rmb^{m\times n})$, every $(n,M,L)$-code with the maximal error probability $\varepsilon$ and codewords chosen from $\calF_\equ^{m\times n}$, satisfying
\begin{align}
\label{eq:con tilM leq}
M\leq\frac{1}{\min_{w\in[M]}\beta_{1-\varepsilon}(P_{\bY_\rmb^n\mid \bX^n=\bx^n(w,k)},\tilP_{\bY_\rmb^n})}.
\end{align}
For any $w\in[M]$, it follows from the Neyman--Pearson Lemma \cite[Appendix B]{polyanskiy_channel_2010} and \cite[Eq. (106)]{polyanskiy_channel_2010} that
\begin{align}
&\beta_{1-\varepsilon}
\big(P_{\bY_\rmb^n|\bX^n=\bx^n(w,k)},\tilP_{\bY_\rmb^n}\big)\nn\\*
&\geq\sup_{\gamma_n(w,k)\in\bbR_+}\frac{1}{\gamma_n(w,k)}\Big(1-\varepsilon-\Pr_{P_{\bY_\rmb^n|\bX^n=\bx^n(w,k)}}\big\{i(\bx^n(w,k);\bY_\rmb^n)\geq\log\gamma_n(w,k)\big\}\Big).
\label{eq:con beta 1}
\end{align}
Next, we need to find a reasonable threshold $\gamma_n(w,k)$ to accurately estimate $\Pr\{ i(\bx^n(w,k);\bY_\rmb^n)\geq\log \gamma_n(w,k)\}$ in the right hand side of \eqref{eq:con beta 1} via the Berry--Esseen theorem \cite[Theorem 44]{polyanskiy_channel_2010}.

To evaluate $\beta_{1-\varepsilon}$ for any $w\in[M]$ and $k\in[L]$, we use the representative vector $\bx_2^n:=(x_{2,1}^n,\ldots,x_{2,m}^n)^\rmT$, where $x_{2,j}^n:=(\sqrt{\Psi_j(n)},\ldots,\sqrt{\Psi_j(n)})$ for $j\in[m]$, and $\tilP_{\bY_\rmb^n}=\prod_{j\in[m]}\tilP_{Y_{\rmb,j}^n}$, where $\tilP_{Y_{\rmb,j}^n}=\calC\calN(\mathbf{0},(1+\lambda_{\rmb,j}^2\Psi_j(n))\bI_n)$.
Note that $\bx_2^n$ does not depend on $(w,k)$.
It follows from \cite[Eq. (199)]{polyanskiy_channel_2010} that the calculation of $\beta_{1-\varepsilon}$ depends on $x_j^n(w,k)$ only through its norm $\|x_j^n(w,k)\|$. Consistent with \cite[Theorem 65]{polyanskiy_channel_2010} and \cite[Theorem 4]{yu_finite_2021}, the role of $\bx_2^n$ is only to evaluate $\beta_{1-\varepsilon}$ for a fixed norm, so that the derived bound applies to every codeword in the equal power set \eqref{eq:equal set}.
Let $H(\bPsi(n))$ be the information density $i(\bx_2^n;\bY_\rmb^n)$ under $P_{\bY_\rmb^n|\bX^n=\bx_2^n}$. Similarly to \eqref{eq:H mu3}, we obtain
\begin{align}
H(\bPsi(n))
=\sum_{j\in[m]}\bigg(n\log (1+\lambda_{\rmb,j}^2\Psi_j(n))
+\frac{\lambda_{\rmb,j}^2\Psi_j(n)}{1+\lambda_{\rmb,j}^2\Psi_j(n)}\sum_{i\in[n]}\Big( 1 - Z_{\rmb,ij}^\rmH Z_{\rmb,ij} + \frac{2}{\lambda_{\rmb,j}\sqrt{\Psi_j(n)}}\cdot\Re(Z_{\rmb,ij})  \Big)\bigg).
\end{align}
Let $C(\bPsi(n)):=\sum_{j\in[m]}\log (1+\lambda_{\rmb,j}^2\Psi_j(n))$ and $S_{ij}(\Psi_j(n)):=\frac{\lambda_{\rmb,j}^2\Psi_j(n)}{1+\lambda_{\rmb,j}^2\Psi_j(n)}\big( Z_{\rmb,ij}^\rmH Z_{\rmb,ij} - \frac{2}{\lambda_{\rmb,j}\sqrt{\Psi_j(n)}}\cdot\Re(Z_{\rmb,ij}) -1 \big)$. It follows that
\begin{align}
\label{eq:con H}
H(\bPsi(n))=nC(\bPsi(n))-\sum_{i\in[n]}\sum_{j\in[m]}S_{ij}(\Psi_j(n)).
\end{align}
To apply the Berry--Esseen theorem, we define $V(\bPsi(n)):=\frac{1}{n}\var\big(i(\bx_2^n;\bY_\rmb^n)\big)$, $T(\bPsi(n)):=\bbE\big[\big|\sum_{j\in[m]}S_{ij}(\Psi_j(n))\big|^3\big]$ and $B(\bPsi(n)):=\frac{6T(\bPsi(n))}{V(\bPsi(n))^\frac{3}{2}}$.
Similarly to \eqref{eq:V mu}, we obtain
\begin{align}
V(\bPsi(n))
=\sum_{j\in[m]}\bigg(\frac{\lambda_{\rmb,j}^2\Psi_j(n)}{1+\lambda_{\rmb,j}^2\Psi_j(n)}\bigg)^2\cdot\bigg( 1+\frac{2}{\lambda_{\rmb,j}^2\Psi_j(n)} \bigg).\label{eq:con v def}
\end{align}
Repeating the same steps in Appendix \ref{appendix:awgn_ach_reliability} yields a bound of $T(\bPsi(n))$. Recall that $C_1$, $C_2$, $C_3$, $C_4$ are nonnegative constants defined in \eqref{eq:def c1}--\eqref{eq:def c4}.
Similarly to \eqref{eq:T order}, as $\Psi_j(n)=O(\frac{1}{\sqrt{n}})$ for any $j\in[m]$, we obtain
\begin{align}
T(\bPsi(n))
&\leq \bigg(\sum_{j\in[m]}\frac{\lambda_{\rmb,j}^2\Psi_j(n)}{1+\lambda_{\rmb,j}^2\Psi_j(n)}\cdot
\Big( \frac{C_1}{\lambda_{\rmb,j}^3\Psi_j(n)^\frac{3}{2}}+\frac{C_2}{\lambda_{\rmb,j}^2\Psi_j(n)}+\frac{C_3}{\lambda_{\rmb,j}\sqrt{\Psi_j(n)}}+C_4 \Big)^\frac{1}{3} \bigg)^3 \label{eq:con T leq}\\*
&=O(n^{-\frac{3}{4}}).
\end{align}
It follows from \eqref{eq:con v def}, \eqref{eq:con T leq} and the Cauchy--Schwarz inequality that $T(\bPsi(n))=O(V(\bPsi(n))^{\frac{3}{2}})$ uniformly over the considered power allocations. Consequently, $B(\bPsi(n))=\Theta(1)$ and $\frac{B(\bPsi(n))}{\sqrt{n}}$ tends to $0$ as $n\rightarrow\infty$.
Now define $\alpha(n):=1-\varepsilon-\frac{2B(\bPsi(n))}{\sqrt{n}}>0$ and $\zeta(n):=-\sqrt{nV(\bPsi(n))}Q^{-1}(\alpha(n))$.
We choose the same threshold for all messages and keys as $\gamma_n(w,k)=\gamma(n)$, where
\begin{align}
\label{eq:con gamma def}
\log\gamma(n):=nC(\bPsi(n))+\sqrt{nV(\bPsi(n))}Q^{-1}(\alpha(n)).
\end{align}
Note that $\bbE[S_{ij}(\Psi_j(n))]=0$, it follows from the Berry--Esseen theorem \cite[Theorem 44]{polyanskiy_channel_2010} that
\begin{align}
\bigg|\Pr_{P_{\bY_\rmb^n|\bX^n=\bx_2^n}}\big\{i(\bx_2^n;\bY_\rmb^n)\geq\log\gamma(n)\big\}-\alpha(n)\bigg|
&=\bigg|\Pr\bigg\{\sum_{i\in[n]}\sum_{j\in[m]}S_{ij}(\Psi_j(n))\leq\zeta(n)\bigg\}-\alpha(n)\bigg| \\*
&\leq\frac{B(\bPsi(n))}{\sqrt{n}}.
\end{align}
Consequently,
\begin{align}
\label{eq:con pr geq}
\Pr_{P_{\bY_\rmb^n|\bX^n=\bx_2^n}}\big\{i(\bx_2^n;\bY_\rmb^n)\geq\log\gamma(n)\big\}\leq 1-\varepsilon-\frac{B(\bPsi(n))}{\sqrt{n}}.
\end{align}
Recall that $\tilf_j(w,k)$ is the $j$-th row of the codeword $f(w,k)$. Given a blocklength $n\in\bbN$ and an error probability constraint $\varepsilon\in(0,1)$, define the maximal number of transmitted messages for MIMO AWGN channels subject to an equal power constraint $\bPsi(n)=(\Psi_1(n),\ldots,\Psi_m(n))$ as
\begin{align}
M_{\equ}^*(n,\varepsilon,\bPsi(n))&:=\sup\big\{M:\exists~\mathrm{an}~(n,M,L)\mathrm{-code}~\mathrm{s.t.}~\rmP_\rme^{(n)}\leq\varepsilon~\nn\\*
&\qquad\text{and}~\|\tilf_j(w,k)\|^2=n\Psi_j(n),~\forall~j\in[m],~\forall~w\in[M],~\forall~k\in[L]
\big\}.
\end{align}
Fix any $k\in[L]$, with the equal power constraint, each codeword leads to the same $\beta_{1-\varepsilon}$, i.e.,
\begin{align}
\label{eq:inf beta equal}
\min_{w\in[M]}\beta_{1-\varepsilon}(P_{\bY_\rmb^n\mid \bX^n=\bx^n(w,k)},\tilP_{\bY_\rmb^n})=\beta_{1-\varepsilon}(P_{\bY_\rmb^n\mid \bX^n=\bx_2^n},\tilP_{\bY_\rmb^n}).
\end{align}
Combining \eqref{eq:con tilM leq}, \eqref{eq:con beta 1}, \eqref{eq:con gamma def}, \eqref{eq:con pr geq} and \eqref{eq:inf beta equal} leads to
\begin{align}
\log M_\mathrm{equ}^*(n,\varepsilon,\bPsi(n))
\leq nC(\bPsi(n))+\sqrt{nV(\bPsi(n))}Q^{-1}\Big(1-\varepsilon-\frac{2B(\bPsi(n))}{\sqrt{n}}\Big)+\frac{1}{2}\log n-\log B(\bPsi(n)).
\end{align}
Applying the Taylor series expansion of $Q^{-1}(\alpha(n))$ around $(1-\varepsilon)$ (cf. \cite[Eqs. (51)--(53)]{chen2020lossless} and \cite[Eqs. (2.31)--(2.34)]{zhou2026lowlatency}) and absorbing the lower-order terms into $\Theta(\log n)$ yield
\begin{align}
\label{eq:equal reliability}
\log M_\mathrm{equ}^*(n,\varepsilon,\bPsi(n))\leq
nC(\bPsi(n))-\sqrt{nV(\bPsi(n))}Q^{-1}(\varepsilon)+\Theta(\log n).
\end{align}

\subsubsection{Average Power Constraint}

We now prove \eqref{eq:converse fbl reliability} in Lemma \ref{lemma:awgn_con_reliability} using the equal power bound \eqref{eq:equal reliability}. Recall from \eqref{eq:def of psi aj} that $\bPsi_\rma(n)=(\Psi_{\rma,1}(n),\ldots,\Psi_{\rma,m}(n))$ is a vector of average power functions.
Consider an arbitrary $(n,M,L)$-code satisfying the constraints in the definition of $M_\avg^*(n,\veps,\bPsi_\rma(n))$ in \eqref{eq:def M avg}. It follows that
\begin{align}
\frac1{L}\sum_{k\in[L]}\bigg(\frac1M\sum_{w\in[M]}\sum_{j\in[m]}\lambda_{\rmb,j}^2\|\tilf_j(w,k)\|^2\bigg)\le n\sum_{j\in[m]}\lambda_{\rmb,j}^2\Psi_{\rma,j}(n).
\end{align}
Consequently, there exists a $k_0\in[L]$ such that
\begin{align}
\frac1M\sum_{w\in[M]}\sum_{j\in[m]}\lambda_{\rmb,j}^2\|\tilf_j(w,k_0)\|^2\le n\sum_{j\in[m]}\lambda_{\rmb,j}^2\Psi_{\rma,j}(n).
\label{eq:fix key}
\end{align}
It follows from \eqref{eq:reliability maximal error} and \eqref{eq:def M avg} that
\begin{align}
\max_{w\in[M]}\Pr\{\barW\ne W|W=w,K=k_0\}\le\varepsilon.
\label{eq:fixed key reliability}
\end{align}
The equal power bound \eqref{eq:equal reliability} requires the power in each sub-channel to be fixed across codewords, while \eqref{eq:fix key} bounds the total received signal power averaged over messages.
We therefore construct an auxiliary codebook by incorporating Bob's channel gains into the codewords and arranging all $mn$ coordinates into a single vector.
For any $w\in[M]$, define
\begin{align}
s^{mn}(w):=\big(\lambda_{\rmb,1}\tilf_1(w,k_0),\ldots,\lambda_{\rmb,m}\tilf_m(w,k_0)\big)\in\bbC^{mn}.
\label{eq:flattened mean}
\end{align}
With Bob's observations ordered in the same way, the output is $s^{mn}(w)+Z^{mn}$, where $Z^{mn}\sim\calCN(\mathbf0,\bI_{mn})$.
Thus, this auxiliary codebook can be used over a complex AWGN channel with gain $1$ and blocklength $mn$.
The auxiliary decoder restores the original $mn$ coordinate arrangement and uses the original decoder with key $k_0$.
Together with this decoder, the auxiliary codebook forms an $(mn,M,1)$-code whose maximal error probability is at most $\varepsilon$ by \eqref{eq:fixed key reliability}.
It follows from \eqref{eq:fix key} and \eqref{eq:flattened mean} that
\begin{align}
\frac1{mnM}\sum_{w\in[M]}\|s^{mn}(w)\|^2
&=\frac1{mnM}\sum_{w\in[M]}\sum_{j\in[m]}
\lambda_{\rmb,j}^2\|\tilf_j(w,k_0)\|^2\\*
&\le\frac{1}{m}\sum_{j\in[m]}\lambda_{\rmb,j}^2\Psi_{\rma,j}(n).
\label{eq:scalar average power}
\end{align}
To derive the average power bound, we use \cite[Lemma 39]{polyanskiy_channel_2010} to bound $M$ in terms of the number of messages under an equal power constraint. Since the auxiliary channel has one sub-channel with gain $1$, $M_\equ^*$ can be bounded using \eqref{eq:equal reliability} with $m=1$ and $\lambda_{\rmb,1}=1$.
Based on the above auxiliary code construction and the average power bound in \eqref{eq:scalar average power}, it follows that
\begin{align}
&\log M_\avg^*(n,\veps,\bPsi_\rma(n))\nn\\*
&\le\log\bigg((n+1)M_\equ^*\bigg(mn+1,\veps,\frac{n+1}{mn}\sum_{j\in[m]}\lambda_{\rmb,j}^2\Psi_{\rma,j}(n)\bigg)\bigg)\label{eq:m equ con final -1}\\*
&\le(mn+1)\log\bigg(1+\frac{n+1}{mn}
\sum_{j\in[m]}\lambda_{\rmb,j}^2\Psi_{\rma,j}(n)\bigg)\nn\\*
&\qquad-\sqrt{(mn+1)\bigg(1-\bigg(1+\frac{n+1}{mn}\sum_{j\in[m]}\lambda_{\rmb,j}^2\Psi_{\rma,j}(n)\bigg)^{-2}\bigg)}Q^{-1}(\veps)+\Theta(\log n)\label{eq:m equ con final -2}\\*
&=(mn+1)\frac{n+1}{mn}\sum_{j\in[m]}\lambda_{\rmb,j}^2\Psi_{\rma,j}(n)-\sqrt{2(mn+1)\frac{n+1}{mn}\sum_{j\in[m]}\lambda_{\rmb,j}^2\Psi_{\rma,j}(n)}Q^{-1}(\veps)+\Theta(\log n)\label{eq:m equ con final -3}\\*
&=n\sum_{j\in[m]}\lambda_{\rmb,j}^2\Psi_{\rma,j}(n)-\sqrt{2n\sum_{j\in[m]}\lambda_{\rmb,j}^2\Psi_{\rma,j}(n)}Q^{-1}(\veps)+\Theta(\log n)\label{eq:m equ con final -4}\\*
&=nC(\bPsi_\rma(n))-\sqrt{nV(\bPsi_\rma(n))}Q^{-1}(\veps)+\Theta(\log n),\label{eq:m equ con final -5}
\end{align}
where \eqref{eq:m equ con final -1} follows from \cite[Lemma 39]{polyanskiy_channel_2010} by first applying \cite[Eq.~(196)]{polyanskiy_channel_2010} therein at blocklength $mn$ with
\begin{align}
P&=\frac1m\sum_{j\in[m]}\lambda_{\rmb,j}^2\Psi_{\rma,j}(n),\\*
P'&=\frac{n+1}{mn}\sum_{j\in[m]}\lambda_{\rmb,j}^2\Psi_{\rma,j}(n),
\end{align}
yielding $(1-\frac{P}{P'})^{-1}=n+1$, and then applying \cite[Eq.~(195)]{polyanskiy_channel_2010} therein at blocklength $mn$ with
\begin{align}
P=\frac{n+1}{mn}\sum_{j\in[m]}\lambda_{\rmb,j}^2\Psi_{\rma,j}(n),
\end{align}
to obtain the equal power result at blocklength $mn+1$, \eqref{eq:m equ con final -2} follows from \eqref{eq:equal reliability} specialized to the auxiliary channel with one sub-channel and gain $1$, blocklength $mn+1$, and power $\frac{n+1}{mn}\sum_{j\in[m]}\lambda_{\rmb,j}^2\Psi_{\rma,j}(n)$, and absorbing $\log(n+1)$ into $\Theta(\log n)$, \eqref{eq:m equ con final -3} follows from the Taylor series expansions of $\log(1+x)$ and $1-(1+x)^{-2}$ around $x=0$ which imply $\log(1+x)=x+O(x^2)$ and $1-(1+x)^{-2}=2x+O(x^2)$, respectively, and the fact that $n\sum_{j\in[m]}\Psi_{\rma,j}^2(n)=O(1)$ and $|\sqrt a-\sqrt b|\le\sqrt{|a-b|}$ for any $a,b\ge0$, with the resulting $O(1)$ terms absorbed into $\Theta(\log n)$, and \eqref{eq:m equ con final -5} follows from the definitions of $C(\bPsi_\rma(n))$ and $V(\bPsi_\rma(n))$ in \eqref{eq:con C} and \eqref{eq:con V}, respectively, with the resulting $O(1)$ terms absorbed into $\Theta(\log n)$.

\bibliographystyle{ieeetr}
\bibliography{reference}
\end{document}